\documentclass[twoside,letterpaper]{article}
\usepackage[preprint]{aistats2027}
\usepackage{amsmath,amssymb,amsthm,booktabs,graphicx,longtable,array}
\usepackage[round]{natbib}

\usepackage[hidelinks]{hyperref}
\usepackage{placeins,capt-of,multicol,needspace}
\newtheorem{theorem}{Theorem}
\newtheorem{proposition}[theorem]{Proposition}
\newtheorem{remark}[theorem]{Remark}
\newcommand{\odds}{\operatorname{odds}}
\newcommand{\captionbottomrule}{\noalign{\nobreak\vskip\aboverulesep\hrule height\heavyrulewidth\nobreak}}

\newcommand{\widefigure}[3]{\begin{figure*}[t]\centering\includegraphics[width=\textwidth]{figures/#1}\caption{#2}\label{#3}\end{figure*}}

\newcommand{\BenchAPrimarySolved}{0}
\newcommand{\BenchAStrictSolved}{0}

\newcommand{\BenchAMeanWallSeconds}{0.044}
\newcommand{\BenchAMedianMaximumGap}{0.0724}
\newcommand{\BenchBPrimarySolved}{3}
\newcommand{\BenchBStrictSolved}{3}

\newcommand{\BenchBMeanWallSeconds}{2.775}
\newcommand{\BenchBMedianMaximumGap}{0.0154}
\newcommand{\BenchCPrimarySolved}{0}
\newcommand{\BenchCStrictSolved}{0}

\newcommand{\BenchCMeanWallSeconds}{3.003}
\newcommand{\BenchCMedianMaximumGap}{0.0883}
\begin{document}
\addtocontents{toc}{\protect\setcounter{tocdepth}{-1}}
\clubpenalty=10000
\widowpenalty=10000
\brokenpenalty=10000
\raggedbottom
\runningtitle{What One Binding Profile Can and Cannot Tell Us}
\runningauthor{Zahra (Shadi) Khodagholi, Niloofar Yousefi}
\twocolumn[\aistatstitle{What One Binding Profile Can and Cannot Tell Us}\aistatsauthor{Zahra (Shadi) Khodagholi \And Niloofar Yousefi}\aistatsaddress{University of Central Florida\\\texttt{zahra.khodagholi@ucf.edu} \And University of Central Florida\\\texttt{niloofar.yousefi@ucf.edu}}]
\begin{abstract}
Predicting how molecular binding changes after an intervention is difficult when one observed binding profile fits multiple physical models. In a single-resource competitive-binding model, we show that a profile identifies relative affinities but generally leaves the resource scale, and hence intervention responses, undetermined. We characterize the compatible responses and derive sharp marginal bounds under interval restrictions on source occupancies, resource scale, and loading change. Each endpoint is attained by a compatible model and computed through scalar root finding. Under logit-Gaussian measurement errors, projecting a source confidence rectangle gives finite-sample simultaneous response coverage. We also develop a jointly calibrated region for independent errors and analyze how an additional binding measurement constrains the unidentified scale. Across 6,000 synthetic observation vectors, the sharp bounds reduce pooled mean width by 4.90\% relative to conservative propagation, with gains concentrated in one condition. Conservative joint calibration provides a further 8.64\% reduction at higher computational cost. These results establish tractable intervention bounds under explicit model and measurement assumptions; validation on measured binding occupancies remains open. Code: \url{https://github.com/shadi97kh/RISCPOOL_GEM}.
\end{abstract}

\widefigure{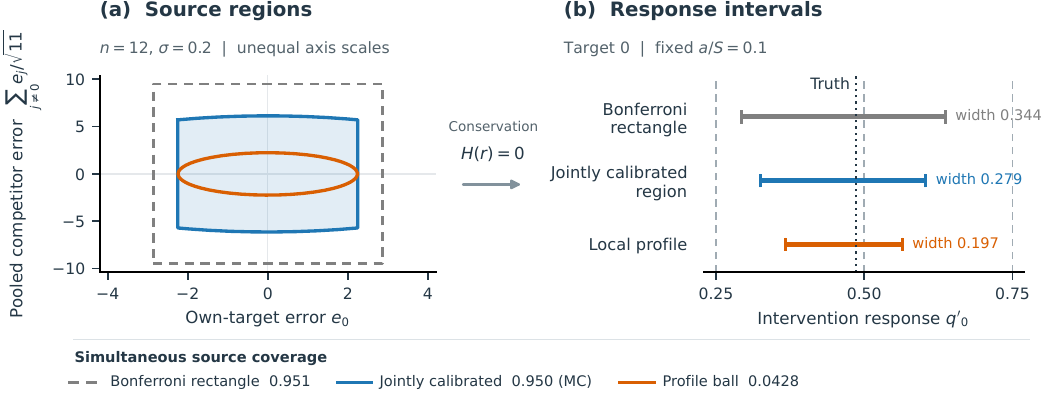}{Source regions and the response intervals they imply; the jointly calibrated region is drawn with the plug-in calibration. (a) Condition~4 of Section~\ref{sec:experiments} (${n=12}$, ${\sigma=0.2}$): the Bonferroni rectangle, a jointly calibrated region ($z_T/z_O=0.6$, $R=0.7\sqrt{\chi^2_{12}(.95)}$ before calibration) tightening targets and loosening competitors, and the profile-likelihood ball, projected onto $e_0$ and $\sum_{j\neq0}e_j/\sqrt{11}$, with $i=0$. The legend below the panels reports simultaneous source coverage, using a Monte Carlo estimate for the jointly calibrated region and analytic probabilities for the Bonferroni rectangle and profile ball; the ball's radius $\sqrt{\chi^2_1(.975)}=2.24$ must contain all twelve at once, so its source coverage is $\Pr(\chi^2_{12}\le 5.02)=0.0428$, not its response coverage. (b) Intervals for target~0 on one noisy observation (the first system and replicate), scale fixed at $a/S=0.1$; the dotted line is the truth and dashed lines mark decision thresholds. Panel (b) uses the full 12-dimensional regions. Over 1,000 such observations, profile intervals jointly cover both targets' responses in 0.933, against 1.000 for the rectangle and 0.999 for the region (plug-in calibration).}{fig:regions}
\section{Introduction}
Many molecular systems are organized around one limiting resource that several targets compete to bind. In RNA interference, transcripts that carry a matching site compete for a pool of Argonaute proteins loaded with one small-RNA guide, and how strongly each transcript is bound depends on how many competitors are present and on how much loaded protein there is \citep{bosson2014,denzler2016}. Many ligands competing for one protein have the same structure \citep{blay2020}. The experimentally accessible summary of such a system is often a \emph{binding profile}: for each target, the fraction of its copies that are bound at equilibrium. We call the condition in which the profile is measured the \emph{source}.

We ask what one binding profile says about an \emph{intervention} that changes target abundances, for example adding a competing transcript or depleting one. The quantity of interest is the \emph{response}: the bound fraction of each target after the change. A natural approach fits affinities and a pool size to the profile and predicts the response from the fitted model. Section~\ref{sec:exact} shows why this fails. The profile determines each affinity only relative to the free amount of the resource, so a one-parameter family of models, indexed by an unknown \emph{resource scale}, reproduces the profile exactly and, in general, predicts different responses to the same intervention. This is structural nonidentifiability: it persists with noiseless data, unlike the practical nonidentifiability that better data removes \citep{raue2009}. It has been analyzed for equilibrium binding curves measured across ligand concentrations \citep{middendorf2017,benndorf2023}; a profile is a single point of such a curve for each target. A fitted point prediction therefore encodes an assumption about scale that the data cannot check.

\paragraph{Approach and contributions.}
A single binding profile cannot, in general, support a point prediction of an intervention, but it does support an interval. We keep every model compatible with the measurements and with stated external restrictions on the resource scale, and report for each target the smallest and largest response over that set (Figure~\ref{fig:regions}); a threshold decision is reported only when the whole interval lies on one side of the threshold. This places the work in partial identification, where the object of inference is the set of values compatible with the data \citep{imbens2004,romano2010}, and in bounded-error estimation, where compatible sets are enclosed numerically \citep{jaulin1993}. What is specific here is that the conservation law gives the exact endpoints of the response set by scalar root-finding, without subdividing the input region. Our contributions are:
\begin{itemize}\setlength{\itemsep}{1pt}\setlength{\parskip}{0pt}
\item \emph{Identification and sharp bounds} (Sections~\ref{sec:exact}--\ref{sec:box}). We characterize the responses compatible with an exact profile, including the special cases in which the response is determined, and prove that under interval restrictions on source fractions, resource scale and loading change the minimum and maximum response of each target are attained by explicit physical models and found by scalar root solves.
\item \emph{Uncertainty and additional measurements} (Sections~\ref{sec:region}--\ref{sec:cal}). We give a finite-sample simultaneous coverage guarantee for the reported intervals, a jointly calibrated confidence region that narrows them under independent errors, and an analysis of a second measurement that constrains the scale.
\item \emph{Computational evaluation} (Section~\ref{sec:experiments}). On 6,000 simulated observation vectors we compare the sharp bounds with conservative propagation, the calibrated region, profile likelihood and the full Gaussian ball at a matched level, and measure where the region's interval loses width.
\end{itemize}

\citet{khodagholi2026onepool} formulate the same conservation law as a differentiable layer with a unique positive root and exact implicit gradients, and find that archival dose and cross-context data do not identify its competition parameter; the present paper takes that nonidentifiability as its starting point. Section~\ref{sec:related} places the work in the literature, and Sections~\ref{sec:discussion} and~\ref{sec:limitations} discuss practical implications and limitations.

\section{Model and measurement assumptions}\label{sec:model}
Targets compete for one shared resource with free amount $f$ and total loaded amount $M$. A target of abundance $x_j\geq0$ binds the fraction $f/(K_j+f)$, with dissociation constant $K_j>0$ (smaller is stronger), and a fixed linear background binds $\beta f$, $\beta\geq0$. Conservation is therefore
\begin{equation}\label{eq:model}
 \underbrace{(1+\beta)f}_{\text{free and background}}+\underbrace{\sum_jx_j\frac{f}{K_j+f}}_{\text{target-bound resource}}=M.
\end{equation}
We observe source binding fractions $q_j=f_0/(K_j+f_0)\in(0,1)$, with $f_0$ the source free amount, and know source and proposed abundances $x,x'$, but generally not $f_0$, $K$ or $M$. An intervention changes abundances while preserving affinities and background; the new free amount $f'$ determines the response $q'_i$. For $\beta=0$, \eqref{eq:model} is the equilibrium of many ligands competing for one protein, which \citet{blay2020} solve for known affinities and totals.

Abundances $x,x'$ share a mass scale; absolute occupancy is $o_j=x_jq_j$. Each target has one effective binding state, every saturable binder of the resource is represented in the conservation sum whether or not its abundance changes, and an absent source target needs independently characterized affinity or occupancy. We infer the fractional response $q'_i$; fractional change $q'_i-q_i$ and absolute change $x'_iq'_i-x_iq_i$ can differ in sign, and neither measures expression repression or efficacy. Loaded pool is distinct from administered dose.

The unknown resource scale is $a=(1+\beta)f_0>0$ and the observed bound amount $B_0=x^\top q$. The common ratio $r=f'/f_0$ marks resource depletion ($r<1$) or release ($r>1$), and every target responds through the same transport map:
\begin{align}
 T_r(q)&=\frac{rq}{1-q+rq},\label{eq:transport}\\
 H(r)&=a(r-1)+\sum_jx'_jT_r(q_j)-B_0-\delta.\label{eq:reduced}
\end{align}
Here $\delta=M'-M$ is absolute loading drift. Subtracting the two conservation equations gives $H(r)=0$; since $H'\ge a$, $H(0)<0$ when $a+B_0+\delta>0$, and $H(r)\to\infty$, the positive root is unique.

Conversely, every admissible $(q,a,\delta)$ ($q\in(0,1)^n$, $a>0$, $a+B_0+\delta>0$) reconstructs physical parameters
\begin{equation}\label{eq:reconstructmain}
 f_0=\frac{a}{1+\beta},\quad K_j=f_0\frac{1-q_j}{q_j},\quad M=a+B_0.
\end{equation}
For any $\beta\geq0$ these reproduce both observations and conservation equations, so the reduction is necessary and sufficient. Scale $a$ does not separate $f_0$ from $\beta$. Pool $M$ varies across compatible models. Within a model, the intervention pool is $M'=M+\delta$, and remains unchanged when $\delta=0$.

\widefigure{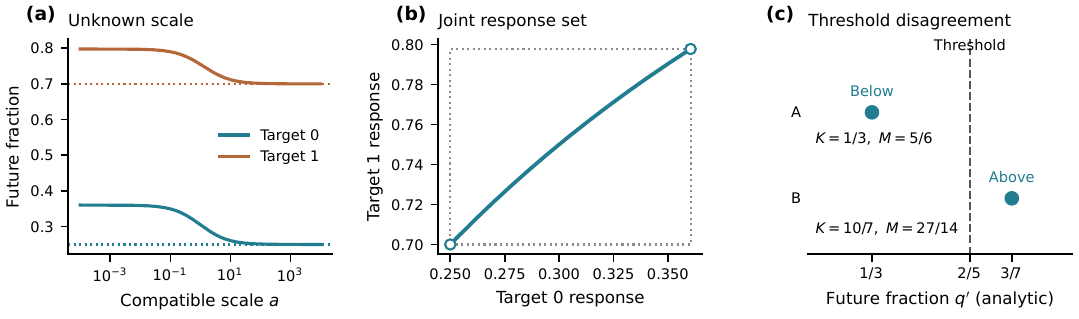}{Analytic illustrations of unidentified scale. (a,b) Two-target geometry: compatible scales trace one joint response curve; open circles exclude limiting scales. The dotted rectangle contains jointly impossible responses. (c) A separate one-target example: both models have source $q=1/2$ and $x=1$, yet after $x'=2$ their responses lie on opposite sides of the illustrative threshold $2/5$. Each model preserves its own $K$ and $M$; the two pools differ.}{fig:geometry}
\begin{table}[!htbp]\centering

\begin{tabular}{@{}p{.46\columnwidth}p{.46\columnwidth}@{}}
\toprule
Information & Response conclusion\\\midrule
Exact $q$, free $a$ & Sharp joint curve\\
Exact $q$, bounded $a$ & Attained extrema\\
Rectangular $q,a,\delta$ & Sharp marginals\\
Noisy anchor & Conservative outer set\\
Unrestricted $\delta$ & Every positive shift\\
\bottomrule
\end{tabular}
\caption{Observation regimes: $q$ is the source binding fraction, $a$ the unknown resource scale, and $\delta$ the loading change. Sharpness is relative to the stated feasible set.}\label{tab:regimes}

\end{table}

For noisy observations we assume an unbiased logit assay with known positive marginal SDs:
\begin{equation}\label{eq:assay}
 Z_j=\operatorname{logit}(q_j)+\epsilon_j,\qquad \epsilon_j\sim N(0,\sigma_j^2).
\end{equation}
The Bonferroni rectangle of Section~\ref{sec:report} needs only these marginals; calibrating the region of Section~\ref{sec:region} needs the joint law, which we supply by assuming the $\epsilon_j$ independent, a stronger requirement than elsewhere. Simulations use independent errors. Estimated variances, assay bias, unknown assay transformations and incomplete abundances fall outside this guarantee. Notation is collected in a table at the start of the appendix.

\section{The exact-profile identified set}\label{sec:exact}
Even perfectly measured source fractions need not determine the response (Table~\ref{tab:regimes}). The \emph{identified set} collects all responses compatible with them. Write $B_1(r)=\sum_jx'_jT_r(q_j)$ for the resource bound after the intervention and $D=B_1(1)-B_0$ for the demand imbalance, the extra resource the new abundances would bind at an unchanged free pool. With fixed loading, conservation gives
\begin{equation}\label{eq:exactscale}
 a(r)=\frac{B_0-B_1(r)}{r-1},\qquad r\ne1.
\end{equation}
Its sign characterizes the entire response set.

\begin{theorem}[Exact-profile sharpness]\label{thm:exact}
Under Section~\ref{sec:model}, suppose $B_0>0$, $\delta=0$ and $a$ ranges over positive finite values. If $D=0$, the only shift is $r=1$. Otherwise, if $B_0<\sum_jx'_j$, let $r_*$ solve $B_1(r_*)=B_0$: feasible shifts lie strictly between $1$ and $r_*$. If $B_0\geq\sum_jx'_j$, the shift set is $(1,\infty)$. The joint response set is exactly $\{T_r(q):r\text{ feasible}\}$.
\end{theorem}
\emph{Proof idea.} Monotonicity of $B_1$ determines where \eqref{eq:exactscale} is positive. Reconstruction \eqref{eq:reconstructmain} supplies every compatible model. Nontrivial endpoints require $a\to0$ or $a\to\infty$ and are excluded; in the balanced case $D=0$ the single shift $r=1$ is attained. Appendix~\ref{app:exact} handles all boundary cases.

Every coordinate increases with the shared $r$, so transport gives sharp marginal endpoints, but their product generally contains jointly impossible responses.

With positive finite external scale bounds, implicit differentiation gives
\begin{equation}
 \frac{dr}{da}=-\frac{r-1}{a+B'_1(r)}.
\end{equation}
The demand imbalance fixes the sign of $r-1$, so two endpoint-scale solves attain the extrema; scale restrictions must be justified independently of the predicted response.

\paragraph{A concrete equivalence class.}
In Figure~\ref{fig:geometry}, $x=(2,3)$, $q=(.25,.7)$ and $x'=(5,1)$. Every scale has $B_0=2.6$ and the same observed fractions. The nontrivial zero-scale limit solves
\begin{equation}
 23.8r_*^2-26.4r_*-23.4=0,
\end{equation}
so feasible shifts are $(1,r_*)$. Increasing scale moves both responses toward their source values. 

\paragraph{What loading drift removes.}
Unrestricted drift admits every $r>0$: set $\delta=a(r-1)+B_1(r)-B_0$, giving a positive post-intervention pool $M'=ar+B_1(r)$, so we bound absolute drift; relative drift $\delta=\eta(a+B_0)$ couples source and scale, and enclosing it in its own interval of a rectangular input region is conservative.

\paragraph{The ambiguity can change a decision.}
Take $x=1$, $q=1/2$, $\beta=0$ and double abundance to $x'=2$. Model A has $a=f_0=K=1/3$, $M=5/6$ and predicts $q'=1/3$. Model B has $a=f_0=K=10/7$, $M=27/14$ and predicts $q'=3/7$. Both reproduce the exact source profile and keep their own affinity and pool, yet their predictions straddle the threshold $2/5$ (Figure~\ref{fig:geometry}c): a noiseless source cannot resolve this decision, but measuring scale can.

\section{Sharp rectangular bounds}\label{sec:box}
We now allow uncertainty in source fractions, scale and loading change. A \emph{rectangle} permits every combination of $q\in[l,u]\subset(0,1)^n$, $a\in[a_L,a_U]\subset(0,\infty)$ and $\delta\in[\delta_L,\delta_U]$. The rectangular assumption permits all combinations of the supplied input values; it does not require independent assay errors. A sharp marginal interval is the smallest enclosing interval for one target, each endpoint attained by a compatible model. Require whole-region positivity:
\begin{equation}\label{eq:boxcondition}
 a_L+x^\top l+\delta_L>0.
\end{equation}
Discarding infeasible candidates afterwards would change the feasible set; Section~\ref{sec:report} states what is reported when the condition fails.

At fixed $r$, let $g_j(t)=x'_jT_r(t)-x_jt$, the change in target $j$'s bound resource. The extremes of $H$ over the rectangle, the \emph{residual envelopes}, separate by coordinate:
\begin{align}
 H_{\min}(r)&=\min_a a(r-1)+\sum_j\min_tg_j(t)-\delta_U,\label{eq:envmin}\\
 H_{\max}(r)&=\max_a a(r-1)+\sum_j\max_tg_j(t)-\delta_L.\label{eq:envmax}
\end{align}
Each coordinate optimizer is an interval endpoint or the single admissible stationary point $(\sqrt{x'_jr/x_j}-1)/(r-1)$, a maximum for $r>1$ and a minimum for $r<1$; direct cases handle $r=0,1$ and zero abundances. Corner-only search can therefore fail even for one coordinate: with $r=4$, $x_j=x'_j=1$ and $q_j\in[.1,.9]$, the maximum $g_j=1/3$ occurs at $q_j=1/3$.

\begin{theorem}[Sharp common shift]
Under the rectangular input region and \eqref{eq:boxcondition}, feasible shifts form the attained interval $[r_L,r_U]$, where $H_{\max}(r_L)=0$ and $H_{\min}(r_U)=0$. Their coordinate optimizers supply \emph{witnesses}: complete physical models, through \eqref{eq:reconstructmain}, that attain each endpoint.
\label{thm:shift}\end{theorem}
\emph{Proof idea.} A shift $r$ is feasible exactly when some $\theta=(q,a,\delta)$ in the rectangle solves $H(r;\theta)=0$. $H$ is continuous and the rectangle connected, so $H(r;\cdot)$ fills $[H_{\min}(r),H_{\max}(r)]$, and $r$ is feasible exactly when $H_{\min}(r)\le0\le H_{\max}(r)$. Each $H(\cdot;\theta)$ rises with slope at least $a_L$, so both envelopes do too, even where optimizers switch. $H_{\max}<0$ at $r=0$ by \eqref{eq:boxcondition} and crosses zero once, at $r_L$; $H_{\min}$ crosses once, at $r_U\ge r_L$. Hence the feasible shifts are $[r_L,r_U]$, attained by the envelope optimizers (Appendix~\ref{app:box}).

\subsection{The own-target cancellation}
Combining the smallest shift with the smallest source fraction gives $T_{r_L}(l_i)$, but those extremes may need different models, and likewise above. Attainable endpoints must account for how changing target $i$ also changes the shared pool. Put $d_j=1+(r-1)q_j$. The partial derivatives of the transport map are $w_j=\partial T_r(q_j)/\partial r=q_j(1-q_j)/d_j^2$ and $v_i=\partial T_r(q_i)/\partial q_i=r/d_i^2$, and $D_r=a+\sum_jx'_jw_j=\partial H/\partial r$. Along the conservation root, the implicit function theorem gives
\begin{equation}\label{eq:own}
 \frac{dq'_i}{dq_i}=\frac{v_i(a+\sum_{j\ne i}x'_jw_j)+x_i w_i}{D_r}>0.
\end{equation}
\begin{theorem}[Sharp marginal response]\label{thm:target}
Under Theorem~\ref{thm:shift}, fix $q_i=l_i$ and solve for the lower shift of that restricted rectangle. Transporting $l_i$ at that root gives the attained response minimum. Fixing $q_i=u_i$ and solving its upper shift gives the attained maximum.
\end{theorem}
\emph{Proof idea.} Raising $q_i$ moves the response directly through $T_r(q_i)$ and indirectly, since target $i$ then binds more resource, through $dr/dq_i=(x_i-x'_iv_i)/D_r$, which can have either sign. Substituting into $dT_r(q_i)/dq_i=v_i+w_i\,dr/dq_i$ cancels $x'_iv_iw_i$ and leaves \eqref{eq:own}, a ratio of positive quantities. So lowering $q_i$ always lowers the response and the minimum uses $q_i=l_i$; then $T_r(l_i)$ increases with $r$, so the minimum is at the smallest feasible shift of the remaining rectangle, which Theorem~\ref{thm:shift} supplies with its witness. The maximum is symmetric (Appendix~\ref{app:response}).

\begin{figure}[tbp]\centering\fbox{\begin{minipage}{.91\columnwidth}
\textbf{Envelope/root algorithm}\par
1. Check the input rectangle and positivity \eqref{eq:boxcondition}.\par
2. At each candidate $r$, evaluate coordinate endpoints and any interior stationary point; pick scale endpoints by the sign of $r-1$ (either at $r=1$) and subtract $\delta_U$ in $H_{\min}$, $\delta_L$ in $H_{\max}$.\par
3. Bracket and solve $H_{\max}=0$ for the minimum shift and $H_{\min}=0$ for the maximum; residuals increase strictly in $r$, so the upper envelope crosses zero first.\par
4. For each target, repeat its lower/upper problem with that source coordinate fixed and reconstruct the physical witness.\par
5. Return the transported endpoints; if positivity fails or a root cannot be bracketed, return $[0,1]$ (Section~\ref{sec:report}).
\end{minipage}}\end{figure}

Writing $[\underline q'_i,\overline q'_i]$ for the interval of Theorem~\ref{thm:target}, the change $q'_i-q_i$ has derivative \eqref{eq:own} minus one, which need not be positive, so $[\underline q'_i-u_i,\overline q'_i-l_i]$ is only a conservative change interval; endpoints for different targets need not be attained by one model.

\paragraph{What sharpness adds.}
Scalar roots replace multidimensional searches; the construction is a model-specific instance of compatible-set inference \citep{jaulin1993}, and each root is found by Brent's method \citep{brent1971}. The input region still needs justification, and if an anchor couples the inputs the construction gives only an outer bound. Cost after bracketing is $O(knJ)$ for $k$ targets and $J$ iterations per root; since residual slopes are at least $a_L$, a residual error $\omega$ bounds the root error by $\omega/a_L$ (Appendix~\ref{app:numerics}).

\subsection{Choosing the uncertainty region}\label{sec:region}

Theorems~\ref{thm:shift}--\ref{thm:target} hold for any rectangular input region, so the rectangle is a choice. The Bonferroni rectangle of Section~\ref{sec:report} spends error $\alpha_S/n$ on each of the $n$ source coordinates, yet only the $k$ requested targets $\mathcal I$ enter a response directly; the other $n-k$ enter only through the pooled demand $\sum_jg_j(q_j)$. In the panel's $n=12$ and $30$ designs a norm cap supplies the narrowing, because many competitors rarely sit at their extremes at once; in its $n=3$ designs the cap never binds and a tighter target slab does (Appendix Table~\ref{tab:mechanism}). Under independent errors (Section~\ref{sec:model}), the standardized errors $e_j=(Z_j-\operatorname{logit}q_j)/\sigma_j$ are independent $N(0,1)$ variables, so $e=(e_1,\dots,e_n)\sim N(0,I_n)$ and the error budget can be shaped rather than split evenly. We admit the three-parameter family
\begin{equation}\label{eq:region}
\begin{aligned}
&\mathcal{Q}(z_T,z_O,R)=\{|e_i|\le z_T,\ i\in\mathcal{I}\}\\
&\qquad\cap\{|e_j|\le z_O,\ j\notin\mathcal{I}\}\cap\{\|e\|_2\le R\},
\end{aligned}
\end{equation}
tightened on the targets, loosened on the other coordinates (the competitors), and capped in aggregate.

\begin{proposition}[Calibration to level]\label{prop:cal}
Assume independent errors and fix $(z_T,z_O,R)$ without reference to $Z$. Then $\Pr\{e\in\mathcal{Q}(z_T,z_O,R)\}$ depends
only on $(n,k,z_T,z_O,R)$, and a unique common scaling $\kappa_*$ of the three parameters makes it exactly $1-\alpha_S$. The Bonferroni rectangle is the special case
$z_T=z_O=\Phi^{-1}(1-\alpha_S/(2n))$, $R=\infty$, whose coverage strictly exceeds
$1-\alpha_S$ for $n\ge2$.
\end{proposition}

The scaling $\kappa_*$ has no closed form, so it is estimated from $m=2\times10^5$ Monte Carlo draws of $e$. Write $\nu$ for the gauge of Appendix~\ref{app:region}, the smallest common scaling of the three parameters that contains an error vector, and $F$ for its distribution function, so that $F(\kappa)$ is the source coverage at scaling $\kappa$. A plug-in quantile gives coverage only approximately $1-\alpha_S$; a higher order statistic gives a guarantee.
\begin{proposition}[Conservative calibration]\label{prop:conservative}
Let $\nu_1,\dots,\nu_m$ be the gauge values of $m$ independent draws of $e\sim N(0,I_n)$. Fix $p,\gamma\in(0,1)$, let $\ell\le m$ be the smallest integer with $\Pr[\mathrm{Bin}(m,p)\ge\ell]\le\gamma$, and let $\widehat\kappa_c$ be the $\ell$-th smallest $\nu_i$. Then $\Pr[F(\widehat\kappa_c)\ge p]\ge1-\gamma$ and $\mathbb E[F(\widehat\kappa_c)]=\ell/(m+1)$.
\end{proposition}
We use $p=0.9501$ and $\gamma=10^{-4}$, for which $\ell=190{,}381$. On an event of probability at least $1-10^{-4}$ over the calibration draws, the source coverage and hence the response coverage is at least $0.9501$ (less $\alpha_C$ with an anchor), and averaged over calibrations the source coverage is $\ell/(m+1)=0.9519$; the proof is in Appendix~\ref{app:add-cal}. This conservative calibration is used in Section~\ref{sec:experiments}. The plug-in calibration at the empirical 0.95 quantile has estimated source coverage 0.9493--0.9506 for $n=3$ to $60$ (on $1.2\times10^7$ fresh draws) and gives slightly narrower intervals; Appendix~\ref{app:add-cal} compares the two, and Appendix~\ref{app:region} bounds the plug-in error with the Dvoretzky--Kiefer--Wolfowitz inequality \citep{massart1990}. By Proposition~\ref{prop:cal} any fixed shape is calibrated to the same nominal level, so the shape changes width and leaves nominal coverage unchanged; the default shape, fixed across all conditions, costs at most $0.98$ points of width reduction against per-condition tuning (Appendix Table~\ref{tab:shape}, computed with the plug-in calibration).

The ball couples the coordinates, so $\mathcal Q$ is not a rectangle: the reported interval is an outer bound on a product superset that keeps the pinning rule (Proposition~\ref{prop:pin}), with a dual bound on the coupled competitor term (Remark~\ref{rem:dual}).

\begin{proposition}[The pinning rule survives]\label{prop:pin}
For target $i$ let $\mathcal{Q}_i=\{|e_i|\le z_T\}\times\{e_{-i}:|e_j|\le z_O,\
\|e_{-i}\|_2\le R\}$ and let $\underline q_j$ denote the smallest value of $q_j$ over $\mathcal{Q}_i$.
Suppose $z_T\le z_O$, which is needed when $k\ge2$, and
$a_L+\sum_jx_j\underline q_j+\delta_L>0$, the analogue of \eqref{eq:boxcondition}. Then $\mathcal{Q}\subseteq\mathcal{Q}_i$, and
$\mathcal{Q}_i$ is a product in which $e_i$ is unconstrained by the others.
The conclusion of Theorem~\ref{thm:target} holds on $\mathcal{Q}_i$ (Appendix~\ref{app:region}): the
response minimum is attained at $e_i=+z_T$ and the maximum at $e_i=-z_T$, each
with the shift solved on the restricted region.
\end{proposition}

\begin{remark}[Envelope over a capped region]\label{rem:dual}
At fixed $r$ the pooled term is separable but the norm cap couples the
coordinates. With $q_j(e)=\operatorname{logit}^{-1}(Z_j-\sigma_je)$, write $h_j(e)=g_j(q_j(e))-g_j(q_j(0))$ for competitor $j$'s contribution at fixed $r$; weak duality on that
single constraint gives, for every $\mu\ge 0$,
\[
\begin{aligned}
V&:=\max\nolimits_{\|e_{-i}\|_2\le R,\ |e_j|\le z_O}\sum\nolimits_{j\ne i}h_j(e_j)\\
&\le\varphi(\mu):=\mu R^2+\sum\nolimits_{j\ne i}\max\nolimits_{|e|\le z_O}\bigl[h_j(e)-\mu e^2\bigr],
\end{aligned}
\]
convex in $\mu$ and finite at $\mu=0$, where it is the rectangular envelope of Theorem~\ref{thm:shift}. Substituting $\min_\mu\varphi$ overestimates $H_{\max}$, so $r_L$ decreases and the interval only widens. Computation replaces each inner maximum by a cellwise upper bound, a subgrid maximum padded by an analytic bound on $|h_j'|$, so $\varphi$ stays an overestimate; each root solve nests one scalar bisection in $\mu$.
\end{remark}

\begin{proposition}[Exact envelope under concavity]\label{prop:gap}
If every $h_j$ is concave on $[-z_O,z_O]$, then $\min_\mu\varphi(\mu)=V$: the
envelope is exact.
\end{proposition}
\emph{Proof.} The objective $\sum_{j\ne i}h_j$ is then concave and the feasible
set $\{\|e_{-i}\|_2\le R,\ |e_j|\le z_O\}$ is convex, so the inner problem is a
concave maximization over a convex set; $e=0$ satisfies the single dualized
constraint strictly, so Slater's condition holds and the dual is exact.\hfill$\square$

Otherwise the bound can be loose; Appendix~\ref{app:profile} measures the departure from concavity and Section~\ref{sec:experiments} prices it in width.

\section{Anchor measurement and reporting}\label{sec:cal}
A second binding measurement, an \emph{anchor}, can resolve the missing scale; its quantities carry the label ${\rm cal}$, and the appendices call it the calibration measurement. With exact source $q$, measure one target fraction $c_i$ after a known fixed-loading abundance intervention $x^{\rm cal}$; the change determines the common shift and then the scale:
\begin{equation}
 r_{\rm cal}=\frac{\odds(c_i)}{\odds(q_i)},\qquad
 a=\frac{B_0-B_{\rm cal}(r_{\rm cal})}{r_{\rm cal}-1}.
\end{equation}
A positive finite scale identifies subsequent fixed-pool predictions; nonpositive values are incompatible. At $r_{\rm cal}=1$, balanced demand leaves all scales possible and unbalanced demand is incompatible. Interval readouts restrict feasible shifts and hence scales, possibly weakly (Appendix~\ref{app:calibration} covers empty, open, unbounded and nearly unchanged cases).

\widefigure{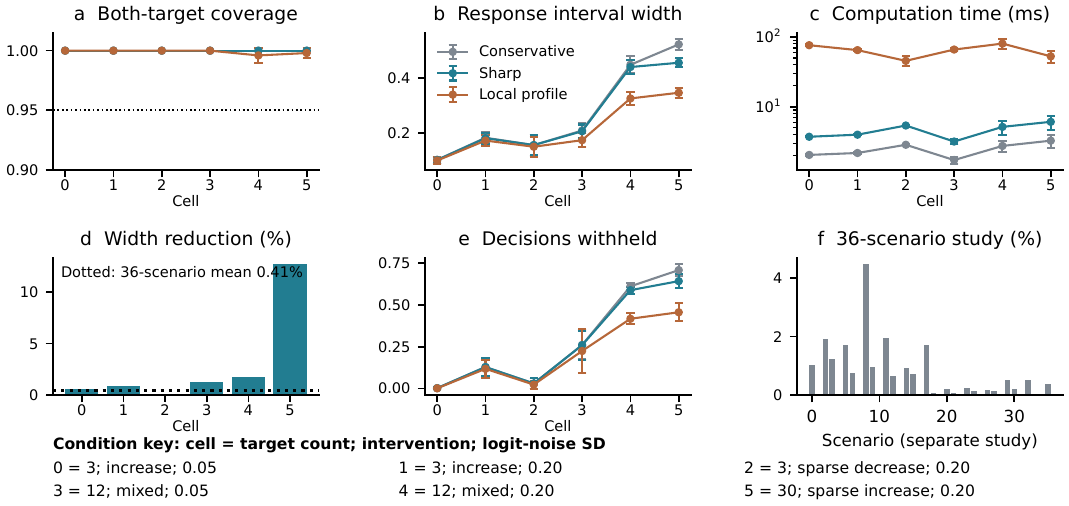}{Sharp bounds reduce width, with system-dependent gains: six conditions, five fixed systems each, 200 vectors per system, same two targets and observations. Panels (a--e) use cell IDs; the key gives target count, intervention and logit-noise SD (settings in Appendix~\ref{app:design}). Error bars are between-system SDs, not confidence intervals. Profile uses a different region, an asymptotic cutoff and local optimization. A separate 36-scenario study (bottom right) had a 0.41\% mean-width reduction. The jointly calibrated region is reported separately in Table~\ref{tab:region}.}{fig:comparison}
\subsection{A noisy-source extension}
With a noisy source, an anchor restricts which source profiles and scales can occur together; separate intervals for them lose this dependence. Use the \emph{same} uncertain source $q$ in anchor and prediction, with $x^{\rm cal}\geq x$ coordinatewise and zero anchor drift. For fixed $q$, $r_{\rm cal}\leq1$ and $dr_{\rm cal}/da\geq0$. Let $L(a),U(a)$ be sharp anchor-target response bounds over the source rectangle at scale $a$.

\begin{proposition}[Monotone anchor projection]\label{thm:cal}
The envelopes $L,U$ are continuous and nondecreasing, strictly increasing for a nonzero addition. Given anchor interval $[c_L,c_U]$, the compatible scale projection is precisely
\begin{equation}\label{eq:calprojection}
 A_C=A\cap\{a:U(a)\geq c_L\}\cap\{a:L(a)\leq c_U\}.
\end{equation}
It is a closed interval or empty. Two monotone inversions determine its endpoints. The future response image of $[l,u]\times A_C$ is a conservative outer relaxation of the anchored feasible set.
\end{proposition}
\emph{Proof idea.} Monotonicity survives taking extrema; continuity fills $[L(a),U(a)]$, proving the scale projection. Its product with the source rectangle discards dependence, giving an outer relaxation (Appendix~\ref{app:noisycal}).

If the anchor leaves abundances unchanged, $c_i=q_i$: intersect $[l_i,u_i]$ with $[c_L,c_U]$ and keep $A$; this rectangle has exact marginal bounds, and disjoint intervals give an empty set. Mixed-sign interventions and unknown anchor drift need a different analysis.

\subsection{Simultaneous coverage and the reporting rule}\label{sec:report}
Construct source intervals by transforming $Z_j\pm\Phi^{-1}(1-\alpha_S/(2n))\sigma_j$; a union bound gives simultaneous source inclusion at least $1-\alpha_S$. With a separate anchor interval of error $\alpha_C$, joint inclusion is at least $1-\alpha_S-\alpha_C$, with no source/anchor independence needed.

\begin{proposition}[Coverage of the reporting rule]\label{thm:report}
Assume the assay marginals of \eqref{eq:assay}, the model of Section~\ref{sec:model}, and external restrictions on scale and loading change that contain the truth. Report the projected interval, or the anchored outer relaxation when an anchor is used; report $[0,1]^k$ when the positivity condition fails or a root cannot be bracketed; and report the empty set when the anchored set is mathematically empty. In real arithmetic this rule covers the true requested response vector with probability at least $1-\alpha_S-\alpha_C$ (or $1-\alpha_S$ without an anchor).
\end{proposition}
\emph{Proof idea.} On joint input inclusion, the compatible set contains the truth and each of the three reports covers its response. A coverage failure therefore implies a failure of input inclusion, and the bound holds without conditioning on an interval having been computed (Appendix~\ref{app:reporting}).

An empty set counts as a coverage failure of width zero, and neither an empty set nor the full range $[0,1]^k$ yields a threshold decision. A threshold decision is reported as above when the lower endpoint is at least the threshold, as below when the upper endpoint is less than it, and otherwise the method abstains. Section~\ref{sec:limitations} states what the floating-point implementation guarantees (details in Appendix~\ref{app:calalgorithm}).

\paragraph{Recovering anchor dependence.}
The rectangle $[l,u]\times A_C$ pairs every source profile with every compatible scale. \emph{Refinement} recovers some dependence: it splits the source rectangle into sub-boxes, recomputes compatible scales in each and keeps child bounds inside the parent's, so intervals only narrow and keep every feasible model. The gap to inner endpoints from feasible models bounds the endpoint error that the relaxation leaves unresolved, and finite refinement need not close it (Appendices~\ref{app:calibration-dependence} and \ref{app:new-benchmark}).

\paragraph{What controls the relaxation error.}
Within a sub-box $B$ with exact compatible scales $A_B$, every point of $B\times A_B$ shares its scale with an anchored point in $B$, so an endpoint errs by at most the response's variation across $B$ at fixed scale: $\vartheta_j=\nobreak\max_B\sum_kC_{jk,B}(u_{k,B}-l_{k,B})$ for derivative bounds $C_{jk,B}$ (Appendix~\ref{app:calibration-error}). This bound is not used as a stopping rule, because the floating-point projection has no proved error allowance.

\paragraph{An anchor has a price.}
The union bound splits a fixed error budget between source assay ($\alpha_S$) and anchor readout ($\alpha_C$), and the smaller $\alpha_S$ widens the source intervals. At high noise this can outweigh the readout's gain: in a 500-observation panel with a broad three-fold anchor intervention, which triples every abundance (Appendix~\ref{app:caldesign}), $\alpha_S=\alpha_C=.025$ gave intervals 5.62\% wider than spending the whole budget, $\alpha_S=.05$, on the source assay at $\sigma=0.2$, though 14.66\% narrower at $\sigma=0.05$.

\section{Computational evaluation}\label{sec:experiments}
We compare the methods on a matched synthetic panel. Six conditions (cells 0--5) vary target count (3, 12 or 30), intervention and source-noise SD (0.05 or 0.20), each with five fixed systems and 200 noisy observations per system; every method predicts the same two targets from the same 6,000 observation vectors. \emph{Conservative propagation} combines the extreme shifts of Theorem~\ref{thm:shift} with the extreme source fractions, $[T_{r_L}(l_i),T_{r_U}(u_i)]$, though they may need different models; \emph{sharp} bounds apply Theorem~\ref{thm:target} to the same Bonferroni rectangle; the \emph{region} is that of Section~\ref{sec:region} with one shape fixed across all conditions ($z_T/z_O=0.6$ and $R=0.7\sqrt{\chi^2_n(.95)}$ before scaling) and the conservative calibration of Proposition~\ref{prop:conservative}; \emph{profile likelihood} \citep{kreutz2012} locally optimizes the response over the likelihood ball $\|e\|_2^2\le\chi^2_1(.975)$, separately per target. Table~\ref{tab:region} gives mean widths. Appendix~\ref{app:design} gives the settings and Appendix~\ref{app:additional} the full results for the region, the Gaussian ball and the region's relaxations.

\begin{table*}[t]\centering\small
\begin{tabular}{@{}rrrrrrrrrr@{}}\toprule
 & & & & & & \multicolumn{2}{c}{0.95 ball} & \multicolumn{2}{c}{Region gain over (\%)}\\
Cell & $n$/$\sigma$ & Cons. & Sharp & Region & Profile & lower & upper & sharp & cons.\\\midrule
0 & 3/.05 & .1036 & .1030 & .1018 & .1010 & .1067 & .1067 & 1.17 & 1.76\\
1 & 3/.2 & .1834 & .1818 & .1769 & .1732 & .1979 & .1979 & 2.67 & 3.55\\
2 & 3/.2 & .1569 & .1569 & .1543 & .1509 & .1663 & .1663 & 1.65 & 1.65\\
3 & 12/.05 & .2095 & .2067 & .1912 & .1746 & .2292 & .2415 & 7.50 & 8.72\\
4 & 12/.2 & .4467 & .4386 & .3854 & .3253 & .5117 & .5484 & 12.13 & 13.71\\
5 & 30/.2 & .5204 & .4541 & .3984 & .3459 & .6222 & .6657 & 12.28 & 23.44\\
\midrule
Pooled & & .2701 & .2569 & .2347 & .2118 & -- & -- & 8.64 & 13.11\\
\bottomrule\end{tabular}
\caption{Mean interval width over two targets on the matched panel, 1,000 observation vectors per cell, paired across methods: conservative propagation (Cons.), the sharp Bonferroni rectangle (Sharp), the jointly calibrated region with conservative calibration (Region), local profile likelihood (Profile) and the 0.95 Gaussian ball. For the ball the two columns bracket the exact projection at $n=3$; at $n=12$ and $30$ they are a lower bound from feasible points and an outer bound, and the ball is not pooled. Gains are ratios of mean widths from unrounded values. All values are float64 results on synthetic observations.}\label{tab:region}
\end{table*}

\paragraph{Sharp bounds against conservative propagation.}
Over all 6,000 response vectors, the ratio of pooled mean widths is 4.90\% lower for sharp bounds than for conservative propagation, with every vector covered. Per-condition reductions are 0.60, 0.90, 0.00, 1.32, 1.80 and 12.73\% (cells 0--5), and 1.19\% pooled without cell 5 (Figure~\ref{fig:comparison}); on this panel, tightening occurred only for targets whose abundance increased. Appendix~\ref{app:response} gives the exact condition for improvement; abundance direction alone does not determine it in general. A target--threshold decision is \emph{determinate} when the whole interval lies on one side of the threshold. At three thresholds, sharp bounds turn 544 of conservative propagation's abstentions among 36,000 opportunities into determinate decisions, all correct, with none lost or reversed; these paired opportunities are not independent trials.

\paragraph{The calibrated region.}
With the conservative calibration, pooled mean width falls from $0.2569$ to $0.2347$, 8.64\% below the sharp rectangle and 13.11\% below conservative propagation. The gain is largest at high $n$ and high noise, 12.13\% and 12.28\% at $n=12$ and $30$ with $\sigma=.2$, and smallest in the three $n=3$ conditions, 1.17--2.67\%. Determinate decisions rise from 72.49\% for the sharp bounds to 76.06\%, with no false decision in 36{,}000 opportunities, and joint coverage is 1.000 in every condition. The region nests one scalar bisection inside every root solve. In single-threaded timings with the plug-in calibration, which differs from the conservative one only in the constant $\widehat\kappa$, it took 0.099\,s per observation against 0.004\,s for the sharp bounds, about 24 times (Appendix~\ref{app:regiontiming}). With the plug-in calibration the pooled gain over sharp is 8.92\%, but its estimated source coverage at the panel's $n=3$, $12$ and $30$ (on $4\times10^6$ fresh draws each) is 0.9497--0.9500, against 0.9516--0.9519 for the conservative calibration (Appendix~\ref{app:add-cal}).

\paragraph{Other confidence regions.}
The full Gaussian ball $\|e\|_2^2\le\chi^2_n(0.95)$ has simultaneous source coverage exactly 0.95, the nominal level targeted by the rectangle and the region. At $n=3$ we bracket its projection numerically, with a branch-and-bound search that applies Theorem~\ref{thm:target} to sub-boxes for the outer bound and feasible points for the inner bound; at $n=12$ and $30$ we report a lower bound from feasible points and an outer bound (Appendix~\ref{app:add-ball}). The ball is wider than the sharp rectangle in every condition: 6.63\% wider pooled at $n=3$, and at $n=12$ and $30$ its lower bound already exceeds the sharp width on all 6{,}000 vector--target pairs. The exact independent rectangle is only 0.13\% narrower than Bonferroni, so the union bound is not what makes the rectangle wide. Profile likelihood uses a much smaller ball, which contains all twelve source errors of cell~4 with probability only 4.28\% (Figure~\ref{fig:regions}); low source coverage does not by itself imply low response coverage, and on the panel profile intervals cover 5,994 of 6,000 response vectors with pooled mean width 17.54\% below sharp. Narrowing only cell~4's scale interval from $[10^{-4},100]$ to the point $a/S=0.1$, where $S=\sum_jx_j$, lowers profile response coverage to 0.933 (Wilson interval [0.916, 0.947]; \citealp{wilson1927}), with 9 false decisions in 6{,}000, against 1.000 and none for the sharp bounds and 0.999 and one for the region with the plug-in calibration (Appendix Table~\ref{tab:scale}). The shortfall reflects this implementation, which combines local optimization with an asymptotic $\chi^2_1$ reference, and cannot be attributed to the cutoff alone.

\paragraph{Where the region's interval loses width.}
Three relaxations separate the reported interval from the exact extrema over $\mathcal Q$: replacing $\mathcal Q$ by the product superset $\mathcal Q_i$, bounding the coupled envelope by its Lagrangian dual, and padding the cellwise maxima. On 12 observation vectors at $n=3$ we bracketed the exact extrema over $\mathcal Q$ and over $\mathcal Q_i$ to $10^{-9}$ and evaluated the dual without padding (Appendix~\ref{app:add-relax}). The superset step costs a median of $4.45\times10^{-4}$ in width (0.33\% of the interval), the dual differs from the bracketed $\mathcal Q_i$ extrema by at most $7.2\times10^{-7}$, and the padding costs a median of $6.80\times10^{-5}$ (0.061\%); the superset step is the largest of the three. The exact extrema over $\mathcal Q$ are narrower than the sharp rectangle on all 24 of 24 vector--target pairs, and the relaxations give up a median of 21.6\% of that advantage. At larger $n$ a multistart reference prices only the dual and the padding (Appendix Table~\ref{tab:gap}).

\paragraph{Sharpness does not rely on optimizer success.}
A general-purpose optimizer over the same rectangle can report success yet miss the proved endpoint by up to 0.000126; on the panel this changes none of the 18,000 threshold decisions in the three $n=3$ cells. It also fails to converge in 67 of 36,000 starts (Appendices~\ref{app:results}, \ref{app:profile} and \ref{app:new-decisions}).

\section{Related work}\label{sec:related}
\paragraph{Competitive binding and competing-RNA systems.}
Computing the equilibrium of many ligands that compete for one protein, given their affinities and totals, is established: the supplement of \citet{blay2020} gives the scalar equation to which \eqref{eq:model} reduces when $\beta=0$, together with a bracketed solver. We use the same forward equation and address the inverse task of bounding responses when affinities and pool size are unknown. In RNA biology, the extent to which competing transcripts titrate a shared microRNA or siRNA pool has been studied quantitatively \citep{bosson2014,denzler2016} and modelled at steady state with production, degradation and recycling \citep{figliuzzi2013}. These studies motivate the model; applying the bounds to such systems additionally requires calibrated occupancy fractions, abundances on a common scale and loading information (Appendix~\ref{app:prior}).

\paragraph{Identifiability of binding models.}
Profile likelihood distinguishes structural from practical nonidentifiability \citep{raue2009}. For equilibrium binding, \citet{middendorf2017} characterize which microscopic parameters can be recovered from binding curves measured as free ligand varies, \citet{benndorf2023} treat receptors with two to five binding sites, and \citet{white2026} show that the nonlinear ligand-depletion models they study are globally identifiable from a single time course. Our setting differs in what is observed: one equilibrium profile at one condition, which fixes $K_j/f_0$ for every target and leaves the free amount $f_0$ unknown. The underlying concern, that a model fitted to observations need not identify a prediction, also arises for learned dynamical and causal models \citep{norden2025,nasr2023}.

\paragraph{Partial identification and confidence sets.}
When a parameter is not point identified, inference can target the identified set or the parameter within it. \citet{imbens2004} distinguish these two coverage targets, \citet{romano2010} develop inference for the identified set, and \citet{kaido2019} calibrate confidence intervals for projections of partially identified parameters. Our coverage statement is elementary by comparison: it projects a confidence set for the inputs and applies a union bound, it holds in finite samples under the stated Gaussian marginals, and it covers all requested responses simultaneously.

\paragraph{Prediction profile likelihood.}
\citet{kreutz2012} obtain confidence intervals for a model prediction by constraining the prediction and optimizing the likelihood over the remaining parameters. This is the natural likelihood-based alternative to our bounds and is the profile method of Section~\ref{sec:experiments}; Appendix~\ref{app:prior} maps their formulation onto ours. Its region is a likelihood ball with a one-degree-of-freedom cutoff, and our implementation of it uses a local optimizer and an asymptotic reference distribution. Section~\ref{sec:experiments} compares the resulting widths and coverage.

\paragraph{Set inversion and interval methods.}
Bounded-error estimation encloses the set of parameters compatible with interval data by interval analysis and subdivision \citep{jaulin1993}, and our compatible set is an instance of that formulation. The difference is computational. Because the conservation residual separates across coordinates and each response increases with its own source fraction, the endpoints over a rectangle are attained and are obtained without subdivision. For the anchored problem this structure is lost and we do subdivide (Section~\ref{sec:report}); the convergence conditions of \citet{jaulin1993} are not established for that refinement.

\section{Discussion}\label{sec:discussion}
\paragraph{What determines the benefit.}
Conservative propagation and the sharp bounds use the same rectangle and differ only in whether the extreme shift and the extreme source fraction must come from one model. On the tested panel, tightening occurred only for targets whose abundance increased, and the gain was concentrated in one condition. Appendix~\ref{app:response} gives the exact condition for improvement; abundance direction alone does not determine it in general. The value of sharpness lies less in average width than in what it establishes: no narrower interval exists for the stated rectangle. In the tested designs the calibrated region gains more as the number of competitors grows, because many competitors are rarely at their extremes together and the norm cap removes those corners; with few competitors the gain comes from a tighter slab on the requested targets (Appendix Table~\ref{tab:mechanism}). Its price is the independence assumption.

\paragraph{Computational cost.}
The sharp bounds need two scalar root solves per requested target. The region nests one scalar bisection inside every root solve, which accounts for its higher cost, and its calibration is computed once for each number of targets. Branch and bound brackets the projection of the Gaussian ball tightly at $n=3$; at $n=12$ and $30$ we only bound it from both sides.

\paragraph{The value of another measurement.}
The scale is the unidentified quantity, so a measurement that constrains it is the most direct way to narrow the bounds. With an exact source profile, one anchor measurement identifies the scale provided the anchor is informative: its intervention must change the common shift ($r_{\rm cal}\ne1$) and imply a positive finite scale, so an anchor that leaves the abundances unchanged does not qualify (Section~\ref{sec:cal}). With a noisy source, the anchor competes with the source assay for the error budget, and whether it helps depends on the assay noise and on how strongly the anchor intervention perturbs the system; in our panel it helped at low noise and hurt at high noise (Section~\ref{sec:report}).

\paragraph{Use in practice.}
The inputs are a binding profile with error bars on the logit scale, abundances before and after the intervention on a common scale, and an interval for the resource scale that must come from outside the profile. The output is an interval for each requested target and, for a threshold, a decision or an abstention. Abstention is common when the scale interval is wide, and an independent measurement that narrows it is the lever that changes this.

\section{Limitations}\label{sec:limitations}
\paragraph{Validation is synthetic.}
Every evaluation of the intervention bounds uses simulated systems and simulated noise. A test on measured data needs calibrated occupancy fractions together with abundances on a common scale and loading information (Appendix~\ref{app:prior}), and we have not carried one out.

\paragraph{Assumptions.}
The guarantees assume one effective binding state per target, every saturable binder of the resource represented in the conservation equation, whether or not its abundance changes, abundances on a common scale, affinities and background that the intervention leaves unchanged, and an external interval that contains the true resource scale. In simulation, severe violations removed coverage entirely (Appendix~\ref{app:v1}; graded violations are in Appendix~\ref{app:sensitivity}). Coverage is proved for unbiased logit-Gaussian errors with known standard deviations. The Bonferroni rectangle needs only the marginal distributions; the calibrated region also needs independence across targets.

\paragraph{What is sharp and what is relaxed.}
The rectangular bounds are sharp for each target separately. Endpoints for different targets are generally attained by different models, so the product of the intervals contains jointly impossible responses. The region's reported interval is an outer bound on the exact extrema over the region. With a noisy source the anchored interval is an outer relaxation; refinement narrows it without closing the gap to feasible witnesses, and the error bound of Section~\ref{sec:report} holds only under exact projection and is not used as a stopping rule.

\paragraph{Numerical guarantees.}
The theorems hold in real arithmetic. The implementation uses float64 with checked root brackets and an outward output guard of $10^{-10}$. The main implementation does not provide certified numerical enclosures. The baseline in Appendix~\ref{app:new-benchmark} uses exact rational arithmetic for inclusion tests and outward rounding for output conversion.

\paragraph{Comparison methods.}
The profile-likelihood intervals use local optimization and an asymptotic cutoff, and the results describe that implementation. The Gaussian ball is bracketed tightly only at $n=3$ and bounded from both sides at $n=12$ and $30$, and the analysis of the region's relaxations covers twelve observation vectors at $n=3$.

\section{Conclusion}\label{sec:conclusion}
One binding profile does not, in general, identify how a shared-resource system responds to a change in abundances, because the resource scale is free. Given interval restrictions on the profile, the scale and the loading change, the attainable response of each target is an interval whose endpoints are obtained from scalar root solves, with a finite-sample simultaneous coverage guarantee under a logit-Gaussian measurement model. A jointly calibrated region and an anchoring measurement can narrow the intervals under additional assumptions. Validation on measured binding occupancies remains open.\label{main:end}

\subsubsection*{Code availability}
Code and result files are available at \url{https://github.com/shadi97kh/RISCPOOL_GEM}.

\bibliography{references}
\clearpage\appendix\onecolumn\raggedbottom
\makeatletter
\setlength{\@fptop}{0pt}
\setlength{\@fpsep}{14pt}
\setlength{\@fpbot}{0pt plus 1fil}
\makeatother
\setlength{\LTcapwidth}{\textwidth}
\thispagestyle{empty}
\aistatstitle{What One Binding Profile Can and Cannot Tell Us:\\Appendix}
\addtocontents{toc}{\protect\setcounter{tocdepth}{2}}
\phantomsection
\pdfbookmark[0]{Appendix contents}{appendix-contents}
\section*{Appendix contents}\label{app:contents}
\begingroup
\small
\setlength{\parskip}{0pt}
\hypersetup{linktoc=all}
\setlength{\columnsep}{18pt}
\makeatletter
\renewcommand{\l@section}[2]{\addvspace{3pt}\@dottedtocline{1}{0pt}{1.4em}{\textbf{#1}}{\textbf{#2}}\nobreak}
\renewcommand{\l@subsection}{\@dottedtocline{2}{1.4em}{2.5em}}
\begin{multicols}{2}
\@starttoc{toc}
\end{multicols}
\makeatother
\endgroup
\clearpage
\phantomsection\addcontentsline{toc}{section}{Notation}
\section*{Notation}\label{app:notation}
Notation used in the paper, with each symbol's meaning and where it is defined or first referenced. Section and equation numbers refer to the main text; appendix references are marked App.

{\small
\begin{longtable}{@{}p{.20\textwidth}p{.55\textwidth}>{\raggedright\arraybackslash}p{.19\textwidth}@{}}
\toprule
Symbol & Meaning & Definition/reference\\\midrule
\endfirsthead
\toprule
Symbol & Meaning & Definition/reference\\\midrule
\endhead
\midrule\multicolumn{3}{r}{\emph{Continued on next page}}\\
\endfoot
\bottomrule
\endlastfoot
\multicolumn{3}{@{}l}{\emph{Physical quantities and the conservation reduction}}\\
$n$; $i$, $j$ & Number of targets (source coordinates); $i$ a requested target, $j$ any target & Fig.~\ref{fig:regions}, \S\ref{sec:model}\\
$f$, $f_0$, $f'$ & Free resource amount; its source value; its value after the intervention & \eqref{eq:model}, \S\ref{sec:model}\\
$M$, $M'$ & Total loaded resource before and after the intervention & \eqref{eq:model}, \eqref{eq:reduced}\\
$x_j$, $x$; $x'_j$, $x'$ & Source abundances; proposed (intervention) abundances & \eqref{eq:model}, \S\ref{sec:model}\\
$K_j$ & Dissociation constant of target $j$ & \eqref{eq:model}\\
$\beta$ & Fixed linear background coefficient & \eqref{eq:model}\\
$q_j$, $q$ & Source binding fraction $f_0/(K_j+f_0)$; the vector of them & \S\ref{sec:model}\\
$q'_i$ & Response: binding fraction of target $i$ after the intervention & \S\ref{sec:model}\\
$o_j$ & Absolute occupancy $x_jq_j$ & \S\ref{sec:model}\\
$a$ & Unknown resource scale $(1+\beta)f_0$ & \S\ref{sec:model}\\
$S$ & Total source abundance $\sum_jx_j$ & Fig.~\ref{fig:regions}, \S\ref{sec:experiments}\\
$B_0$ & Bound amount at source, $x^\top q$ & \S\ref{sec:model}\\
$r$ & Common shift $f'/f_0$; $r<1$ depletion, $r>1$ release & \S\ref{sec:model}\\
$T_r(q)$ & Transport map $rq/(1-q+rq)$ & \eqref{eq:transport}\\
$\delta$ & Absolute loading drift $M'-M$ & \eqref{eq:reduced}\\
$H(r)$, $H(r;\theta)$, $H'$ & Conservation residual, whose root is the shift; $\theta=(q,a,\delta)$ is the input vector; $H'$ its $r$-derivative & \eqref{eq:reduced}, \S\ref{sec:box}\\
$B_1(r)$, $B'_1(r)$ & Bound amount after the intervention, $\sum_jx'_jT_r(q_j)$; its $r$-derivative & \S\ref{sec:exact}\\
$D$ & Demand imbalance $B_1(1)-B_0$ & \S\ref{sec:exact}\\
$a(r)$ & Scale implied by shift $r$ at fixed loading & \eqref{eq:exactscale}\\
$r_*$ & Nontrivial zero-scale limit of the shift, $B_1(r_*)=B_0$ & Thm.~\ref{thm:exact}\\
$\eta$ & Relative drift coefficient, $\delta=\eta(a+B_0)$ & \S\ref{sec:exact}\\
$\gamma$, $\ell$ & Failure probability and order-statistic index of the conservative calibration & Prop.~\ref{prop:conservative}\\
$\omega$ & Residual evaluation error & \S\ref{sec:box}\\
\multicolumn{3}{@{}l}{\emph{Rectangles, envelopes and sharp bounds}}\\
$[l,u]$, $l_i$, $u_i$ & Source-fraction rectangle and its bounds for target $i$ & \S\ref{sec:box}\\
$[a_L,a_U]$, $[\delta_L,\delta_U]$ & External scale and drift intervals & \S\ref{sec:box}\\
$g_j(t)$ & Change in target $j$'s bound resource at fixed $r$, $x'_jT_r(t)-x_jt$; $t$ a source fraction & \S\ref{sec:box}\\
$H_{\min}$, $H_{\max}$ & Residual envelopes: extremes of $H$ over the rectangle & \S\ref{sec:box}\\
$r_L$, $r_U$ & Smallest and largest feasible shift & Thm.~\ref{thm:shift}\\
$d_j$, $w_j$, $v_i$ & $1+(r-1)q_j$; $\partial T_r(q_j)/\partial r$; $\partial T_r(q_i)/\partial q_i$ & \S\ref{sec:box}, \eqref{eq:own}\\
$D_r$ & $\partial H/\partial r=a+\sum_jx'_jw_j$ & \eqref{eq:own}\\
$[\underline q'_i,\overline q'_i]$ & Sharp marginal response interval of Theorem~\ref{thm:target} & \S\ref{sec:box}\\
$k$, $J$, $O(\cdot)$ & Number of requested targets; iterations per root solve; order of cost & \S\ref{sec:box}\\
\multicolumn{3}{@{}l}{\emph{Observation model and uncertainty region}}\\
$Z_j$, $\epsilon_j$, $\sigma_j$ & Observed logit, its Gaussian error, its known SD; $\sigma$ the common SD in the panel & \eqref{eq:assay}\\
$e_j$, $e$, $e_{-i}$ & Standardized error $(Z_j-\operatorname{logit}q_j)/\sigma_j$; its vector; the vector without $e_i$ & \S\ref{sec:region}\\
$\mathcal I$ & Set of requested targets, $|\mathcal I|=k$ & \S\ref{sec:region}\\
$\alpha_S$ & Source error budget & \S\ref{sec:region}\\
$\mathcal Q(z_T,z_O,R)$ & Jointly calibrated region & \eqref{eq:region}\\
$z_T$, $z_O$, $R$ & Target slab, competitor slab, norm cap of $\mathcal Q$ & \eqref{eq:region}\\
$\kappa_*$, $\hat\kappa$ & Exact common scaling of $(z_T,z_O,R)$; its Monte Carlo estimate & Prop.~\ref{prop:cal}, \S\ref{sec:region}\\
$F(\hat\kappa)$ & Source coverage of the implemented region & \S\ref{sec:region}\\
$\mathcal Q_i$, $\underline q_j$ & Product superset for target $i$; smallest value of $q_j$ over it & Prop.~\ref{prop:pin}\\
$q_j(e)$, $h_j(e)$ & Source fraction at error $e$; competitor $j$'s contribution at fixed $r$ & Rem.~\ref{rem:dual}\\
$V$, $\varphi(\mu)$, $\mu$ & Coupled inner maximum; its Lagrangian dual bound; the multiplier & Rem.~\ref{rem:dual}\\
$\operatorname{conc}(h_j)$, $\xi_j$ & Smallest concave majorant; departure from concavity & App.~\ref{app:profile}\\
$\Phi$, $N$ & Standard normal distribution function; normal law & \eqref{eq:assay}, \S\ref{sec:report}\\
$\chi^2_m$, $\chi^2_m(p)$ & Chi-square law with $m$ degrees of freedom; its $p$-quantile & Fig.~\ref{fig:regions}\\
$\Pr$, $P$ & Probability & Prop.~\ref{prop:cal}, Fig.~\ref{fig:regions}\\
\multicolumn{3}{@{}l}{\emph{Anchor measurement, reporting and error budget}}\\
$x^{\rm cal}$, $c_i$ & Known anchor intervention; measured anchor-target fraction & \S\ref{sec:cal}\\
$r_{\rm cal}$, $B_{\rm cal}$ & Shift and bound amount under the anchor intervention & \S\ref{sec:cal}\\
$\odds(\cdot)$ & $p/(1-p)$ & \S\ref{sec:cal}\\
$[c_L,c_U]$ & Anchor readout interval & Prop.~\ref{thm:cal}\\
$L(a)$, $U(a)$ & Sharp anchor-target response bounds at scale $a$ & \S\ref{sec:cal}\\
$A$, $A_C$ & External scale interval; compatible scale projection & \eqref{eq:calprojection}\\
$\alpha_C$ & Anchor error budget & \S\ref{sec:report}\\
$t$; $L$, $U$ & Decision threshold; reported interval endpoints & \S\ref{sec:report}\\
$B$, $A_B$ & Source sub-box; its exact compatible scales & \S\ref{sec:report}\\
$l_{k,B}$, $u_{k,B}$ & Bounds of coordinate $k$ on sub-box $B$ & \S\ref{sec:report}\\
$C_{jk,B}$, $\vartheta_j$ & Response derivative bounds on $B$; endpoint relaxation-error bound & \S\ref{sec:report}\\
\multicolumn{3}{@{}l}{\emph{Symbols used only in the appendices}}\\
$\Gamma_i^-(r)$, $\Gamma_i^+(r)$ & Own-demand gaps that decide when sharp endpoints improve on conservative propagation & App.~\ref{app:response}\\
$\mathcal C$ & Compatible set of source fractions and scales consistent with the anchor readout & App.~\ref{app:cal-envelopes}\\
$\mathcal S(Z)$ & Source confidence region induced by $\mathcal Q$: preimage of $\mathcal Q$ under standardization & App.~\ref{app:region}\\
$z_S$ & Bonferroni half-width $\Phi^{-1}(1-\alpha_S/(2n))$ of the source rectangle & App.~\ref{app:coverage}\\
$\tau$ & Shape ratio $z_T/z_O$ & App.~\ref{app:profile}, \ref{app:region-math}\\
$\rho$ & Shape ratio $R/\sqrt{\chi^2_n(.95)}$ before calibration & App.~\ref{app:profile}\\
$\tilde r_L$, $\tilde r_U$, $\Xi$ & Loose outer bounds on the shift over a sub-box, and the sum that defines them & App.~\ref{app:uniform-constants}\\
$\psi_j$ & Ratio bound on $w_j/D_r$ & App.~\ref{app:uniform-constants}\\
$E_{j,B}$ & Response-to-scale constant on sub-box $B$ & App.~\ref{app:calibration-error}\\
\end{longtable}}
\addtocounter{table}{-1}%
\section{Proofs}\label{app:proofs}
\subsection{Experiment, units and admissibility}\label{app:experiment}
Fix a finite index set $\{1,\ldots,n\}$. The known vectors $x,x'\in[0,\infty)^n$ are expressed on one common mass or concentration scale, and the source observations $q\in(0,1)^n$ are calibrated fractional occupancies. A target that is absent from the source ($x_i=0$) still requires an independently calibrated $q_i$ or affinity information, because its fraction is not determined by the other inputs. Each transcript has one effective mutually exclusive binding state, $K_j>0$, and $\beta\geq0$ is a dimensionless invariant linear background. Every saturable binder of the resource is included, whether or not its abundance changes: an omitted saturable reservoir changes its bound amount when the free amount changes, so it cannot be absorbed into the invariant linear background $\beta$. The physical model is
\begin{equation}\label{eq:physicalappendix}
 (1+\beta)f+\sum_{j=1}^n x_j\frac{f}{K_j+f}=M,
 \qquad q_j=\frac{f}{K_j+f},\qquad o_j=x_jq_j.
\end{equation}
Here $M$ denotes loaded molecules, not administered dose, and $o_j$ is absolute occupancy. The reference profile identifies $K_j/f_0=(1-q_j)/q_j$, but not $K_j$, $f_0$ or $M$. If $\beta$ is unknown, the reduced problem below remains parameterized by $a=(1+\beta)f_0$, and different choices of $a$ give different compatible baseline pools. A fixed-pool intervention holds the pool of the chosen model fixed; it does not make the pool equal across observationally equivalent models. We use $\delta=M'-M$ for absolute loading drift.

\subsection{Reduction, reconstruction and the unique physical solution}\label{app:reduction}
Let $B_0=x^\top q$, $r=f'/f_0$, $a=(1+\beta)f_0>0$, and
\begin{equation}
 T_r(q)=\frac{rq}{1-q+rq},\quad B_1(r)=\sum_jx'_jT_r(q_j),\quad
 H(r)=a(r-1)+B_1(r)-B_0-\delta.
\end{equation}
Substituting $K_j=f_0(1-q_j)/q_j$ into the intervention fractions yields $T_r(q_j)$ exactly. Subtracting the source equation $M=a+B_0$ from the intervention equation gives $H(r)=0$. Since
\begin{equation}
 H(0)=-a-B_0-\delta<0,\quad H'(r)=a+\sum_jx'_j\frac{q_j(1-q_j)}{[1+(r-1)q_j]^2}\geq a>0,
\end{equation}
and $H(r)\to\infty$, the positive post-intervention pool condition $a+B_0+\delta>0$ implies a unique positive root. Conversely any positive $a$, any $\beta\geq0$, and an admissible root reconstruct
\begin{equation}\label{eq:witness}
 f_0=\frac{a}{1+\beta},\quad K_j=f_0\frac{1-q_j}{q_j},\quad M=a+B_0,\quad f'=rf_0.
\end{equation}
These are positive physical parameters, reproduce each source fraction, satisfy the source equation, and satisfy the intervention equation with pool $M+\delta$.

\subsection{Proof of the exact-profile identified set}\label{app:exact}
Assume $B_0>0$ and $\delta=0$. Put $D=B_1(1)-B_0$. If $D=0$, $r=1$ solves $H=0$ for every $a>0$ and is unique. Otherwise $H(1)=D$ and strict increase force the root below one when $D>0$ and above one when $D<0$. Solving the equation for $a$ gives
\begin{equation}\label{eq:ar}
 a(r)=\frac{B_0-B_1(r)}{r-1}.
\end{equation}
If $B_0<\sum_jx'_j$, then $\sum_jx'_j>0$, $B_1$ is strictly increasing, $B_1(0)=0$, and $\lim_{r\to\infty}B_1(r)=\sum_jx'_j$. There is exactly one positive $r_*$ with $B_1(r_*)=B_0$. The numerator of \eqref{eq:ar} changes sign at $r_*$, while its denominator changes sign at one. Their signs agree exactly strictly between these two points. Every point in that interval yields $a(r)>0$ and the witness \eqref{eq:witness}; every point outside fails positivity. As $r\to r_*$ from inside, $a(r)\to0$. As $r\to1$ from inside, its nonzero numerator has the appropriate sign and $a(r)\to\infty$. Neither endpoint is attained by positive finite $a$.

If $B_0\geq\sum_jx'_j$, then $B_1(r)<B_0$ at every finite $r>0$, including the case $x'=0$. For equality, strictness follows from $T_r(q_j)<1$ wherever $x'_j>0$; $B_0>0$ excludes equality with an all-zero sum. Hence \eqref{eq:ar} is positive precisely for $r>1$. At infinity its bounded numerator divided by $r-1$ tends to zero, even when $B_0=\sum_jx'_j$. At one its numerator is positive, so the scale diverges. This proves the open interval $(1,\infty)$ and its endpoint interpretation.

The joint output set is $\{(T_r(q_1),\ldots,T_r(q_n)):r\text{ feasible}\}$. Each coordinate increases strictly with $r$; hence its endpoints are transported shift endpoints. The product of these coordinate intervals is generally larger than the joint curve. For exact source $q$, subtracting $q_i$ gives sharp fractional-change endpoints. Multiplication by known $x'_i$ gives absolute-response endpoints, and subtracting known $x_iq_i$ gives absolute-change endpoints. If $x'_i=0$, its absolute response is the attained singleton zero despite the nonattainment of fractional limits. Fractional and absolute changes need not have the same sign.

For $a$ restricted to a positive finite closed interval, implicit differentiation gives
\begin{equation}
 \frac{dr}{da}=-\frac{r-1}{a+B'_1(r)}.
\end{equation}
Except for the balanced singleton, the sign of $r-1$ is fixed, so the solution is monotone in $a$. Evaluating its two endpoint scales gives its attained extrema. Continuity follows from the positive derivative of $H$.

\paragraph{Closed-form one-target solution and two physical witnesses.}
The equivalence class can be checked without a numerical root finder. For one target, write $x,x',q$ for its inputs and $d=1-q+rq>0$. Multiplying $H=0$ by $d$ gives
\begin{equation}\label{eq:quadraticwitness}
 aq r^2+b r-c=0,\qquad
 b=a(1-2q)+x'q-xq^2-\delta q,\quad
 c=(a+xq+\delta)(1-q)>0.
\end{equation}
The constant term is negative and the leading coefficient is positive, so the two real roots have opposite signs; the discriminant $b^2+4aqc$ is positive. The physical root is
\begin{equation}
 r=\frac{-b+\sqrt{b^2+4aqc}}{2aq}.
\end{equation}
It verifies the general uniqueness argument for every admissible one-target input, including zero source or intervention abundance when the fractional source is independently specified.

For an exact witness pair take $x=1$, $x'=2$, $q=1/2$, $\delta=0$ and $\beta=0$. The nontrivial zero-scale limit is $r_*=1/3$, so the full set is $1/3<r<1$. Two interior points are
\begin{equation}
\begin{array}{c|ccccc}
 &a=f_0=K&M&r&f'&q'\\\hline
\text{model A}&1/3&5/6&1/2&1/6&1/3\\
\text{model B}&10/7&27/14&3/4&15/14&3/7
\end{array}
\end{equation}
Both have $f_0/(K+f_0)=1/2$. Model A satisfies the source equation $1/3+1/2=5/6$ and intervention equation $1/6+2(1/3)=5/6$. Model B satisfies $10/7+1/2=27/14$ and $15/14+2(3/7)=27/14$. Hence the same exactly observed source and the same intervention produce distinct responses in positive finite physical models. No fit error or measurement noise is needed for this ambiguity.

\subsection{Proof of the rectangular envelope theorem}\label{app:box}
Let $\Theta=[l,u]\times[a_L,a_U]\times[\delta_L,\delta_U]$, where $0<l_j\leq u_j<1$, $0<a_L\leq a_U<\infty$, both drift endpoints are finite, and
\begin{equation}\label{eq:positivebox}
 a_L+x^\top l+\delta_L>0.
\end{equation}
All coordinates vary independently. At a fixed $r\geq0$ put $g_j(t)=x'_jT_r(t)-x_jt$. For $r>0$, writing $d=1+(r-1)t>0$,
\begin{equation}
 g'_j(t)=\frac{x'_jr}{d^2}-x_j,\qquad
 g''_j(t)=-\frac{2x'_jr(r-1)}{d^3}.
\end{equation}
If $r\ne1$ and both abundances are positive, at most one stationary point occurs, at
\begin{equation}
 t_*=(\sqrt{x'_jr/x_j}-1)/(r-1).
\end{equation}
Evaluate both interval endpoints and this point if it is interior. The second derivative shows an interior maximum for $r>1$ and minimum for $r<1$. If $r=1$, $g_j=(x'_j-x_j)t$ is linear. If $r=0$, $g_j=-x_jt$. If $x_j=0$, $g_j$ is nondecreasing; if $x'_j=0$, it is nonincreasing. These cases and ties are covered directly. In particular, corner-only optimization is false: for $r=4$, $x_j=x'_j=1$, and $t\in[0.1,0.9]$, the maximum occurs at $t=1/3$ and exceeds both corner values.

The independent rectangle yields attained extrema
\begin{align}
 H_{\min}(r)&=\min_{a\in[a_L,a_U]}a(r-1)+\sum_j\min_{t\in[l_j,u_j]}g_j(t)-\delta_U,\\
 H_{\max}(r)&=\max_{a\in[a_L,a_U]}a(r-1)+\sum_j\max_{t\in[l_j,u_j]}g_j(t)-\delta_L.
\end{align}
For the minimum choose $a_L$ when $r\geq1$ and $a_U$ otherwise; reverse for the maximum. The independently optimizing $t_j$ and drift endpoint give an explicit full witness. At fixed $r$, the continuous scalar map $H(r;\theta)$ sends the connected compact rectangle to a connected compact subset of $\mathbb R$. Because the two extrema are attained, this image is exactly $[H_{\min}(r),H_{\max}(r)]$. Thus
\begin{equation}
 r\text{ feasible}\quad\Longleftrightarrow\quad H_{\min}(r)\leq0\leq H_{\max}(r).
\end{equation}
For $r_2>r_1$, integrating $H'_\theta\geq a_L$ gives $H_\theta(r_2)\geq H_\theta(r_1)+a_L(r_2-r_1)$ uniformly in $\theta$. Taking either infima or suprema preserves this inequality. Both envelopes are strictly increasing, including where optimizers switch. They are continuous because $H$ is uniformly continuous on any compact $r$ interval crossed with $\Theta$. At zero their maximum is $-a_L-x^\top l-\delta_L<0$; both tend to infinity at least linearly. Consequently there are unique roots
\begin{equation}
 H_{\max}(r_L)=0,\qquad H_{\min}(r_U)=0.
\end{equation}
Since $H_{\min}\leq H_{\max}$, $r_L\leq r_U$. The feasibility inequalities hold precisely on $[r_L,r_U]$. The optimizing parameter vector at each root is its attained physical witness through \eqref{eq:witness}. This also proves there are no holes in the shift set. If condition \eqref{eq:positivebox} fails, the theorem does not apply to the rectangle; discarding part of the rectangle would change the parameter region that the theorem describes.

\paragraph{A finite root bracket, continuous solution map and conditioning.}
Let
\begin{equation}
 m=a_L+x^\top l+\delta_L>0,\quad
 C=a_U+\sum_jx'_j\frac{u_j}{1-u_j},\quad
 R=\frac{a_U+x^\top u+\delta_U}{a_L}.
\end{equation}
All three constants are finite and positive. At a root, $a+B_0+\delta=ar+B_1(r)$. Since $T_r(q_j)\leq rq_j/(1-q_j)$ and $B_1(r)\geq0$, uniformly throughout the rectangle,
\begin{equation}\label{eq:explicitbracket}
 m\leq ar+B_1(r)\leq Cr,\qquad
 a_Lr\leq ar+B_1(r)\leq a_U+x^\top u+\delta_U.
\end{equation}
Thus $m/C\leq r\leq R$. In particular $H_{\min}(R)\geq0$ while $H_{\max}(0)<0$; $[0,R]$ is a finite mathematical bracket for both envelope roots.

To justify continuity without assuming differentiability of an optimizer, take any $\theta_k\to\theta$ in the rectangle and their roots $r_k$. The uniform bracket is compact. Every convergent subsequence has a limit $\bar r$ satisfying $H(\bar r;\theta)=0$ by continuity. Uniqueness forces $\bar r=r(\theta)$; a subsequence bounded away from that limit would itself have a convergent subsubsequence, a contradiction. Therefore the whole sequence converges. Responses are consequently continuous as well. If $F$ is either residual envelope and $r^\star$ its zero, the uniform increase bound gives
\begin{equation}
 |\widehat r-r^\star|\leq |F(\widehat r)|/a_L.
\end{equation}
An error in evaluating $F$ must be included in this residual bound. An observed small floating-point residual alone does not bound an unknown evaluation error.

\paragraph{Explicit selection of witnesses, including ties.}
At each coordinate, form the ordered finite candidate list consisting of the lower endpoint, upper endpoint, and then the stationary point only if it exists in the interior. Choose the first candidate attaining the required minimum or maximum. At $r=1$ a tied scale coefficient may use $a_L$. For a lower shift witness, maximize the residual: use coordinate maximizers, $\delta_L$, and $a_U$ if $r>1$ or $a_L$ if $r<1$. For an upper shift witness, use coordinate minimizers, $\delta_U$, and the opposite scale choice. These complete tuples make $H=0$ at the respective envelope roots, and equation~\eqref{eq:witness} supplies positive physical parameters.

For an intermediate feasible $r$, let $\theta_-$ and $\theta_+$ attain the residual minimum and maximum. The segment $\theta(t)=(1-t)\theta_-+t\theta_+$, $0\leq t\leq1$, stays inside the rectangle. Its continuous residual has opposite weak signs at the endpoints, hence vanishes at some $t$. This gives a constructive physical witness for every intermediate shift. Monotonicity along that segment is unnecessary for the intermediate value argument or a sign-preserving bisection. Endpoint ties and degenerate coordinate intervals do not remove any candidate or break feasibility.

\subsection{Proof of sharp target-response bounds}\label{app:response}
At a compatible root define $d_j=1+(r-1)q_j$, $w_j=q_j(1-q_j)/d_j^2$, $v_i=r/d_i^2$, and $D_r=a+\sum_jx'_jw_j>0$. Differentiating $H(r;q)=0$ along coordinate $q_i$ gives
\begin{equation}
 \frac{dr}{dq_i}=\frac{x_i-x'_iv_i}{D_r}.
\end{equation}
The full derivative of the response, including movement of the root, is
\begin{align}
 \frac{dT_r(q_i)}{dq_i}
 &=v_i+w_i\frac{x_i-x'_iv_i}{D_r}\\
 &=\frac{v_i\bigl(a+\sum_{j\ne i}x'_jw_j\bigr)+x_i w_i}{D_r}>0.\label{eq:cancellationproof}
\end{align}
The cancellation removes $x'_iw_iv_i$. Strict positivity follows from $a>0$ and $v_i>0$, also when $x_i=x'_i=0$. The implicit function theorem applies throughout each coordinate segment, since $D_r\geq a_L$ and \eqref{eq:positivebox} holds along that segment. Integrating \eqref{eq:cancellationproof} shows response increases strictly in its own baseline fraction, holding every other coordinate, $a$ and $\delta$ fixed. A global minimizer must therefore have $q_i=l_i$ and a maximizer $q_i=u_i$. Both restricted regions remain admissible rectangles. On each of them $T_r(q_i)$ is strictly increasing in $r$. Apply the envelope theorem to the lower shift of the first rectangle and upper shift of the second rectangle, obtaining
\begin{equation}
 \underline q'_i=T_{r_L(q_i=l_i)}(l_i),\qquad
 \overline q'_i=T_{r_U(q_i=u_i)}(u_i).\label{eq:sharpendpoints}
\end{equation}
The restricted-box root witnesses attain the extrema. Every intermediate marginal value is attained by continuity on the connected original rectangle. Marginal extrema for different targets need not be attainable together.

\paragraph{Strict response monotonicity does not imply change monotonicity.}
The derivative of change $T_r(q_i)-q_i$ is equation~\eqref{eq:cancellationproof} minus one. Its failure to have a fixed sign can be demonstrated at strictly positive scales, without an excluded limiting model. Take one target with $x=1$, $q=1/2$, $a=1/3$ and zero drift. For $x'=2$, the physical root is $r=1/2$, so $d=3/4$, $w=4/9$, $v=8/9$, and $D_r=11/9$. Therefore
\begin{equation}
 \frac{dq'}{dq}=\frac{(8/9)(1/3)+4/9}{11/9}=\frac{20}{33},\qquad
 \frac{d(q'-q)}{dq}=-\frac{13}{33}<0.
\end{equation}
For the equally admissible intervention $x'=1/4$, conservation instead gives $r=2$: $1/3+(1/4)(2/3)-1/2=0$. Here $d=3/2$, $w=1/9$, $v=8/9$, $D_r=13/36$, and
\begin{equation}
 \frac{dq'}{dq}=\frac{(8/9)(1/3)+1/9}{13/36}=\frac{44}{39},\qquad
 \frac{d(q'-q)}{dq}=\frac{5}{39}>0.
\end{equation}
In each derivative $a$ and all other inputs stay fixed while the conservation root moves. Both examples have positive source and intervention abundances and post-intervention pool $5/6$. Thus the sharp-response proof cannot select uncertain-baseline change extrema by the same source-endpoint rule. The interval $[\underline q'_i-u_i,\overline q'_i-l_i]$ remains a valid outer change interval. Likewise $[T_{r_L}(l_i),T_{r_U}(u_i)]$ is conservative because it may combine incompatible global-shift and source optimizers.

\paragraph{When sharp endpoints improve on conservative propagation.}
Conservative propagation (Section~\ref{sec:experiments}) reports $[T_{r_L}(l_i),T_{r_U}(u_i)]$, where $[r_L,r_U]$ is the shift interval of Theorem~\ref{thm:shift} over the whole rectangle. With $g_i(t)=x_i'T_r(t)-x_it$ as in \eqref{eq:envmin}--\eqref{eq:envmax}, define at shift $r$
\[
 \Gamma_i^-(r)=\max_{t\in[l_i,u_i]}g_i(t)-g_i(l_i)\ge0,\qquad
 \Gamma_i^+(r)=g_i(u_i)-\min_{t\in[l_i,u_i]}g_i(t)\ge0.
\]
\textbf{Corollary (exact gain over conservative propagation).} Under Theorem~\ref{thm:target}, the sharp lower endpoint $T_{r_L(q_i=l_i)}(l_i)$ of \eqref{eq:sharpendpoints} exceeds $T_{r_L}(l_i)$ if and only if $\Gamma_i^-(r_L)>0$, and the sharp upper endpoint $T_{r_U(q_i=u_i)}(u_i)$ is below $T_{r_U}(u_i)$ if and only if $\Gamma_i^+(r_U)>0$. When these gaps are positive, $r_{L(q_i=l_i)}-r_L=\Gamma_i^-(r_L)/s_L\le\Gamma_i^-(r_L)/a_L$ and $r_U-r_{U(q_i=u_i)}=\Gamma_i^+(r_U)/s_U\le\Gamma_i^+(r_U)/a_L$, where $s_L,s_U\ge a_L$ are the secant slopes of the restricted envelopes between the two roots.

\emph{Proof.} Fixing $q_i=l_i$ changes only coordinate $i$'s term in the separable envelope \eqref{eq:envmax}, so the restricted envelope is $H_{\max}^{(i)}(r)=H_{\max}(r)-\Gamma_i^-(r)$ for every $r$, and $H_{\max}^{(i)}(r_L)=-\Gamma_i^-(r_L)$ because $H_{\max}(r_L)=0$. The restricted rectangle satisfies \eqref{eq:boxcondition} and, as in Theorem~\ref{thm:shift}, its envelope increases with slope at least $a_L$. Its unique root $r_{L(q_i=l_i)}$ therefore equals $r_L$ when $\Gamma_i^-(r_L)=0$ and otherwise exceeds it by $\Gamma_i^-(r_L)/s_L$. Since $T_r(l_i)$ increases strictly in $r$ for $l_i\in(0,1)$, the lower claim follows. For the upper endpoint, $H_{\min}^{(i)}(r)=H_{\min}(r)+\Gamma_i^+(r)$ is positive at $r_U$ whenever $\Gamma_i^+(r_U)>0$, so its root lies below $r_U$ by $\Gamma_i^+(r_U)/s_U$, and $T_r(u_i)$ increases strictly in $r$.\hfill$\square$

\emph{Reading the condition.} For $x_i,x_i'>0$, $g_i'(t)=x_i'r/d_i(t)^2-x_i$, and $r/d_i(t)^2$ lies between $r$ and $1/r$ for $t\in[0,1]$. So $g_i$ is strictly decreasing on $[l_i,u_i]$ whenever $x_i'<x_i$ and $x_i'/x_i<r<x_i/x_i'$, and strictly increasing whenever $x_i'>x_i$ and $x_i/x_i'<r<x_i'/x_i$. When both extreme shifts lie in that range, a target whose abundance the intervention lowers has identical sharp and conservative intervals, and a raised target has strictly improved endpoints provided $l_i<u_i$; if $l_i=u_i$, both gaps vanish and the intervals coincide. Outside it the sign of $g_i'$ can change within $[l_i,u_i]$, and only the stated condition is exact. Because the single stationary point of $g_i$ is a minimum for $r<1$ and a maximum for $r>1$, $\Gamma_i^-(r)=\max\{0,g_i(u_i)-g_i(l_i)\}$ when $r<1$ and $\Gamma_i^+(r)=\max\{0,g_i(u_i)-g_i(l_i)\}$ when $r>1$.

\emph{Check on the matched panel.} Over the 12,000 target--observation intervals of Section~\ref{sec:experiments} (six cells, 1,000 observations, two targets), the condition agrees with the computed endpoints at every lower and upper endpoint, and every restricted shift satisfies the bound above; where a gap is zero, the two endpoints differ by at most $2.1\times10^{-14}$. All 4,000 intervals for lowered targets (cells 2, 3 and 4) are unchanged, so the pooled 4.90\% reduction comes entirely from raised targets: 0.60, 0.90, 2.65, 3.62 and 12.73\% of their conservative mean width in cells 0, 1, 3, 4 and 5. In cells 0 and 1 every target is raised and the lower shift is deep depletion (median $r_L$ 0.45 and 0.43); there $\Gamma_i^-(r_L)>0$ in 1,791 and 1,651 of 2,000 intervals. Cell 5 raises only the two requested targets among 30.

\subsection{Calibration, emptiness and weak limits}\label{app:calibration}
For a controlled calibration abundance $x^{\rm cal}$, exact source $q$, and exact target fraction $c_i\in(0,1)$ under invariant $M,K,\beta$, the identity $\operatorname{odds}(c_i)=r_{\rm cal}\operatorname{odds}(q_i)$ gives
\begin{equation}
 r_{\rm cal}=\frac{c_i/(1-c_i)}{q_i/(1-q_i)},\qquad
 a=\frac{B_0-B_{\rm cal}(r_{\rm cal})}{r_{\rm cal}-1}.
\end{equation}
For $r_{\rm cal}\ne1$, a positive finite value is both necessary and sufficient by reconstruction; a nonpositive value gives an empty compatible set. At $r_{\rm cal}=1$, balanced demand $B_{\rm cal}(1)=B_0$ yields all $a>0$, whereas unbalanced demand yields an empty set. This identifies only the prediction-sufficient $a$, not $\beta$ and $f_0$ separately when $\beta$ is unknown.

For a target interval $c_i\in[c_L,c_U]\subset(0,1)$, monotone odds map it to a closed $r$ interval. This interval is intersected with the exact calibration shift set, whose open endpoints are preserved. Empty intersections, or singletons containing only excluded endpoints, are genuinely incompatible. In a balanced intervention, inclusion of $q_i$ makes the scale set $(0,\infty)$; exclusion makes it empty. Otherwise differentiate $a(r)(r-1)+B_{\rm cal}(r)-B_0=0$:
\begin{equation}
 \frac{da}{dr}=-\frac{a+B'_{\rm cal}(r)}{r-1}.
\end{equation}
This is strictly positive below one and negative above one. Therefore inversion of the entire intersected interval gives the entire compatible scale interval, with reversed order above one. Included finite interior endpoints remain attained. At $r=1$ the scale tends to infinity; at the other open exact endpoint it tends to zero. Subsequent fixed-pool response bounds are obtained by monotonicity in $a$, using exact limiting responses for $a\to0$ or $a\to\infty$. The factor $1/(r-1)$ explains weak calibration near an unchanged fraction. Noisy baseline fractions are correlated with their calibrated scale set; independent plug-in inversion is not a valid joint method. Appendix~\ref{app:noisycal} treats noisy source calibration without an independent plug-in ratio.

\subsection{Drift nonidentification, uncertainty and decisions}\label{app:coverage}
For any compatible baseline and any $r>0$, choose $\delta=a(r-1)+B_1(r)-B_0$. Then $M+\delta=ar+B_1(r)>0$ and the intervention equation holds. Thus unrestricted additive drift permits every positive common shift. Relative drift $\delta=\eta(a+B_0)$ is correlated with source fractions and scale. An interval product bound yields only an outer additive rectangle, which must separately satisfy \eqref{eq:positivebox}; the independent-box sharpness statement does not transfer to this correlated set.

Our synthetic observation model is $Z_j=\operatorname{logit}(q_j)+\epsilon_j$ with known $\sigma_j>0$ and independent $\epsilon_j\sim N(0,\sigma_j^2)$. Let $z_S=\Phi^{-1}(1-\alpha_S/(2n))$. Monotonic logistic transformation of $[Z_j-z_S\sigma_j,Z_j+z_S\sigma_j]$ gives a fractional interval with coordinate failure probability $\alpha_S/n$. The union bound gives joint source inclusion with probability at least $1-\alpha_S$. Independence is a simulation convention; the union bound itself needs only these valid marginal distributions. Suppose the deterministic $a,\delta$ restrictions contain truth and \eqref{eq:positivebox} holds for the reported region. On source inclusion, the true full model is in that region. Every true counterfactual response, and therefore the requested response vector, lies in its projections. This is finite-sample coverage conditional on the observation and structural assumptions. General confidence-set projection is established machinery \citep{romano2010}; none of that paper's asymptotic regularity conditions is required for this direct known-noise argument.

The algorithm computes no interval when the positivity condition fails on the input region. The reporting rule in Appendix~\ref{app:reporting} then returns the full fractional range, as it does after a detected numerical failure, which makes the real-arithmetic guarantee unconditional. An empty compatible calibration region is reported as an empty set; it is not a numerical failure. At threshold $t$, a real-arithmetic lower endpoint at least $t$ proves $q'_i\geq t$, and an upper endpoint strictly below $t$ proves $q'_i<t$; otherwise the procedure abstains. On simultaneous inclusion there is no false determinate decision across all requested targets and thresholds. Model misspecification and finite precision are distinct from sampling uncertainty, and neither is controlled by this union bound.

\subsection{Arithmetic and complexity}\label{app:numerics}
One envelope evaluation costs $O(n)$ arithmetic operations and stores $O(n)$ witness coordinates. Adaptive doubling locates a positive upper sign bracket. Pure bisection would require at most $\lceil\log_2(W/\varepsilon)\rceil$ refinements for initial width $W$ and absolute target width $\varepsilon$, in addition to bracketing. Our safeguarded Brent solver \citep{brent1971} uses the same sign-bracket principle and checks the width of the bracket on termination. The slope is at least $a_L$, so a residual error $\omega$ alone bounds the root error only by $\omega/a_L$. Two restricted scalar roots per requested target give $O(kn)$ work per common iteration scale; all $n$ responses require $O(n^2)$, not linear total work.

The float64 implementation uses log-odds transport, directly handles zero shift limits, and uses a cancellation-reduced form $(x'-x)q+x'(r-1)q(1-q)/[1+(r-1)q]$ near one. Stationary points are admitted using logarithmic derivative signs; near one a bracketed derivative solve avoids subtractive cancellation in the explicit stationary formula. A stationary point within rounding error of a boundary may be rounded to that boundary; observed occupancy inputs are never clipped. Inputs with invalid dimensions, non-finite values, negative abundances, nonpositive scales or invalid rectangles are rejected, and no interval is computed when post-intervention pool positivity fails or a confidence endpoint saturates.

The root relative tolerance is $2\times10^{-11}$, and the scaled equation residual must be at most $10^{-10}$; each root is returned with its sign bracket and residual. For moderate systems, the physical-witness check requires absolute occupancy agreement within $10^{-8}$. The same positive scale factor applied to $x,x',a,\delta$ leaves $r$ and fractions unchanged, though absolute occupancies rescale. Selected extreme systems are compared with an independent 70-decimal reference. Bracket exhaustion or overflow is reported as a numerical failure, and the parameter region is left unchanged.

\subsection{Proofs for the jointly calibrated region}\label{app:region}
Write $e_j=(Z_j-\operatorname{logit}q_j)/\sigma_j$, so that $q_j(e)=\operatorname{logit}^{-1}(Z_j-\sigma_je_j)$ decreases in $e_j$. The implementation parameterizes $q_j=\operatorname{logit}^{-1}(Z_j+\sigma_je_j)$, that is, it uses $-e$. Every set below is symmetric under $e\mapsto-e$, so both conventions describe the same regions; the implementation's pin $e_i=-z_T$ for the lower bound is the paper's $e_i=+z_T$.

The region \eqref{eq:region} is a set of standardized errors. The source confidence region it induces is its preimage under standardization,
\[
 \mathcal S(Z)=\bigl\{q\in(0,1)^n:\bigl((Z_j-\operatorname{logit}q_j)/\sigma_j\bigr)_{j=1}^n\in\mathcal Q\bigr\},
\]
and since $q\in\mathcal S(Z)$ exactly when the standardized error vector $e$ lies in $\mathcal Q$, every true $q$ satisfies $\Pr_q\{q\in\mathcal S(Z)\}=\Pr\{e\in\mathcal Q\}$.

\paragraph{Proof of Proposition~\ref{prop:cal}.}
Under the measurement model with independent errors, $e_j=\epsilon_j/\sigma_j$ are independent standard normal, so $e\sim N(0,I_n)$ whatever $q$ and $\sigma$. The event $\{q\in\mathcal S(Z)\}$ is $\{e\in\mathcal Q\}$ for the fixed closed set \eqref{eq:region}, so
\[
 \Pr_q\{q\in\mathcal S(Z)\}=\Pr\{e\in\mathcal Q\}=\int_{\mathcal Q}(2\pi)^{-n/2}\exp(-\|e\|_2^2/2)\,de .
\]
This depends on $(z_T,z_O,R)$, on $n$ and on which coordinates are targets; by exchangeability of $N(0,I_n)$ only their number $k$ matters.

For the common scaling, fix the reference constants $z_0=\Phi^{-1}(1-\alpha_S/2)$ and $R_0=\sqrt{\chi^2_n(1-\alpha_S)}$ and a shape $\mathcal Q_0=\mathcal Q(\tau z_0,z_0,\rho R_0)$ with positive parameters, where $\tau$ and $\rho$ are the shape ratios defined in Appendix~\ref{app:profile} (Choice of shape; $\rho=\infty$ removes the ball), and put $\mathcal Q_\kappa=\kappa\mathcal Q_0$, which scales all three parameters together. $\mathcal Q_0$ is compact, convex and symmetric with $0$ in its interior, so $e\in\mathcal Q_\kappa$ exactly when $\nu(e)\le\kappa$ for its gauge
\[
 \nu(e)=\max\Bigl\{\max_{i\in\mathcal I}\frac{|e_i|}{\tau z_0},\ \max_{j\notin\mathcal I}\frac{|e_j|}{z_0},\ \frac{\|e\|_2}{\rho R_0}\Bigr\}.
\]
Hence $F(\kappa)=\Pr\{e\in\mathcal Q_\kappa\}$ is the distribution function of $\nu(e)$. It is continuous, because each level set $\{\nu=\kappa\}$ is the boundary of a convex body and has Lebesgue measure zero; strictly increasing, because for $\kappa_1<\kappa_2$ the set $\mathcal Q_{\kappa_2}\setminus\mathcal Q_{\kappa_1}$ contains a nonempty open set on which the Gaussian density is positive; and $F(0)=0$, $F(\kappa)\to1$. A unique $\kappa_*$ therefore satisfies $F(\kappa_*)=1-\alpha_S$.

The implementation replaces $F$ by the empirical distribution function $F_m$ of $\nu$ over $m=200{,}000$ draws with a fixed seed and bisects to $\widehat\kappa$ with $|F_m(\widehat\kappa)-(1-\alpha_S)|\le1/m$, up to a bisection tolerance below $10^{-13}$. By the Dvoretzky--Kiefer--Wolfowitz inequality with Massart's constant \citep{massart1990}, $\sup_\kappa|F_m(\kappa)-F(\kappa)|\le\varepsilon$ with probability at least $1-2\exp(-2m\varepsilon^2)$ over the Monte Carlo draws, so then $|F(\widehat\kappa)-(1-\alpha_S)|\le\varepsilon+1/m$. For $m=200{,}000$ and $\varepsilon=0.005$ this probability exceeds $1-10^{-4}$.

The proposition concerns the exact region $\mathcal Q_{\kappa_*}$; the implemented region is $\mathcal Q_{\widehat\kappa}$, whose source coverage is $F(\widehat\kappa)$, not exactly $1-\alpha_S$. Measured on $1.2\times10^7$ fresh draws at the default $m=2\times10^5$, $F(\widehat\kappa)$ is 0.9493--0.9506 for $n=3$--$60$; refitting the jointly calibrated rectangle (not the capped region) at $m=2\times10^5$, $2\times10^6$ and $8\times10^6$ gives 0.94965, 0.94979, 0.94996 at $n=12$ and 0.94943, 0.95026, 0.95010 at $n=60$ (Appendix~\ref{app:region-math}). The reporting guarantee changes accordingly. On the event $\{e\in\mathcal Q_{\widehat\kappa}\}$, the standardized error vector lies in $\mathcal Q_i$ for every requested target, so by Proposition~\ref{prop:pin} and Remark~\ref{rem:dual} every reported interval covers its true response; the argument of Proposition~\ref{thm:report} with the region in place of the Bonferroni rectangle therefore gives simultaneous coverage at least $F(\widehat\kappa)$ without calibration and at least $F(\widehat\kappa)-\alpha_C$ with a calibration readout, in place of $1-\alpha_S$ and $1-\alpha_S-\alpha_C$. Here $\widehat\kappa$ is fixed before the data, so these are statements conditional on the calibration draws; by the bound above, $F(\widehat\kappa)\ge1-\alpha_S-0.005-1/m$ with probability at least $1-10^{-4}$ over them.

The Bonferroni rectangle has $z_T=z_O=z_S=\Phi^{-1}(1-\alpha_S/(2n))$ and $R=\infty$, so under independence its coverage is $(1-\alpha_S/n)^n$. Bernoulli's inequality gives $(1-\alpha_S/n)^n>1-\alpha_S$ for $n\ge2$ and $0<\alpha_S<1$, with equality at $n=1$.\hfill$\square$

\paragraph{Proof of Proposition~\ref{prop:pin}.}
\emph{Inclusion.} Let $e\in\mathcal Q$. For $j\notin\mathcal I$, $|e_j|\le z_O$. For $j\in\mathcal I\setminus\{i\}$, $|e_j|\le z_T\le z_O$; this is the only use of $z_T\le z_O$, and it arises only when $k\ge2$. Finally $|e_i|\le z_T$ and $\|e_{-i}\|_2\le\|e\|_2\le R$, so $e\in\mathcal Q_i$. Moreover $\mathcal Q_i=S_i\times C_i$ with $S_i=[-z_T,z_T]$ and $C_i=\{e_{-i}:|e_j|\le z_O,\ \|e_{-i}\|_2\le R\}$, both compact and convex.

\emph{The pinning rule.} Let $\Theta_i=\{q(e):e\in\mathcal Q_i\}\times[a_L,a_U]\times[\delta_L,\delta_U]$. Write $l_i=q_i(z_T)$, $u_i=q_i(-z_T)$, and let $\underline q_j$ be the smallest value of $q_j$ over $\mathcal Q_i$, attained at $e_j=z_T$ for $j=i$ and at $e_j=\min(z_O,R)$ otherwise. The positivity hypothesis $a_L+\sum_jx_j\underline q_j+\delta_L>0$ is the analogue of \eqref{eq:positivebox}; under it every element of $\Theta_i$ has a unique positive root. The proof of Theorem~\ref{thm:target} in Appendix~\ref{app:response} has two steps.

The first step is the own-target derivative \eqref{eq:cancellationproof}: the response increases strictly in $q_i$ along the conservation root, holding the other coordinates, $a$ and $\delta$ fixed. It needs only that this segment in $q_i$ stays in the region, which the product form $S_i\times C_i$ guarantees, and positivity along it. Hence a response minimizer over $\Theta_i$ has $q_i=l_i$ (paper $e_i=+z_T$) and a maximizer has $q_i=u_i$ ($e_i=-z_T$).

The second step obtains the restricted shift from Theorem~\ref{thm:shift}, which assumes a rectangle. The restricted set $\Theta_i^-=\{l_i\}\times q(C_i)\times[a_L,a_U]\times[\delta_L,\delta_U]$ is not one, so we use only the part of Appendix~\ref{app:box} that does not need rectangularity. Every residual $H(\cdot;\theta)$ has slope at least $a_L$, so $H^{(i)}_{\max}(r)=\max_{\theta\in\Theta_i^-}H(r;\theta)$, attained on the compact set, is continuous and strictly increasing, negative at $r=0$ by positivity, and has a unique root $r_L^{(i)}$. Since $r(\theta)\le r$ exactly when $H(r;\theta)\ge0$, we have $\min_\theta r(\theta)\le r$ exactly when $H^{(i)}_{\max}(r)\ge0$, so $\min_{\theta\in\Theta_i^-}r(\theta)=r_L^{(i)}$, attained by the maximizing $\theta$ at $r_L^{(i)}$. Because $T_r(l_i)$ increases in $r$, the response minimum over $\Theta_i$ is $T_{r_L^{(i)}}(l_i)$ and is attained; the maximum is symmetric, with $u_i$ and the minimal residual envelope. In Theorem~\ref{thm:shift}, rectangularity buys separability of the envelope, so it can be computed coordinate by coordinate; on $C_i$ the norm cap couples the competitors, and Remark~\ref{rem:dual} bounds that coupled maximum. Since $\mathcal Q\subseteq\mathcal Q_i$, every response over $\mathcal Q$ lies in this interval, which is therefore an outer bound for $\mathcal Q$.

The implementation checks the positivity hypothesis for each requested target and computes no interval when it fails, as it does for the rectangle. Every result reported for the region uses $\delta_L=\delta_U=0$, where the hypothesis holds automatically because $a_L>0$, $x\ge0$ and $\underline q_j>0$.\hfill$\square$

\paragraph{Proof of Remark~\ref{rem:dual}.}
Fix $r$ and the pinned target $i$, and let $X=[-z_O,z_O]^{n-1}$. For $e_{-i}\in X$ with $\|e_{-i}\|_2\le R$ and any $\mu\ge0$, $\mu(R^2-\|e_{-i}\|_2^2)\ge0$, so
\[
 \sum_{j\ne i}h_j(e_j)\le\mu R^2+\sum_{j\ne i}\bigl[h_j(e_j)-\mu e_j^2\bigr]\le\varphi(\mu).
\]
Maximizing the left side over the feasible set gives $V\le\varphi(\mu)$ for every $\mu\ge0$. Because $X$ is a rectangle, $\varphi(\mu)=\max_{e\in X}\bigl[\sum_{j\ne i}h_j(e_j)+\mu(R^2-\|e\|_2^2)\bigr]$, a pointwise maximum of affine functions of $\mu$, so $\varphi$ is convex. Each $h_j$ is continuous on the compact slab, so every inner maximum is finite. At $\mu=0$, $\varphi(0)=\sum_{j\ne i}\max_{|e|\le z_O}h_j(e)$; substituting it into the residual gives exactly the $H_{\max}$ of Theorem~\ref{thm:shift} for the rectangle with $e_i$ pinned and competitor slabs $[-z_O,z_O]$, so the exact dual is never looser than that rectangle. The implemented cellwise grid is an outward relaxation of the exact dual and can exceed it.

Replacing $V$ by any upper bound gives an envelope $\widehat H_{\max}\ge H^{(i)}_{\max}$. Since $H^{(i)}_{\max}\ge0$ on $[r_L^{(i)},\infty)$, any $r$ with $\widehat H_{\max}(r)<0$ lies below $r_L^{(i)}$, and transporting $l_i$ at such an $r$ gives a lower response bound. The minimum side is symmetric, with $h_j$ replaced by $-h_j$.

The computation adds four approximations, each outward.
(a) The implementation uses the slab $|e_j|\le\min(z_O,R)$. The feasible set is unchanged, because $\|e_{-i}\|_2\le R$ implies $|e_j|\le R$, so $V$ is unchanged and the resulting $\varphi$ is still an upper bound, and no larger.
(b) Each slab is split into 20 cells with six equally spaced subgrid points per cell, endpoints included, at spacing $s$, so every point of a cell lies within $s/2$ of a subgrid point. On a cell, $t=\operatorname{logit}^{-1}(Z_j+\sigma_je)$ ranges over $[t_{\rm lo},t_{\rm hi}]$, and $h_j'(e)=\sigma_jt(1-t)G_j(t)$ with $G_j(t)=x'_jr/d^2-x_j$ and $d=1+(r-1)t$. Because $x'_jr/d^2$ is monotone in $t$, $|G_j|$ is largest at a cell endpoint; $t(1-t)$ is at most $1/4$ if the cell contains $t=1/2$ and otherwise is largest at the endpoint nearer $1/2$. Their product times $\sigma_j$ is a bound $L_{jm}\ge\sup_{\text{cell }m}|h_j'|$, so $\overline h_{jm}=\max_{\text{subgrid}}h_j+L_{jm}s/2\ge\max_{\text{cell }m}h_j$. With $\underline e^2_{jm}=\min_{\text{cell }m}e^2$, $h_j(e)-\mu e^2\le\overline h_{jm}-\mu\,\underline e^2_{jm}$ on cell $m$, so $\widehat\varphi(\mu)=\mu R^2+\sum_j\max_m(\overline h_{jm}-\mu\,\underline e^2_{jm})\ge\varphi(\mu)$ for every $\mu\ge0$.
(c) The implementation evaluates $\widehat\varphi$ at a single $\mu\ge0$ found by 45 bisection steps on the subgradient condition $\sum_j\underline e^2_{j,m_j(\mu)}\le R^2$, and uses $\mu=0$ when that condition already holds there. Every $\mu\ge0$ gives a valid bound, so an inexact minimizer loosens the bound but never invalidates it.
(d) The root solver bisects in $\log r$ and keeps the invariant that the lower end of its bracket has $\widehat H_{\max}<0$, which places it below $r_L^{(i)}$ without requiring $\widehat H_{\max}$ to be monotone. The returned midpoint exceeds that end by a relative $10^{-13}$ at most, far inside the $10^{-10}$ outward guard on the reported endpoint; the upper root keeps the mirror invariant. The solver's floor $r\ge10^{-9}$ is a numerical guard, not part of the argument.
These statements concern real arithmetic in the bounds and float64 evaluation of them, as elsewhere in this appendix.\hfill$\square$

\section{Noisy anchor measurements and reporting}\label{app:noisycal}
\subsection{Monotone calibration envelopes: proof}\label{app:cal-envelopes}
Let $Q=[l,u]\subset(0,1)^n$, $A=[a_L,a_U]\subset(0,\infty)$ be compact, and $x^{\rm cal}\geq x$ coordinatewise. Calibration has $\delta=0$. For fixed $q$, $H_{\rm cal}(1)=(x^{\rm cal}-x)^\top q\geq0$. Strict increase of $H_{\rm cal}$ and its negative value at zero imply $0<r_{\rm cal}\leq1$. If any abundance increases, interior $q$ makes the demand imbalance positive and $r_{\rm cal}<1$. The implicit derivative is
\begin{equation}
 \frac{dr_{\rm cal}}{da}=\frac{1-r_{\rm cal}}{a+B'_{\rm cal}(r_{\rm cal})}\geq0,\qquad
 \frac{dc_i(q,a)}{da}=\frac{q_i(1-q_i)}{[1+(r_{\rm cal}-1)q_i]^2}\frac{dr_{\rm cal}}{da}\geq0.
\end{equation}
Both inequalities are strict for a nonzero addition. Here $q$ is held fixed during differentiation: the same variable enters both physical conservation equations.

The root depends continuously on $(q,a)$ throughout $Q\times A$, by the implicit function theorem with positive root derivative. Define
\begin{equation}
 L(a)=\min_{q\in Q}c_i(q,a),\qquad U(a)=\max_{q\in Q}c_i(q,a).
\end{equation}
The extrema are attained. Uniform continuity on the compact product gives continuity of $L,U$: the difference of either envelope between two scales is bounded in magnitude by $\sup_q|c_i(q,a)-c_i(q,b)|$, which tends to zero as $b\to a$. For $a\leq b$, pointwise monotonicity gives $c_i(q,a)\leq c_i(q,b)$ for all $q$. Taking minima proves $L(a)\leq L(b)$; taking maxima proves $U(a)\leq U(b)$. Under a nonzero addition, for fixed $a<b$ the continuous difference $c_i(q,b)-c_i(q,a)$ has a positive minimum over compact $Q$, so both envelope inequalities are strict. The rectangular target theorem computes these extrema with scale fixed to $[a,a]$.

For each $a$, the continuous image of connected compact $Q$ is exactly $[L(a),U(a)]$. Therefore a calibration interval $C=[c_L,c_U]$ is compatible with some common source profile at scale $a$ if and only if
\begin{equation}\label{eq:calfeasible}
 U(a)\geq c_L\quad\hbox{and}\quad L(a)\leq c_U.
\end{equation}
The exact scale projection is consequently a closed interval, possibly empty, obtained by intersecting $A$ with one upper ray and one lower ray. Monotone scalar inversion locates their endpoints. For a null calibration, one that leaves the abundances unchanged, $r_{\rm cal}=1$, $L=l_i$, $U=u_i$: overlap of $C$ and $[l_i,u_i]$ leaves all external scales; non-overlap leaves none. A finite endpoint inherited from $A$ is not evidence that the data intrinsically identify a bounded scale. The proof does not cover calibration designs that raise some abundances and lower others.

Let $\mathcal C=\{(q,a)\in Q\times A:c_i(q,a)\in C\}$. For a future intervention, its exact response set is the image of $\mathcal C$ under the future conservation root. If $A_C=\operatorname{proj}_a\mathcal C$, then $\mathcal C\subseteq Q\times A_C$. Computing rectangular target bounds on the latter gives a conservative outer relaxation. It does not recover the dependence between $q$ and $a$ and is not sharp for $\mathcal C$. A null calibration may constrain $q$ without constraining $a$; the relaxation does not use that additional profile information. This also explains why an uninformative calibration can widen intervals when some error budget is reallocated from the source assay.

\paragraph{All endpoint cases of the scale inversion.}
For a nonzero componentwise addition, strict envelope increase gives an explicit rule. If $U(a_U)<c_L$ or $L(a_L)>c_U$, no scale is compatible. Otherwise set
\begin{align}
 a_-&=\begin{cases}a_L,&U(a_L)\geq c_L,\\
 \text{unique }a\in(a_L,a_U]\text{ with }U(a)=c_L,&U(a_L)<c_L,
 \end{cases}\\
 a_+&=\begin{cases}a_U,&L(a_U)\leq c_U,\\
 \text{unique }a\in[a_L,a_U)\text{ with }L(a)=c_U,&L(a_U)>c_U.
 \end{cases}
\end{align}
Continuity and the preceding endpoint checks guarantee existence of the displayed roots. If $a_->a_+$ the projection is empty; if $a_-=a_+$ it is the included singleton; otherwise it is $[a_-,a_+]$. Weak inequalities preserve calibration observations exactly on a boundary. In the null case strict inversion is replaced by the overlap rule already proved. This covers every case on the supplied compact positive scale interval. The open or unbounded limits that arise with an exact source are not approximated by numerical caps.

\paragraph{A concrete strict outer relaxation.}
Let $n=1$, $x=x^{\rm cal}=1$, $Q=[1/4,3/4]$, $A=[1,2]$, zero drift, and the exact calibration interval $C=\{1/2\}$. Under this null calibration, $c(q,a)=q$. The calibrated joint set is $\mathcal C=\{1/2\}\times[1,2]$, while its scale projection is all of $A$. For a future null intervention $x'=x$, the exact response image of $\mathcal C$ is $\{1/2\}$, but the rectangular relaxation $Q\times A_C$ produces $[1/4,3/4]$. Every candidate has positive pool $a+q$. The inclusion can therefore be strict even when all root problems are solved exactly. The failure is lost source--scale/profile information, not numerical optimization error.

For noisy observations, writing $Q(\alpha)$ for the source Bonferroni rectangle, $\alpha_1<\alpha_2$ implies $Q(\alpha_2)\subseteq Q(\alpha_1)$ by monotonicity of the Gaussian quantile. Reallocating source error from $.05$ to $.025$ therefore enlarges the source region before calibration. A null calibration leaves every scale whenever compatible, so the implemented outer relaxation can retain the entire wider source region. This explains the split-source comparison: an additional observation does not always narrow the intervals.

\subsection{The reporting rule and its coverage}\label{app:reporting}
The statistical inputs are finite logit observations, nonnegative abundances of matching dimension in one common unit, known positive finite marginal noise standard deviations, error budgets in $(0,1)$, valid target indices, positive ordered external scale bounds, and finite ordered drift bounds. With a calibration readout, the procedure additionally requires a componentwise-addition design, a finite observation of the calibrated target with a valid marginal standard deviation, and $\alpha_S+\alpha_C<1$. Inputs with invalid dimensions, units, intervals or observations, and calibration designs of any other form, are rejected and produce no confidence region.

For valid inputs, we construct source Bonferroni intervals with total error $\alpha_S$ and a calibration interval with marginal error $\alpha_C$. Independent Gaussian noise is the simulation convention; only the stated Gaussian marginals are needed. We assume that the true model obeys conservation, has invariant affinities and background, includes a complete set of saturable competitors, and satisfies the external scale and drift restrictions.

The reporting rule has three outcomes. If the positivity condition holds on the whole region, so that the theorem applies, and the arithmetic checks succeed, the computed interval is returned. If the positivity condition fails on the region, or a numerical failure is detected, the full fractional-response range $[0,1]^k$ is returned. If the compatible calibration set is mathematically empty, an empty set is reported.

An empty set counts as uncovered and has width zero in unconditional set-width summaries. A second width average is taken over nonempty sets only, and their number is reported with it. In both the empty and the full-range outcome the procedure abstains from every nontrivial threshold decision.

\paragraph{Coverage proof.}
Fix any finite target set $\mathcal I$, any true $(q,a,\delta)$ satisfying the stated model assumptions and fixed external restrictions, and any joint error law with the specified Gaussian marginals. Write
\begin{equation}
 E_S=\bigcap_{j=1}^n\{|Z_j-\operatorname{logit}(q_j)|\leq z_S\sigma_j\},
 \quad z_S=\Phi^{-1}(1-\alpha_S/(2n)),
\end{equation}
and, when calibration is used,
\begin{equation}
 E_C=\{|Z_C-\operatorname{logit}(c_i^{\rm true})|\leq z_C\sigma_C\},
 \quad z_C=\Phi^{-1}(1-\alpha_C/2).
\end{equation}
Each source coordinate fails with probability $\alpha_S/n$, and calibration fails with probability $\alpha_C$. Thus $\Pr((E_S\cap E_C)^c)\leq\alpha_S+\alpha_C$, for every permitted dependence between these observations. On $E_S\cap E_C$, truth lies in the compatible parameter set, so it belongs to every requested marginal interval, any valid outer relaxation, or the full-range interval. A mathematically empty calibration set cannot occur on this event. Therefore, for the complete reported set $\widehat{\mathcal R}$,
\begin{equation}
 \{q'_{\mathcal I}\notin\widehat{\mathcal R}\}\subseteq(E_S\cap E_C)^c.
\end{equation}
Without calibration replace the intersection by $E_S$. The bound holds separately for every admissible fixed truth and hence uniformly in its failure-probability upper bound over that class. The coverage statement is unconditional: it holds for the reported set under all three outcomes of the reporting rule and is not restricted to cases in which an interval is computed. The argument applies to any observation distribution that supplies valid marginal confidence intervals; unknown noise scales need an additional justified procedure, and random external bounds that can miss truth require their own coverage analysis.

The real-arithmetic rule is measurable. Source endpoints are continuous in finite observations; on an admissible compact rectangle, root continuity and compact minimization give continuous interval endpoints. Generalized monotone inverses have measurable sublevel sets. Empty-set and positivity tests are inequalities between such functions. The reporting branches therefore define measurable inclusion events. For any target $i$ and any real threshold $t$, if $L_i\leq q'_i\leq U_i$, then $L_i\geq t$ implies $q'_i\geq t$, while $U_i<t$ implies $q'_i<t$. Consequently the same event protects every determinate threshold statement simultaneously, for all real thresholds and not only for a finite list fixed in advance. The Cartesian product of the marginal intervals is in general not the sharp joint response set.

\subsection{Implementation and arithmetic}\label{app:calalgorithm}
Inputs are validated before the calculation. The reporting rule returns the full range only after a failure of the positivity condition on the region or a detected numerical failure. A source interval that saturates in floating point is not clipped to interior values; the full range is returned in that case. The full range includes the limiting values zero and one, although physical fractions are interior.

Each reported lower response is obtained by transporting the lower edge of the verified lower-root bracket, and each upper response by transporting the upper edge of its upper-root bracket. An output margin $10^{-10}$ is then added, and only the output is restricted to $[0,1]$. This uses monotonicity of transport and does not alter the source observations. Calibration envelopes use these enlarged outputs. If $\widetilde L\leq L$ and $\widetilde U\geq U$, the relaxed conditions $\widetilde U\geq c_L$ and $\widetilde L\leq c_U$ contain the exact scale projection. Bisection on $\log a$ keeps the outer endpoints, namely the low end of the crossing bracket for the lower scale and the high end for the upper scale, and stops at log-bracket width $10^{-6}$. When a crossing already lies outside the external interval, the endpoint stays at the boundary of that interval; incompatible crossing constraints yield an empty set.

Each calibration-envelope evaluation takes two target roots; monotone inversion costs $O(n J\log((\log a_U-\log a_L)/\epsilon_{\log a}))$ at a common inner-root iteration count $J$, followed by $O(knJ)$ future prediction. Fixed endpoints and null calibrations need no inversion. The factor $1-r_{\rm cal}$ in the scale derivative explains deteriorating sensitivity near a null calibration; neither a chosen large scale nor a numerical grid substitutes for an infinite limit in exact-source inference.

Float64 envelope evaluations, sign tests and transcendental operations are not formally outward rounded, so real-arithmetic coverage and the finite-precision implementation are distinguished throughout. A detected arithmetic failure gives the full range; the statistical theorem does not rule out an undetected rounding error.
\section{Simulation and evaluation methods}\label{app:validation}
\subsection{Physical systems and observation units}\label{app:design}
Every system has $f_0=1$, $\beta=0.2$, $a=1.2$, total known abundance $S=\sum_jx_j=12$, and $K_j=(1-q_j)/q_j$. Initial abundances are $\exp(G_j)$, $G_j\sim N(0,0.5^2)$; dominant designs multiply coordinate zero by twenty before scaling all abundances to sum twelve. Source fractions are $q_j=\operatorname{logit}^{-1}(b+U_j)$, $U_j\sim\operatorname{Unif}[-0.7,0.7]$. The occupancy center $b$ is a design factor. We set $M=a+x^\top q$. The intervention abundance factors are two for a broad increase; two on indices $0,n-1$ for a sparse increase; one-half on those indices for a sparse decrease; and alternately two/one-half for a mixed intervention. Unchanged indices have factor one. The true future free pool is solved in the original physical coordinate from $f'+x'^\top f'/(K+f')+\beta f'=M+\delta$ by bracketed root finding, independently of the envelope algorithm used for inference.

Six matched cells use five independently generated systems each, with 200 independently generated measurement vectors per system. Cells 0 and 1 share the same five $n=3$ diffuse, low-occupancy ($b=-2$), broad-increase systems and differ only in the logit SD, $0.05/0.20$. Cell 2 uses $n=3$, dominant abundance, $b=2$, sparse decrease and SD $0.20$. Cells 3 and 4 share five $n=12$ diffuse, $b=0$, mixed-intervention systems and differ only in the SD, $0.05/0.20$. Cell 5 uses $n=30$, dominant abundance, $b=1$, sparse increase and SD $0.20$. Cells 2 and 5 use $a/S\in[0.01,1]$; the others use $[10^{-4},100]$. These scale restrictions are functions of the known $S$ and are not centered on the unknown true value; both contain the true ratio $0.1$ of the design. The requested target set is always $\{0,n-1\}$. The six cells contain twenty distinct physical systems rather than thirty independent ones, because each of the two noise comparisons shares its systems and standardized noise between its two cells. The other cells are representative combinations of regimes and do not isolate the effects of dimension, dominance or occupancy.

The noise comparison is paired: the same standard noise is multiplied by each of the two SDs.

\subsection{Intervals, point assumptions and uncertainty budgets}
The conservative method combines the unrestricted common-shift bounds with source endpoints. The sharp method conditions its lower and upper root problems on the relevant target's source endpoint. Both use the same simultaneous Bonferroni source rectangle, the same external scale and zero drift, the same targets and the same reporting rule. The float64 brackets and margins enlarge the mathematical endpoints slightly. Coverage is evaluated with absolute tolerance $10^{-8}$; decisions use a $10^{-9}$ guard.

Three separate point diagnostics fix $a/S$ at $0.01,0.1,1$, set $q=\operatorname{logit}^{-1}Z$, and solve the conservation equation. Each fits the observed profile exactly but adds a different scale assumption. Their response MSE is reported separately from interval widths and coverage. Knowledge of the true scale is an oracle, even when its numerical value coincides with that of one diagnostic. The uncertainty-budget analysis crosses an exact or noisy source with a known or bounded scale on the same systems and true future responses. With an exact source and a known scale the output is a point up to numerical guards; with a noisy source and a bounded scale it is the ordinary sharp interval.

\subsection{Likelihood and generic same-rectangle optimization}\label{app:profile}
Write $q_j=\operatorname{logit}^{-1}(Z_j+\sigma e_j)$, $a=S\exp\lambda$, $r=\exp s$. Here $\sigma$ is common to all coordinates, as in every simulation of this panel; with the coordinate-specific $\sigma_j$ of Appendix~\ref{app:coverage}, replace $\sigma$ by $\sigma_j$ in each formula below. Under independent known-variance Gaussian noise, twice the log likelihood loss relative to the unrestricted fit is $\sum e_j^2$: $e=0$ and any allowed scale admit a conservation root, so the unrestricted minimum is zero. For target $i$, define
\begin{equation}
 P_i(y)=\inf\left\{\|e\|^2:H(r;q,a)=0,\ T_r(q_i)=y,\ a\in A\right\}.
\end{equation}
For cutoff $c$, the response sublevel set is the projection of $\|e\|^2\leq c$ under the conservation solution. Feasibility implies $P_i(y)\leq c$. Conversely suppose $P_i(y)\leq c<\infty$. Take a feasible minimizing sequence with squared error norms tending to $P_i(y)$. Eventually it lies in the closed ball of radius $\sqrt{c+1}$, and scales lie in compact positive $A$. A subsequence converges to $(e_*,a_*)$. Its logistic source coordinates lie in a compact subinterval of $(0,1)$; the positive conservation roots converge by the root-continuity argument. Hence $T_{r_*}(q_{*,i})=y$ and $\|e_*\|^2=P_i(y)\leq c$. This supplies an attained feasible witness, including the equality case $P_i(y)=c$. An empty constraint set has infimum $+\infty$ and cannot enter a finite sublevel set. Continuous images can have flat zero-profile regions because varying $a$ at $e=0$ changes the response. Profiling does not identify that scale.

The two-target comparison uses $c=\chi^2_{1,0.975}$ separately for each target, a Bonferroni choice of the asymptotic reference cutoff. The regularity conditions for this reference distribution are not known to hold under nonidentification, so the cutoff carries no finite-sample guarantee. \citet{kreutz2012} motivate the prediction-profile criterion. The Gaussian likelihood assumption holds by construction here, but the criterion also requires a globally optimized profile and a regular asymptotic cutoff, and neither requirement follows from the coverage observed numerically. In contrast, the projection of the entire simultaneous Bonferroni source rectangle has the union-bound guarantee given earlier. The resulting interval is sharp for that rectangle, but it need not be optimal among confidence regions of other shapes.

For each target and endpoint, a local SLSQP optimizer minimizes or maximizes the response over $(e,\lambda,s)$ subject to the normalized conservation constraint $H/S=0$. Profile coordinates obey $|e_j|\leq\sqrt c$ and $\|e\|^2\leq c$. Generic same-rectangle optimization replaces this ball by $e_j\in[(\operatorname{logit}l_j-Z_j)/\sigma,(\operatorname{logit}u_j-Z_j)/\sigma]$. The scale lies in its prescribed interval, and $s\in[-40,40]$ is a numerical guard. The three initial scales are the lower endpoint, geometric midpoint and upper endpoint of the scale interval, and each start uses $e=0$ and its own conservation root. The iteration limit is 300 and the objective tolerance is $10^{-10}$. A fit is accepted when the optimizer reports success, $|H/S|<10^{-8}$ and the likelihood slack is at least $-10^{-7}$. The reported endpoint is the most extreme accepted endpoint across starts. An endpoint with no accepted fit is replaced by its full-range value and is counted as a failure of the method.

For $d_j=1+(r-1)q_j$, $w_j=q_j(1-q_j)/d_j^2$ and $v_j=r/d_j^2$, the analytic conservation gradient is
\begin{equation}
 \partial_{e_j}(H/S)=(x'_jv_j-x_j)q_j(1-q_j)\sigma/S,\quad
 \partial_\lambda(H/S)=a(r-1)/S,\quad
 \partial_s(H/S)=r(a+\sum_jx'_jw_j)/S.
\end{equation}
The response objective has $e_i$ derivative $v_iq_i(1-q_i)\sigma$ and $s$ derivative $rw_i$; other $e$ derivatives and the direct $\lambda$ derivative vanish. Its sign reverses for maximization. The likelihood slack has gradient $(-2e,0,0)$. These gradients hold at fixed optimization coordinates, unlike the total own-profile derivative along the conservation root.

\begin{figure}[!htbp]\centering
\includegraphics[width=.95\textwidth]{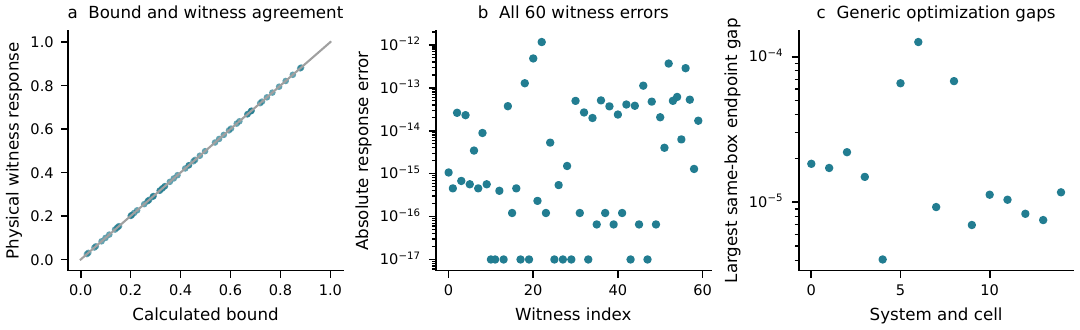}
\caption{Numerical checks. (a) The 60-witness agreement scatter; the diagonal denotes equality. (b) The same witnesses' absolute response errors. (c) Maximum generic same-rectangle endpoint discrepancy in each small-panel system/cell. A local optimizer can report success and a feasible residual without having found the global extremum.}\label{fig:numerical}
\end{figure}

Among accepted generic fits, the largest discrepancy from the proved endpoint is 0.000126 (Figure~\ref{fig:numerical}c). Replacing the proved endpoints by the generic optimizer's endpoints changes none of the 18,000 target--threshold decisions in the three $n=3$ cells (3,000 observation vectors, two targets, thresholds $.25,.5,.75$ with the $10^{-9}$ guard). The discrepancy occurs in a fit that the optimizer reports as successful, so it does not depend on how failed starts are counted. Non-convergence is a separate quantity and depends on the parameterization. The comparison uses 72,000 profile and 36,000 generic optimizer starts. Of these, 216 and 67 fail the acceptance rule, respectively; the other starts supply every reported endpoint. All 67 generic failures are upper-endpoint searches in cells 0 and 1, started at the upper or middle scale. Each stops at $\log r\in[-0.0019,-0.0013]$, where the constraint's scale derivative $a(r-1)/S$ nearly vanishes. Repeating every generic start with $s$ bounded by the conservation range $r\le1+x^\top u/a_L$ and $r\ge\min_{a\in\{a_L,a_U\}}(a+x^\top l)/(a+\sum_jx'_ju_j/(1-u_j))$, which follows from $0\le T_r(q)\le rq/(1-q)$, leaves the count at 67 and the largest endpoint discrepancy at 0.000126. The failures thus persist under the tighter guard and are consistent with poor conditioning of the $(\lambda,s)$ chart near $r=1$. The 216 profile failures (146 line-search, 70 iteration-limit) likewise end at $|\log r|\le3.73$. The maximum absolute optimized log-shift over these starts is 3.841, far inside the numerical guard of forty, although a local search cannot exclude a remote optimum. Generic optimization is applied in all three $n=3$ cells. For a more global numerical comparison, differential evolution \citep{storn1997} is applied to the first replicate of system zero in each small cell, for both targets and both endpoints. The error vector is parameterized as $e=\sqrt c\,v/\max(1,\|v\|)$ with $v\in[-1,1]^3$, which maps onto the likelihood ball: any admissible $e$ is obtained from $v=e/\sqrt c$. The search is over these three variables and $\lambda$, and the response is evaluated by an independent solve in the original physical coordinate with $\beta=0$, $K=a(1-q)/q$, $M=a+x^\top q$. The population multiplier is ten, the iteration limit is 150, the relative tolerance is $10^{-8}$, and a final polishing step is applied. Table~\ref{tab:global} gives its convergence status, endpoint differences and numbers of function evaluations.

\paragraph{Narrowing the scale interval.} Table~\ref{tab:scale} holds cell~4 fixed and varies only the external scale interval, with the same draws in every row.

\begin{table}[!htbp]\centering\footnotesize\setlength{\tabcolsep}{2.6pt}
\begin{tabular}{@{}lrrrrrr*{3}{>{\centering\arraybackslash}p{2.4em}}@{}}\toprule
& \multicolumn{3}{c}{Joint coverage} & \multicolumn{3}{c}{Mean width} & \multicolumn{3}{c}{False decisions}\\\cmidrule(lr){2-4}\cmidrule(lr){5-7}\cmidrule(l){8-10}
$a/S$ & S & R & P [95\% Wilson] & S & R & P & S & R & P\\\midrule
$[10^{-4},100]$ & 1.000 & 1.000 & 0.996 [0.990, 0.998] & .4386 & .3839 & .3253 & 0 & 0 & 0\\
$[0.05,0.2]$ & 1.000 & 0.999 & 0.974 [0.962, 0.982] & .3936 & .3334 & .2378 & 0 & 0 & 3\\
$[0.09,0.11]$ & 1.000 & 0.999 & 0.940 [0.924, 0.953] & .3753 & .3137 & .2133 & 0 & 1 & 8\\
$[0.1,0.1]$ & 1.000 & 0.999 & 0.933 [0.916, 0.947] & .3717 & .3099 & .2092 & 0 & 1 & 9\\
\bottomrule\end{tabular}
\caption{Cell 4 ($n=12$, $\sigma=.2$) with only the external scale interval varied; 1,000 observation vectors per row, the same draws in every row. Coverage is joint over both targets' responses; the bracketed interval is the 95\% Wilson interval for the profile's joint coverage. False decisions count determinate target--threshold decisions on the wrong side of the threshold, out of 6,000 target--threshold opportunities per method. The first row is the setting of the matched panel. The region column (R) uses the plug-in calibration, so its first-row width differs from the conservative value in Table~\ref{tab:region}.}\label{tab:scale}
\end{table}

\paragraph{Cost of the dual envelope.} Three mathematical relaxations can widen the region's interval: replacing $\mathcal Q$ by $\mathcal Q_i$ (Proposition~\ref{prop:pin}), bounding the coupled envelope by its Lagrangian dual (Remark~\ref{rem:dual}), and padding the cellwise maxima. Proposition~\ref{prop:gap} makes the dual exact under concavity; it does not remove the other two relaxations. Table~\ref{tab:gap} gives, for each condition, how often the inner problem is concave at the reported roots, the sum of its two largest coordinate nonconcavities, and the widths of the sharp rectangle, the reported dual interval and a multistart local-search reference. The reference keeps the step to $\mathcal Q_i$ and pins the target coordinate as the reported interval does, but replaces the dual and the padding by projected local search over the competitor block of $\mathcal Q_i$; its kept and price columns therefore measure the dual and the padding together, and say nothing about the step to $\mathcal Q_i$. Every point the reference evaluates is feasible, so its inner maximum never exceeds the exact one; in real arithmetic, up to the common root tolerance, its interval is therefore no wider than the exact interval on $\mathcal Q_i$. Consequently kept is a lower bound, and price an upper bound, on the same quantities measured against that exact interval.

\begin{table}[!htbp]\centering\footnotesize\setlength{\tabcolsep}{3pt}
\begin{tabular}{@{}rrrrrrrrrrr@{}}\toprule
& & \multicolumn{4}{c}{Inner problem at the reported roots} & \multicolumn{5}{c}{Interval width}\\\cmidrule(lr){3-6}\cmidrule(l){7-11}
Cell & $n$/$\sigma$ & concave & zero gap & NC mean & NC max & S & dual & ref. & kept & price\\\midrule
0 & 3/.05 & 50.0\% & 50\% & 3.10e-04 & 6.53e-04 & .1093 & .1079 & .1079 & 98.7\% & 0.02\%\\
1 & 3/.2 & 50.0\% & 50\% & 5.24e-03 & 1.32e-02 & .2306 & .2247 & .2243 & 93.2\% & 0.19\%\\
2 & 3/.2 & 50.0\% & 50\% & 5.87e-03 & 1.20e-02 & .1341 & .1314 & .1313 & 97.5\% & 0.05\%\\
3 & 12/.05 & 21.7\% & 0\% & 3.27e-04 & 6.33e-04 & .2072 & .1906 & .1880 & 86.4\% & 1.26\%\\
4 & 12/.2 & 1.4\% & 0\% & 6.16e-03 & 1.24e-02 & .4320 & .3743 & .3653 & 86.5\% & 2.09\%\\
5 & 30/.2 & 11.2\% & 0\% & 7.41e-03 & 2.64e-02 & .4657 & .4078 & .4029 & 92.3\% & 1.04\%\\
\bottomrule\end{tabular}
\caption{Cost of the dual envelope in Remark~\ref{rem:dual}. Concave: share of competitor coordinates whose $h_j$ is concave on the slab; zero gap: share of root evaluations in which all are concave, so Proposition~\ref{prop:gap} makes the dual exact and only the cellwise pad remains; NC: the sum $\xi_{(1)}+\xi_{(2)}$ of the two largest coordinate nonconcavities $\xi_j=\max[\operatorname{conc}(h_j)-h_j]$, in units of total abundance $S$, a descriptive measure of departure from concavity rather than a bound on the gap. These use 80 root evaluations per cell (five systems, four replicates, both targets and endpoints). Widths average 4 intervals per cell (two observations, both targets), a subsample of the 1{,}000 observations per condition in Table~\ref{tab:region}, so its S column differs from the Sharp column there: S is the sharp Bonferroni rectangle, dual the reported region interval, ref.\ the multistart local-search reference, which keeps the same product superset $\mathcal Q_i$ and replaces the dual and its padding by projected local search from eight starts. Kept is the share of the S-to-reference narrowing the dual retains; price is the dual's extra width over the reference as a percentage of the S width. Both compare with the reference only; they do not measure the step from $\mathcal Q$ to $\mathcal Q_i$. The region is computed with the plug-in calibration.}\label{tab:gap}
\end{table}

\paragraph{Departure from concavity.} Without concavity the dual bound of Remark~\ref{rem:dual} can be loose. The departure from concavity at the reported roots, $\xi_{(1)}+\xi_{(2)}$ for the two largest $\xi_j=\max_{|e|\le z_O}[\operatorname{conc}(h_j)(e)-h_j(e)]$ with $\operatorname{conc}(h_j)$ the smallest concave majorant, tracks noise rather than size: its mean (NC mean in Table~\ref{tab:gap}) is $5.2$--$5.9\times10^{-3}$, $6.2\times10^{-3}$ and $7.4\times10^{-3}$ units of total abundance at $n=3,12,30$ with $\sigma=0.2$, a factor of $1.3$--$1.4$ while $n$ grows tenfold. Section~\ref{sec:experiments} measures its cost in width.

\paragraph{Choice of shape.} Write $\tau=z_T/z_O$ and $\rho=R/\sqrt{\chi^2_n(.95)}$ before the common rescaling of Proposition~\ref{prop:cal}; only these ratios are fixed, and the default $(0.6,0.7)$ is fixed across all conditions. Table~\ref{tab:shape} sweeps all 30 shapes. Joint coverage is 1.000 for every shape in every condition on these 30 observations per condition. Every shape is calibrated to the same nominal level, so the shape changes width; its realized source coverage differs from nominal only by its own Monte Carlo calibration error (Appendix~\ref{app:region-math}). The width surface is not flat. The worst shape, $(\tau,\rho)=(1, 0.6)$ in condition 1, is 21.7\% wider than the Bonferroni rectangle, and at $n=12$ and $30$ only 13--17\% of shapes lie within one point of the best. The fixed default costs at most 0.98 points against the best shape in each condition (mean 0.37). The best shape is (0.7, 0.85) at $n=3$ and (0.6, 0.6) at $n=12$ and $30$; the default shares $\tau=0.6$ with the larger-$n$ optimum while its $\rho=0.7$ lies between the two. The fixed default narrows the intervals relative to the sharp rectangle in every tested condition.

\begin{table}[!htbp]\centering\footnotesize\setlength{\tabcolsep}{4pt}
\begin{tabular}{@{}lrrrrrr@{}}\toprule
& & \multicolumn{5}{c}{$\rho=R/\sqrt{\chi^2_n(.95)}$ before calibration}\\\cmidrule(l){3-7}
Cell ($n$/$\sigma$) & $\tau=z_T/z_O$ & 0.6 & 0.7 & 0.85 & 1.0 & $\infty$\\\midrule
0 (3/.05) & 0.45 & 1.26 & 1.13 & 1.07 & 1.05 & 1.05\\
 & 0.55 & 1.28 & 1.29 & 1.26 & 1.24 & 1.24\\
 & 0.6 & 1.08 & \underline{1.32} & 1.31 & 1.30 & 1.30\\
 & 0.7 & -0.13 & 1.08 & \textbf{1.34} & 1.33 & 1.33\\
 & 0.85 & -3.88 & -0.68 & 0.84 & 0.94 & 0.94\\
 & 1.0 & -8.78 & -4.11 & -0.65 & 0.01 & 0.04\\
\midrule
1 (3/.2) & 0.45 & 2.73 & 2.16 & 1.95 & 1.90 & 1.90\\
 & 0.55 & 2.95 & 2.85 & 2.71 & 2.67 & 2.67\\
 & 0.6 & 2.51 & \underline{3.00} & 2.94 & 2.90 & 2.90\\
 & 0.7 & -0.37 & 2.51 & \textbf{3.11} & 3.09 & 3.09\\
 & 0.85 & -9.53 & -1.69 & 2.01 & 2.24 & 2.24\\
 & 1.0 & -21.73 & -10.10 & -1.59 & 0.02 & 0.09\\
\midrule
2 (3/.2) & 0.45 & 1.72 & 1.29 & 1.25 & 1.24 & 1.24\\
 & 0.55 & 1.94 & 1.83 & 1.81 & 1.81 & 1.81\\
 & 0.6 & 1.66 & \underline{1.96} & 2.00 & 1.99 & 1.99\\
 & 0.7 & -0.40 & 1.66 & \textbf{2.16} & 2.15 & 2.15\\
 & 0.85 & -7.18 & -1.36 & 1.40 & 1.59 & 1.59\\
 & 1.0 & -16.56 & -7.61 & -1.18 & 0.01 & 0.06\\
\midrule
3 (12/.05) & 0.45 & 6.44 & 5.25 & 3.63 & 2.19 & 0.29\\
 & 0.55 & 8.05 & 7.15 & 5.82 & 4.65 & 3.10\\
 & 0.6 & \textbf{8.31} & \underline{7.72} & 6.51 & 5.43 & 4.01\\
 & 0.7 & 7.14 & 7.85 & 6.88 & 5.94 & 4.69\\
 & 0.85 & 3.04 & 5.51 & 5.24 & 4.40 & 3.28\\
 & 1.0 & -2.11 & 1.55 & 1.91 & 1.12 & 0.05\\
\midrule
4 (12/.2) & 0.45 & 10.35 & 8.25 & 4.94 & 1.53 & -3.19\\
 & 0.55 & 13.06 & 11.56 & 9.26 & 7.10 & 3.96\\
 & 0.6 & \textbf{13.51} & \underline{12.53} & 10.47 & 8.58 & 5.95\\
 & 0.7 & 11.58 & 12.76 & 11.13 & 9.55 & 7.38\\
 & 0.85 & 4.85 & 8.90 & 8.45 & 7.07 & 5.22\\
 & 1.0 & -3.36 & 2.46 & 3.04 & 1.78 & 0.07\\
\midrule
5 (30/.2) & 0.45 & 9.89 & 9.31 & 8.45 & 7.62 & 5.73\\
 & 0.55 & 12.51 & 12.06 & 11.41 & 10.77 & 9.33\\
 & 0.6 & \textbf{13.03} & \underline{12.72} & 12.13 & 11.56 & 10.27\\
 & 0.7 & 11.34 & 11.99 & 11.48 & 10.99 & 9.88\\
 & 0.85 & 5.46 & 7.66 & 7.28 & 6.84 & 5.86\\
 & 1.0 & -1.44 & 1.69 & 1.40 & 0.99 & 0.06\\
\bottomrule\end{tabular}
\caption{Width reduction (\%) against the sharp Bonferroni rectangle for every region shape, each recalibrated to joint level $0.95$ (up to Monte Carlo error) by Proposition~\ref{prop:cal}, on the same 30 observations per condition (two targets). These are a subsample of the 1{,}000 per condition in Table~\ref{tab:add-widths}, so the default-shape values differ slightly from its plug-in region column. Bold: best shape in the condition; underlined: the fixed default $(0.6,0.7)$. Negative values are wider than the rectangle.}\label{tab:shape}
\end{table}

\subsection{Mechanism, scale price and robustness of the jointly calibrated region}\label{app:region-math}
The analyses in this subsection use the plug-in calibration of the region (Appendix~\ref{app:add-cal} compares it with the conservative calibration).

The shape is fixed at $(\tau,\rho)=(0.6,0.7)$ with $\alpha_S=0.05$, and the systems come from the same generator as in the matched panel.

\paragraph{Where the narrowing comes from.} On $1.2\times10^7$ fresh draws the Bonferroni rectangle's realized joint coverage is 0.95083--0.95118 for $n=3$--$60$, equal to $(1-\alpha_S/n)^n$ within Monte Carlo error, so it exceeds the nominal level by only 0.08--0.12 points; the narrowing does not come from recovered coverage. As a local diagnostic, we linearize the pooled term at the reported root: to first order the bound then depends on the error set only through its support function along the pooled term's gradient. The pooled term is nonlinear and we give no bound on the remainder, so this diagnostic explains the observed widths but does not characterize them. Table~\ref{tab:mechanism} compares that support for the region's competitor block with the Bonferroni rectangle's and shows two regimes in the panel's designs. At $n=3$ the norm cap never binds and the competitor block is 23--38\% looser than the rectangle; the gain comes from the tighter target slab, $z_T/z_S=2.239/2.394=0.935$. From $n=12$ the cap binds at 71--100\% of reported roots and makes the competitor block 19--25\% tighter. In the broad-increase design of Table~\ref{tab:nsweep}, with two requested targets, the support ratio at $\sigma=0.2$ falls below one between $n=4$ and $n=6$.

\begin{table}[!htbp]\centering\footnotesize
\begin{tabular}{@{}rrrrr@{}}\toprule
Cell & $n$/$\sigma$ & Participation ratio & Support ratio & Cap binds\\\midrule
0 & 3/.05 & 0.734 & 1.313 & 0\%\\
1 & 3/.2 & 0.819 & 1.230 & 0\%\\
2 & 3/.2 & 0.661 & 1.377 & 0\%\\
3 & 12/.05 & 0.701 & 0.750 & 100\%\\
4 & 12/.2 & 0.692 & 0.761 & 100\%\\
5 & 30/.2 & 0.238 & 0.813 & 71\%\\
\bottomrule\end{tabular}
\caption{Geometry of the narrowing at the reported roots of the matched panel: four systems, three observations each, both targets and both endpoints. Participation ratio $\|g\|_1^2/(m\|g\|_2^2)$ of the pooled-term gradient $g$ over the $m=n-1$ competitors (1: spread evenly; $1/m$: one coordinate). Support ratio: $\max_e g^\top e$ over the region's competitor block divided by the same over the Bonferroni rectangle's; below one the region is tighter in that direction. Cap binds: share of roots at which the norm cap is active.}\label{tab:mechanism}
\end{table}

\paragraph{Larger systems.} Table~\ref{tab:nsweep} extends $n$ beyond the panel in a broad-increase design (systems as in cells 0 and 1, $a/S\in[10^{-4},100]$, nine observations per point). In this design the region's gain over the sharp rectangle grows with $n$, to 22.77\% at $n=96$ and $\sigma=0.2$. Multiplying one abundance by twenty, the panel's dominant design, changes the gain by at most 0.28 points anywhere in the sweep (22.73\% at $n=96$), so the gain does not depend on evenly spread abundances. The requested target count is held at two, so $k/n$ falls from $2/3$ to $2/96$ across the sweep. At fixed $k/n=1/6$ the gain does not grow with $n$ but declines: 12.59, 11.00 and 10.12\% at $n=24$, $48$ and $96$. At fixed $n=48$, raising $k$ from 2 to 24 takes it from 20.09\% to 3.87\% (Table~\ref{tab:ksweep}), consistent with the calibration widening every requested target slab ($z_T$ rises from 2.285 to 3.067), the same mechanism Table~\ref{tab:mechanism} describes. With three systems and three observations per row, these sweeps support the direction of the pattern, namely that the gain falls as $k/n$ rises and does not grow with $n$ at fixed $k/n$, but they are too small to support a precise rate. Changing the requested count also changes which responses enter the width average, so the comparison does not isolate the slab-widening mechanism.

\begin{table}[!htbp]\centering\footnotesize
\begin{tabular}{@{}rrrrr@{}}\toprule
& \multicolumn{2}{c}{Gain over sharp (\%)} & & \\\cmidrule(lr){2-3}
$n$ & $\sigma=0.05$ & $\sigma=0.2$ & Support ratio, $\sigma=0.2$ & Gain, dominant, $\sigma=0.2$\\\midrule
3 & 1.33 & 2.96 & 1.224 & 3.05\\
4 & 2.44 & 5.94 & 1.053 & 6.22\\
6 & 3.85 & 8.99 & 0.911 & 9.07\\
8 & 4.87 & 11.19 & 0.818 & 11.04\\
12 & 5.99 & 13.85 & 0.753 & 14.03\\
16 & 6.66 & 14.83 & 0.723 & 14.80\\
24 & 7.83 & 17.62 & 0.654 & 17.69\\
32 & 8.39 & 18.24 & 0.640 & 18.23\\
48 & 9.33 & 20.09 & 0.596 & 20.01\\
64 & 9.94 & 21.33 & 0.573 & 21.30\\
96 & 10.69 & 22.77 & 0.534 & 22.73\\
\bottomrule\end{tabular}
\caption{Region versus sharp rectangle in the broad-increase design with $k=2$ requested targets at every $n$, so $k/n$ falls as $n$ grows; three systems and three observations per row; gain is the ratio of mean widths. Dominant multiplies the first abundance by twenty. Joint coverage is 1.000 at every point for both methods.}\label{tab:nsweep}
\end{table}

\begin{table}[!htbp]\centering\footnotesize
\begin{tabular}{@{}rrrrr@{}}\toprule
$n$ & $k$ & $k/n$ & $z_T$ & Gain over sharp (\%)\\\midrule
48 & 2 & 0.042 & 2.285 & 20.09\\
48 & 3 & 0.062 & 2.405 & 17.67\\
48 & 4 & 0.083 & 2.504 & 15.59\\
48 & 6 & 0.125 & 2.640 & 12.98\\
48 & 8 & 0.167 & 2.733 & 11.00\\
48 & 12 & 0.250 & 2.860 & 8.42\\
48 & 16 & 0.333 & 2.946 & 6.47\\
48 & 24 & 0.500 & 3.067 & 3.87\\
\midrule
24 & 4 & 0.167 & 2.492 & 12.59\\
48 & 8 & 0.167 & 2.733 & 11.00\\
96 & 16 & 0.167 & 2.948 & 10.12\\
\bottomrule\end{tabular}
\caption{Region versus sharp rectangle as the requested target count $k$ varies: broad-increase design, $\sigma=0.2$, $a/S\in[10^{-4},100]$, three systems and three observations per row, requested targets at evenly spaced indices. Upper block: $n=48$. Lower block: fixed $k/n=1/6$. $z_T$ is the calibrated target slab. Joint coverage is 1.000 at every point for both methods.}\label{tab:ksweep}
\end{table}

\paragraph{The price of the unknown scale.} Table~\ref{tab:scaleprice} replaces each condition's external scale interval by $a/S\in[0.1/f,0.1f]$ around the true $0.1$, so $f=1$ is an oracle that knows the scale. Not knowing it costs a factor of 1.24--4.59 in region width at $f=1000$, most of it within the first order of magnitude. The interval $[10^{-4},100]$ used by four conditions is $f=1000$. For these four conditions, widening the scale interval from $f=100$ to $f=1000$ increases mean width by only 0.4--1.9\%, indicating little additional sensitivity over this tested range. Cells 2 and 5 use $f=10$. Knowing the scale narrows the response intervals, but its effect on the region method's relative gain varies by condition: the gain increases in four conditions and decreases in cells 1 and 2 (Table~\ref{tab:scalegain}). Joint coverage is 1.000 for both methods at every point.

\begin{table}[!htbp]\centering\footnotesize
\begin{tabular}{@{}lrrrrrr@{}}\toprule
$f$ & Cell 0 & Cell 1 & Cell 2 & Cell 3 & Cell 4 & Cell 5\\\midrule
1 (oracle) & 1.000 & 1.000 & 1.000 & 1.000 & 1.000 & 1.000\\
3.16 & 2.622 & 1.446 & 2.405 & 1.586 & 1.117 & 1.316\\
10 & 3.764 & 1.775 & \underline{3.507} & 2.039 & 1.190 & \underline{1.589}\\
100 & 4.500 & 1.988 & 4.351 & 2.357 & 1.237 & 1.764\\
1e+03 & \underline{4.587} & \underline{2.013} & 4.462 & \underline{2.396} & \underline{1.242} & 1.783\\
\bottomrule\end{tabular}
\caption{Region width as a multiple of its width at the true scale ($f=1$), nine observations per entry. Underlined: the scale interval each condition uses in the matched panel.}\label{tab:scaleprice}
\end{table}

\begin{table}[!htbp]\centering\footnotesize
\begin{tabular}{@{}rrrr@{}}\toprule
Cell & Panel $f$ & Gain at panel interval (\%) & Gain at true scale (\%)\\\midrule
0 & 1000 & 1.33 & 1.77\\
1 & 1000 & 2.96 & 2.03\\
2 & 10 & 1.99 & 0.49\\
3 & 1000 & 7.73 & 17.99\\
4 & 1000 & 12.53 & 16.82\\
5 & 10 & 12.52 & 18.86\\
\bottomrule\end{tabular}
\caption{Region's width reduction against the sharp rectangle with each condition's own scale interval and with the scale known, nine observations per entry, so values at the panel interval differ slightly from the plug-in values in Table~\ref{tab:add-widths}.}\label{tab:scalegain}
\end{table}

\paragraph{Monte Carlo calibration error.} The calibration in Proposition~\ref{prop:cal} is fitted on $2\times10^5$ draws. On $1.2\times10^7$ fresh draws (standard error $6.3\times10^{-5}$) the realized source coverage of the implemented region is 0.9493--0.9506 for $n=3$--$60$, for the default shape and for the jointly calibrated rectangle, within $6.7\times10^{-4}$ of $0.95$. These deviations are the Monte Carlo calibration error of the implemented constants: the implemented region is calibrated approximately, and Appendix~\ref{app:region} states how this changes its coverage guarantee. Refitting the jointly calibrated rectangle at $2\times10^5$, $2\times10^6$ and $8\times10^6$ draws gives realized levels 0.94965, 0.94979, 0.94996 at $n=12$ and 0.94943, 0.95026, 0.95010 at $n=60$, each measured on $4\times10^6$ draws; the realized level converges to $0.95$ as $m$ grows, though not monotonically at $n=60$.

\paragraph{Misspecified errors.} When the Gaussian calibration is kept and unit-variance errors are drawn from $t_5$, $t_3$, a 10\% contaminated normal, a Laplace and a skewed lognormal law, the region's geometric level $\Pr\{e\in\mathcal Q\}$ ($2\times10^6$ draws) falls from 0.950 to 0.911 at $n=3$ and to 0.699 at $n=30$. The reported intervals degrade far less: over the six conditions and six laws (the Gaussian law and these five), with 100 observations per entry, 26 of 36 region entries cover the joint response in every observation and the rest in 98 or 99 of 100. This is a preliminary check that can detect gross failure only: 100/100, 99/100 and 98/100 give one-sided 95\% lower confidence bounds of 0.970, 0.953, 0.938, so it cannot show that the nominal level holds. The coverage guarantee of Proposition~\ref{thm:report} still requires the Gaussian measurement model.

\subsection{Noisy-source calibration panel}\label{app:caldesign}
Five $n=10$ diffuse systems with $b=0$ are used to predict a mixed intervention on targets $0,3,7$. Each system and condition uses exactly one scalar calibration-target readout, whose index is $0,3,7,0,3$ across the five systems, so no system has three simultaneous calibration readouts. Targets $0,3,7$ are the three future prediction coordinates. The identity of the calibration target varies across systems but is not crossed with the system. The calibration design multiplies either every abundance (broad) or the calibrated target and its next index (sparse) by one of $1,1.001,1.05,1.25,2,3$. For each of two SDs, $0.05,0.20$, there are 100 independent source/target measurement pairs per system, shared across designs. The source vector and the calibration-target observation have independent noise with the same SD within a condition. The calibration does not use the outcome of the future intervention.

The no-calibration method uses $\alpha_S=.05$. A pre-calibration baseline uses $\alpha_S=.025$, matching the source rectangle of noisy calibration, which uses $\alpha_S=.025$, $\alpha_C=.025$. Exact-source calibration is an oracle with the true $q$ and $\alpha_C=.05$. All methods have the same externally supplied $a/S\in[10^{-4},100]$ and, where applicable, the same observed calibration value. The oracle's exact-source scale interval is intersected with this restriction, so an empty intersection stays empty, and an infinite endpoint is kept rather than replaced by a numerical cap. We distinguish improvement over the full-budget no-calibration procedure from improvement relative to the split-budget source region. The former can be negative even when calibration shrinks the latter.

Every condition has 500 observation pairs across five systems. The broad and sparse designs and the perturbation strengths share measurements, so they are not independent replications. We report joint three-target coverage over all outcomes, unconditional width, width conditional on a nonempty set, median widths, abstention and false-decision rates, the numbers of empty sets and of full-range intervals, the widths of the compatible scale intervals, and how often these touch either external boundary. Because the external restriction is finite, no reported interval is intrinsically unbounded; an interval that touches an external boundary is limited by that restriction, which is not evidence of strong calibration.

\subsection{Graded sensitivity and failure cases}\label{app:sensitivity}
Five diffuse $n=12$, $b=0$ systems use a mixed future intervention, targets $0,3,7$, logit SD $.20$ and 200 paired observation vectors each. Global affinity changes multiply all $K_j$ by $1,1.05,1.10,1.25,1.50,2$ after intervention; subset changes multiply only target indices $0,3,7$. Loading drift is $\delta/M\in\{-.20,-.10,-.05,0,.05,.10,.20\}$, evaluated against an assumed drift interval of either zero or $[-.01S,.01S]$. The true post-intervention pool is solved with the actual $\delta$ and stays positive. Whether each drift lies in the assumed interval is determined separately for each system.

Background severity $s\in\{0,.01,.05,.10,.25,.50\}$ changes $\beta$ after intervention by $sM/f_0$, leaving source parameters fixed. Omitted-competitor severity uses baseline abundance $sS$, affinity $.5$ and intervention abundance $2sS$. Its baseline occupancy $sS/(1+.5)$ is added to the true source pool, and its full saturable term appears in the true intervention equation. The reduced model used for inference omits this competitor. The altered source and intervention truths therefore remain physically consistent with each other. The zero-severity cases obey the model; the other affinity, background and omitted-mass cases violate its invariance or completeness assumptions. The noise and the computed intervals are the same across these truths, so counts at different severities are paired evaluations, not independent replications.

The failure experiments use three equal abundances of four, doubled under intervention, true $a=1.2$, and external $a\in[.0012,1200]$. Every case has 200 observation vectors. The source logit centers and SDs are: ordinary $(-2,.2)$; low occupancy $(-12,.2)$; extreme low/high $(\mp800,.2)$; negative drift $(-2,.5)$; near boundary $(-2,.2)$. The assumed $\delta/S$ intervals are zero for the ordinary and extreme cases, $[-.001,0]$ for low occupancy, $[-.12,0]$ for negative drift, and $[-.075,0]$ for near boundary. The true drift is zero in all cases. The extreme source fractions are interior in real arithmetic but saturate in float64. The low-occupancy and negative-drift rectangles may contain invalid candidate pools even though the true model is valid.

\subsection{Metrics, paired uncertainty and runtime}\label{app:metrics}
For $m$ observation vectors in one fixed system, joint coverage is $m^{-1}\sum_b\mathbf1\{q'_{i}\in[L_{bi},U_{bi}]\ \forall i\in\mathcal I\}$. Marginal coverage averages the same inclusion indicators over targets within each vector. Width averages $U_{bi}-L_{bi}$ over targets, then over observations. Empty sets contribute zero width and zero coverage; full-range intervals contribute width one and coverage one. A width conditional on a nonempty set excludes only the empty sets, is labeled as conditional, and is reported together with the corresponding count. The abstention rate averages undetermined decisions over the specified targets and the three thresholds $.25,.5,.75$; false decisions are counted separately. Target--threshold pairs are not independent sampling units.

The precision of each system's coverage estimate is given by Wilson's nominal 95\% score interval \citep{wilson1927}, whose binomial coverage is approximate. With $\hat p=k/m$, $z=\Phi^{-1}(.975)$, its center is $(\hat p+z^2/(2m))/(1+z^2/m)$ and half-width is $z\sqrt{\hat p(1-\hat p)/m+z^2/(4m^2)}/(1+z^2/m)$. Across the five systems we report the mean of the per-system statistic together with the minimum and maximum of the five values, because five generated systems do not support a parametric interval. Figures show the sample SD. The range describes variability over the generated systems and is not a confidence statement about the population of systems the simulator generates. The range is degenerate when all five coverage estimates are one; the system-level Wilson intervals still express the Monte Carlo uncertainty of the measurements. Cells that share physical systems cannot be pooled as independent groups.

Method differences are paired within each observation. Absolute sharpening is $W_C-W_S$ and relative sharpening is $(W_C-W_S)/W_C$, each averaged within system. A ratio of overall mean widths is a different statistic and is labeled as such. Two widths are treated as equal when their absolute difference is below $10^{-8}$. Calibration contrasts likewise use shared source and target noise.

Timings are single-threaded and cover the numerical computation only. The runtime panel varies $n\in\{10,100,1000\}$ and the requested $k\in\{1,5,n\}$, with a separate common-shift computation and ten repetitions of each. Roots are computed in float64 with the tolerances in Appendix~\ref{app:numerics}. The all-target cost is quadratic in $n$ at a fixed iteration scale.
\section{Additional numerical results}\label{app:results}
This appendix gives the detailed tables and figures for the numerical experiments: the matched method comparison and its individual systems, the uncertainty budgets and point diagnostics, all calibration conditions, and the sensitivity, failure and computational-scaling studies. The main comparisons use paired observations and fixed target sets; counts and uncertainty definitions follow Appendix~\ref{app:metrics}.
\begin{center}\begin{minipage}{\columnwidth}\centering

\begin{tabular}{@{}lrrr@{}}
\toprule
Cell & Widths C / S / P & Cov. P & ms P\\\midrule
0 & 0.104 / 0.103 / 0.101 & 1.000 & 76.5\\
1 & 0.183 / 0.182 / 0.173 & 1.000 & 65.0\\
2 & 0.157 / 0.157 / 0.151 & 1.000 & 45.7\\
3 & 0.209 / 0.207 / 0.175 & 1.000 & 66.3\\
4 & 0.447 / 0.439 / 0.325 & 0.996 & 80.7\\
5 & 0.520 / 0.454 / 0.346 & 0.998 & 53.0\\
\bottomrule
\end{tabular}
\captionof{table}{Matched two-target intervals, in the condition order of Figure~\ref{fig:comparison}. C: conservative, S: sharp, P: local profile. Rows average five system means; time is per observation vector. System-level ranges are in Table~\ref{tab:allB}.}\label{tab:comparison}

\end{minipage}\end{center}

\paragraph{Timing of the jointly calibrated region.}\label{app:regiontiming} The region's runtime in Section~\ref{sec:experiments} is measured on the matched panel's 6,000 observation vectors (Table~\ref{tab:region}), with all four methods timed on each vector on a single thread. Weighting the six conditions equally (1,000 vectors each), the mean times per vector are 2.22, 4.07, 99.23 and 59.49\,ms for conservative, sharp, region and profile, so the region costs 24.4 times the sharp bounds; per condition the region takes 90.8--114.6\,ms, sharp 3.07--5.38\,ms and profile 40.7--77.2\,ms. The times in Tables~\ref{tab:comparison} and~\ref{tab:allB} come from a separate timing of the matched methods without the region on the same 6,000 vectors, with condition means 4.58\,ms for sharp and 64.53\,ms for profile, and are not combined with the times above.
\subsection{Matched methods and individual systems}

\begin{longtable}{lrrrrr}

\toprule
Cell & Method & Coverage [interval] & Width [interval] & ms & F\\\midrule\endfirsthead
\toprule
Cell & Method & Coverage [interval] & Width [interval] & ms & F\\\midrule\endhead
\midrule\multicolumn{6}{r}{Table~\ref{tab:allB} continues on the next page.}\\
\endfoot
\endlastfoot
0 & conservative & 1.000 [1.000,1.000] & 0.104 [0.088,0.118] & 2.04 & 0\\
0 & generic & 1.000 [1.000,1.000] & 0.103 [0.087,0.117] & 60.25 & 40\\
0 & profile & 1.000 [1.000,1.000] & 0.101 [0.085,0.115] & 76.53 & 77\\
0 & sharp & 1.000 [1.000,1.000] & 0.103 [0.087,0.117] & 3.72 & 0\\
1 & conservative & 1.000 [1.000,1.000] & 0.183 [0.155,0.208] & 2.17 & 0\\
1 & generic & 1.000 [1.000,1.000] & 0.182 [0.153,0.206] & 62.22 & 27\\
1 & profile & 1.000 [1.000,1.000] & 0.173 [0.146,0.197] & 65.03 & 111\\
1 & sharp & 1.000 [1.000,1.000] & 0.182 [0.153,0.206] & 3.98 & 0\\
2 & conservative & 1.000 [1.000,1.000] & 0.157 [0.106,0.201] & 2.85 & 0\\
2 & generic & 1.000 [1.000,1.000] & 0.157 [0.106,0.201] & 46.01 & 0\\
2 & profile & 1.000 [1.000,1.000] & 0.151 [0.102,0.193] & 45.65 & 18\\
2 & sharp & 1.000 [1.000,1.000] & 0.157 [0.106,0.201] & 5.39 & 0\\
3 & conservative & 1.000 [1.000,1.000] & 0.209 [0.183,0.245] & 1.72 & 0\\
3 & profile & 1.000 [1.000,1.000] & 0.175 [0.148,0.209] & 66.28 & 0\\
3 & sharp & 1.000 [1.000,1.000] & 0.207 [0.180,0.240] & 3.17 & 0\\
4 & conservative & 1.000 [1.000,1.000] & 0.447 [0.409,0.484] & 2.74 & 0\\
4 & profile & 0.996 [0.985,1.000] & 0.325 [0.301,0.358] & 80.71 & 6\\
4 & sharp & 1.000 [1.000,1.000] & 0.439 [0.407,0.469] & 5.15 & 0\\
5 & conservative & 1.000 [1.000,1.000] & 0.520 [0.486,0.532] & 3.27 & 0\\*
5 & profile & 0.998 [0.990,1.000] & 0.346 [0.314,0.357] & 52.97 & 4\\*
5 & sharp & 1.000 [1.000,1.000] & 0.454 [0.425,0.465] & 6.09 & 0\\*
\captionbottomrule
\caption{Every matched cell and method. Five systems and 1,000 vectors per row; brackets give the minimum and maximum of the five system values for coverage and width. Marginal coverage and individual Wilson intervals follow in the system-level table. F is the number of failed starts, not failed endpoint reports. Times (ms) are from the timing of the matched methods without the region; the region is timed separately on the same vectors (Appendix~\ref{app:regiontiming}).}\label{tab:allB}\\
\end{longtable}

\begin{longtable}{lrrrrrrr}

\toprule
Cell & System & Method & Joint [95\% MC] & Marg. & Width & A & F\\\midrule\endfirsthead
\toprule
Cell & System & Method & Joint [95\% MC] & Marg. & Width & A & F\\\midrule\endhead
\midrule\multicolumn{8}{r}{Table~\ref{tab:Bsystems} continues on the next page.}\\
\endfoot
\endlastfoot
0 & 0 & conservative & 1.000 [0.981,1.000] & 1.000 & 0.097 & 0.000 & 0\\
0 & 0 & generic & 1.000 [0.981,1.000] & 1.000 & 0.096 & 0.000 & 0\\
0 & 0 & profile & 1.000 [0.981,1.000] & 1.000 & 0.094 & 0.000 & 7\\
0 & 0 & sharp & 1.000 [0.981,1.000] & 1.000 & 0.096 & 0.000 & 0\\
0 & 1 & conservative & 1.000 [0.981,1.000] & 1.000 & 0.109 & 0.000 & 0\\
0 & 1 & generic & 1.000 [0.981,1.000] & 1.000 & 0.108 & 0.000 & 0\\
0 & 1 & profile & 1.000 [0.981,1.000] & 1.000 & 0.106 & 0.000 & 16\\
0 & 1 & sharp & 1.000 [0.981,1.000] & 1.000 & 0.108 & 0.000 & 0\\
0 & 2 & conservative & 1.000 [0.981,1.000] & 1.000 & 0.118 & 0.000 & 0\\
0 & 2 & generic & 1.000 [0.981,1.000] & 1.000 & 0.117 & 0.000 & 0\\
0 & 2 & profile & 1.000 [0.981,1.000] & 1.000 & 0.115 & 0.000 & 22\\
0 & 2 & sharp & 1.000 [0.981,1.000] & 1.000 & 0.117 & 0.000 & 0\\
0 & 3 & conservative & 1.000 [0.981,1.000] & 1.000 & 0.088 & 0.000 & 0\\
0 & 3 & generic & 1.000 [0.981,1.000] & 1.000 & 0.087 & 0.000 & 0\\
0 & 3 & profile & 1.000 [0.981,1.000] & 1.000 & 0.085 & 0.000 & 15\\
0 & 3 & sharp & 1.000 [0.981,1.000] & 1.000 & 0.087 & 0.000 & 0\\
0 & 4 & conservative & 1.000 [0.981,1.000] & 1.000 & 0.107 & 0.008 & 0\\
0 & 4 & generic & 1.000 [0.981,1.000] & 1.000 & 0.107 & 0.008 & 40\\
0 & 4 & profile & 1.000 [0.981,1.000] & 1.000 & 0.104 & 0.003 & 17\\
0 & 4 & sharp & 1.000 [0.981,1.000] & 1.000 & 0.107 & 0.008 & 0\\
1 & 0 & conservative & 1.000 [0.981,1.000] & 1.000 & 0.173 & 0.057 & 0\\
1 & 0 & generic & 1.000 [0.981,1.000] & 1.000 & 0.171 & 0.056 & 0\\
1 & 0 & profile & 1.000 [0.981,1.000] & 1.000 & 0.163 & 0.048 & 20\\
1 & 0 & sharp & 1.000 [0.981,1.000] & 1.000 & 0.171 & 0.056 & 0\\
1 & 1 & conservative & 1.000 [0.981,1.000] & 1.000 & 0.193 & 0.139 & 0\\
1 & 1 & generic & 1.000 [0.981,1.000] & 1.000 & 0.191 & 0.138 & 0\\
1 & 1 & profile & 1.000 [0.981,1.000] & 1.000 & 0.182 & 0.122 & 30\\
1 & 1 & sharp & 1.000 [0.981,1.000] & 1.000 & 0.191 & 0.138 & 0\\
1 & 2 & conservative & 1.000 [0.981,1.000] & 1.000 & 0.208 & 0.201 & 0\\
1 & 2 & generic & 1.000 [0.981,1.000] & 1.000 & 0.206 & 0.201 & 1\\
1 & 2 & profile & 1.000 [0.981,1.000] & 1.000 & 0.197 & 0.190 & 27\\
1 & 2 & sharp & 1.000 [0.981,1.000] & 1.000 & 0.206 & 0.201 & 0\\
1 & 3 & conservative & 1.000 [0.981,1.000] & 1.000 & 0.155 & 0.098 & 0\\
1 & 3 & generic & 1.000 [0.981,1.000] & 1.000 & 0.153 & 0.096 & 0\\
1 & 3 & profile & 1.000 [0.981,1.000] & 1.000 & 0.146 & 0.086 & 11\\
1 & 3 & sharp & 1.000 [0.981,1.000] & 1.000 & 0.153 & 0.096 & 0\\
1 & 4 & conservative & 1.000 [0.981,1.000] & 1.000 & 0.188 & 0.149 & 0\\
1 & 4 & generic & 1.000 [0.981,1.000] & 1.000 & 0.187 & 0.149 & 26\\
1 & 4 & profile & 1.000 [0.981,1.000] & 1.000 & 0.177 & 0.141 & 23\\
1 & 4 & sharp & 1.000 [0.981,1.000] & 1.000 & 0.187 & 0.149 & 0\\
2 & 0 & conservative & 1.000 [0.981,1.000] & 1.000 & 0.132 & 0.000 & 0\\
2 & 0 & generic & 1.000 [0.981,1.000] & 1.000 & 0.132 & 0.000 & 0\\
2 & 0 & profile & 1.000 [0.981,1.000] & 1.000 & 0.127 & 0.000 & 2\\
2 & 0 & sharp & 1.000 [0.981,1.000] & 1.000 & 0.132 & 0.000 & 0\\
2 & 1 & conservative & 1.000 [0.981,1.000] & 1.000 & 0.201 & 0.072 & 0\\
2 & 1 & generic & 1.000 [0.981,1.000] & 1.000 & 0.201 & 0.072 & 0\\
2 & 1 & profile & 1.000 [0.981,1.000] & 1.000 & 0.193 & 0.056 & 2\\
2 & 1 & sharp & 1.000 [0.981,1.000] & 1.000 & 0.201 & 0.072 & 0\\
2 & 2 & conservative & 1.000 [0.981,1.000] & 1.000 & 0.175 & 0.040 & 0\\
2 & 2 & generic & 1.000 [0.981,1.000] & 1.000 & 0.175 & 0.040 & 0\\
2 & 2 & profile & 1.000 [0.981,1.000] & 1.000 & 0.168 & 0.032 & 10\\
2 & 2 & sharp & 1.000 [0.981,1.000] & 1.000 & 0.175 & 0.040 & 0\\
2 & 3 & conservative & 1.000 [0.981,1.000] & 1.000 & 0.171 & 0.036 & 0\\
2 & 3 & generic & 1.000 [0.981,1.000] & 1.000 & 0.171 & 0.036 & 0\\
2 & 3 & profile & 1.000 [0.981,1.000] & 1.000 & 0.164 & 0.027 & 1\\
2 & 3 & sharp & 1.000 [0.981,1.000] & 1.000 & 0.171 & 0.036 & 0\\
2 & 4 & conservative & 1.000 [0.981,1.000] & 1.000 & 0.106 & 0.000 & 0\\
2 & 4 & generic & 1.000 [0.981,1.000] & 1.000 & 0.106 & 0.000 & 0\\
2 & 4 & profile & 1.000 [0.981,1.000] & 1.000 & 0.102 & 0.000 & 3\\
2 & 4 & sharp & 1.000 [0.981,1.000] & 1.000 & 0.106 & 0.000 & 0\\
3 & 0 & conservative & 1.000 [0.981,1.000] & 1.000 & 0.245 & 0.333 & 0\\
3 & 0 & profile & 1.000 [0.981,1.000] & 1.000 & 0.209 & 0.333 & 0\\
3 & 0 & sharp & 1.000 [0.981,1.000] & 1.000 & 0.240 & 0.333 & 0\\
3 & 1 & conservative & 1.000 [0.981,1.000] & 1.000 & 0.183 & 0.167 & 0\\
3 & 1 & profile & 1.000 [0.981,1.000] & 1.000 & 0.148 & 0.167 & 0\\
3 & 1 & sharp & 1.000 [0.981,1.000] & 1.000 & 0.180 & 0.167 & 0\\
3 & 2 & conservative & 1.000 [0.981,1.000] & 1.000 & 0.213 & 0.297 & 0\\
3 & 2 & profile & 1.000 [0.981,1.000] & 1.000 & 0.178 & 0.264 & 0\\
3 & 2 & sharp & 1.000 [0.981,1.000] & 1.000 & 0.212 & 0.297 & 0\\
3 & 3 & conservative & 1.000 [0.981,1.000] & 1.000 & 0.186 & 0.171 & 0\\
3 & 3 & profile & 1.000 [0.981,1.000] & 1.000 & 0.154 & 0.024 & 0\\
3 & 3 & sharp & 1.000 [0.981,1.000] & 1.000 & 0.185 & 0.166 & 0\\
3 & 4 & conservative & 1.000 [0.981,1.000] & 1.000 & 0.221 & 0.333 & 0\\
3 & 4 & profile & 1.000 [0.981,1.000] & 1.000 & 0.184 & 0.333 & 0\\
3 & 4 & sharp & 1.000 [0.981,1.000] & 1.000 & 0.216 & 0.333 & 0\\
4 & 0 & conservative & 1.000 [0.981,1.000] & 1.000 & 0.484 & 0.639 & 0\\
4 & 0 & profile & 1.000 [0.981,1.000] & 1.000 & 0.358 & 0.388 & 1\\
4 & 0 & sharp & 1.000 [0.981,1.000] & 1.000 & 0.469 & 0.583 & 0\\
4 & 1 & conservative & 1.000 [0.981,1.000] & 1.000 & 0.422 & 0.623 & 0\\
4 & 1 & profile & 1.000 [0.981,1.000] & 1.000 & 0.301 & 0.403 & 0\\
4 & 1 & sharp & 1.000 [0.981,1.000] & 1.000 & 0.414 & 0.591 & 0\\
4 & 2 & conservative & 1.000 [0.981,1.000] & 1.000 & 0.453 & 0.615 & 0\\
4 & 2 & profile & 0.995 [0.972,0.999] & 0.998 & 0.331 & 0.415 & 1\\
4 & 2 & sharp & 1.000 [0.981,1.000] & 1.000 & 0.451 & 0.614 & 0\\
4 & 3 & conservative & 1.000 [0.981,1.000] & 1.000 & 0.409 & 0.601 & 0\\
4 & 3 & profile & 0.985 [0.957,0.995] & 0.993 & 0.302 & 0.472 & 2\\
4 & 3 & sharp & 1.000 [0.981,1.000] & 1.000 & 0.407 & 0.601 & 0\\
4 & 4 & conservative & 1.000 [0.981,1.000] & 1.000 & 0.466 & 0.581 & 0\\
4 & 4 & profile & 1.000 [0.981,1.000] & 1.000 & 0.335 & 0.409 & 2\\
4 & 4 & sharp & 1.000 [0.981,1.000] & 1.000 & 0.452 & 0.557 & 0\\
5 & 0 & conservative & 1.000 [0.981,1.000] & 1.000 & 0.532 & 0.740 & 0\\
5 & 0 & profile & 1.000 [0.981,1.000] & 1.000 & 0.353 & 0.533 & 0\\
5 & 0 & sharp & 1.000 [0.981,1.000] & 1.000 & 0.465 & 0.664 & 0\\
5 & 1 & conservative & 1.000 [0.981,1.000] & 1.000 & 0.523 & 0.699 & 0\\
5 & 1 & profile & 1.000 [0.981,1.000] & 1.000 & 0.350 & 0.485 & 3\\
5 & 1 & sharp & 1.000 [0.981,1.000] & 1.000 & 0.459 & 0.679 & 0\\
5 & 2 & conservative & 1.000 [0.981,1.000] & 1.000 & 0.530 & 0.752 & 0\\
5 & 2 & profile & 1.000 [0.981,1.000] & 1.000 & 0.355 & 0.398 & 0\\
5 & 2 & sharp & 1.000 [0.981,1.000] & 1.000 & 0.462 & 0.679 & 0\\
5 & 3 & conservative & 1.000 [0.981,1.000] & 1.000 & 0.486 & 0.664 & 0\\
5 & 3 & profile & 0.990 [0.964,0.997] & 0.995 & 0.314 & 0.422 & 0\\
5 & 3 & sharp & 1.000 [0.981,1.000] & 1.000 & 0.425 & 0.593 & 0\\
5 & 4 & conservative & 1.000 [0.981,1.000] & 1.000 & 0.531 & 0.691 & 0\\*
5 & 4 & profile & 1.000 [0.981,1.000] & 1.000 & 0.357 & 0.444 & 1\\*
5 & 4 & sharp & 1.000 [0.981,1.000] & 1.000 & 0.459 & 0.601 & 0\\*
\captionbottomrule
\caption{Complete system-level results. Each row has 200 vectors; confidence limits are Wilson measurement Monte Carlo intervals for joint coverage. A is abstention, F is failed starts. Targets within a vector are not treated as independent replicates.}\label{tab:Bsystems}\\
\end{longtable}

\begin{longtable}{lrrrrrrr}

\toprule
Cell & Target & Side & DE & Local & Difference & Success & Evals\\\midrule\endfirsthead
\toprule
Cell & Target & Side & DE & Local & Difference & Success & Evals\\\midrule\endhead
\midrule\multicolumn{8}{r}{Table~\ref{tab:global} continues on the next page.}\\
\endfoot
\endlastfoot
0 & 0 & lower & 0.075763 & 0.075763 & 3.3e-11 & yes & 2565\\
0 & 0 & upper & 0.181160 & 0.181160 & -2e-10 & yes & 3365\\
0 & 2 & lower & 0.068227 & 0.068227 & 5.2e-11 & yes & 2565\\
0 & 2 & upper & 0.165197 & 0.165197 & -1.3e-10 & yes & 3045\\
1 & 0 & lower & 0.072900 & 0.072900 & 3.7e-11 & yes & 2845\\
1 & 0 & upper & 0.295490 & 0.295490 & -9.7e-11 & yes & 3405\\
1 & 2 & lower & 0.060289 & 0.060289 & 1.8e-11 & yes & 2205\\
1 & 2 & upper & 0.256765 & 0.256765 & -2.6e-10 & yes & 3365\\
2 & 0 & lower & 0.878072 & 0.878072 & 1.2e-10 & yes & 3685\\
2 & 0 & upper & 0.998068 & 0.998068 & -1e-09 & yes & 2605\\*
2 & 2 & lower & 0.914385 & 0.914385 & 5.5e-10 & yes & 2845\\*
2 & 2 & upper & 0.998605 & 0.998605 & -2.9e-10 & yes & 2245\\*
\captionbottomrule
\caption{Differential-evolution reference in original physical coordinates. The Success column marks convergence; a search that does not converge is listed even when it returns a finite endpoint.}\label{tab:global}\\
\end{longtable}

\subsection{Uncertainty budgets and point diagnostics}
\begin{figure}[!htbp]\centering
\includegraphics[width=.95\textwidth]{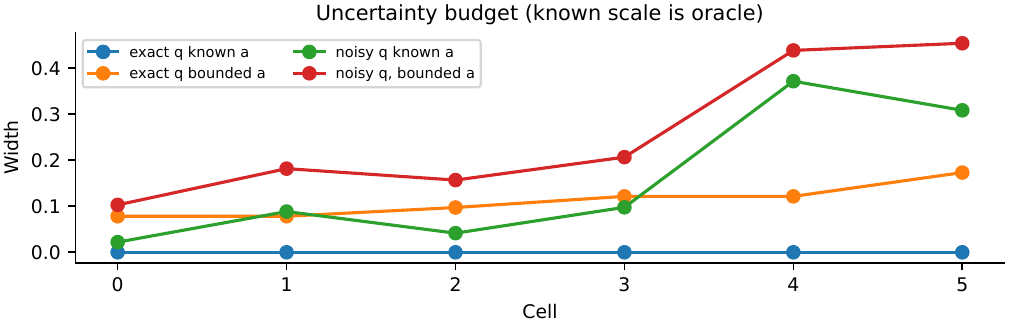}
\caption{Exact/noisy source crossed with known/bounded scale on the same physical systems. Known true scale and exact source are oracle diagnostics. An oracle row omits an uncertainty by using information that the ordinary source observations do not provide.}\label{fig:budget}
\end{figure}

Table~\ref{tab:budget} separates source-observation uncertainty from unknown scale. Figure~\ref{fig:budget} summarizes the same comparison; Table~\ref{tab:points} shows the consequence of choosing a fixed scale instead of reporting an interval.

\begin{longtable}{lrrrr}

\toprule
Cell & Information & Cov. & Width & System SD\\\midrule\endfirsthead
\toprule
Cell & Information & Cov. & Width & System SD\\\midrule\endhead
\midrule\multicolumn{5}{r}{Table~\ref{tab:budget} continues on the next page.}\\
\endfoot
\endlastfoot
0 & exact $q$, bounded $a$ & 1.000 & 0.078 & 0.009\\
0 & exact $q$, known $a$ & 1.000 & 0.000 & 0.000\\
0 & noisy $q$, known $a$ & 0.984 & 0.022 & 0.003\\
1 & exact $q$, bounded $a$ & 1.000 & 0.078 & 0.009\\
1 & exact $q$, known $a$ & 1.000 & 0.000 & 0.000\\
1 & noisy $q$, known $a$ & 0.985 & 0.089 & 0.012\\
2 & exact $q$, bounded $a$ & 1.000 & 0.097 & 0.024\\
2 & exact $q$, known $a$ & 1.000 & 0.000 & 0.000\\
2 & noisy $q$, known $a$ & 0.982 & 0.042 & 0.014\\
3 & exact $q$, bounded $a$ & 1.000 & 0.122 & 0.024\\
3 & exact $q$, known $a$ & 1.000 & 0.000 & 0.000\\
3 & noisy $q$, known $a$ & 1.000 & 0.098 & 0.003\\
4 & exact $q$, bounded $a$ & 1.000 & 0.122 & 0.024\\
4 & exact $q$, known $a$ & 1.000 & 0.000 & 0.000\\
4 & noisy $q$, known $a$ & 1.000 & 0.372 & 0.010\\
5 & exact $q$, bounded $a$ & 1.000 & 0.173 & 0.019\\*
5 & exact $q$, known $a$ & 1.000 & 0.000 & 0.000\\*
5 & noisy $q$, known $a$ & 1.000 & 0.308 & 0.008\\*
\captionbottomrule
\caption{Uncertainty-budget diagnostics, five system means per row. Known a is oracle. The fourth combination, noisy q with bounded a, is the sharp row in the matched table.}\label{tab:budget}\\
\end{longtable}

\begin{longtable}{lrrr}

\toprule
Cell & Fixed a/S & Vectors & Mean response MSE\\\midrule\endfirsthead
\toprule
Cell & Fixed a/S & Vectors & Mean response MSE\\\midrule\endhead
\midrule\multicolumn{4}{r}{Table~\ref{tab:points} continues on the next page.}\\
\endfoot
\endlastfoot
0 & 0.01 & 1000 & 0.000379\\
0 & 0.1 & 1000 & 0.000018\\
0 & 1 & 1000 & 0.001806\\
1 & 0.01 & 1000 & 0.000562\\
1 & 0.1 & 1000 & 0.000298\\
1 & 1 & 1000 & 0.002442\\
2 & 0.01 & 1000 & 0.000982\\
2 & 0.1 & 1000 & 0.000066\\
2 & 1 & 1000 & 0.005787\\
3 & 0.01 & 1000 & 0.000700\\
3 & 0.1 & 1000 & 0.000152\\
3 & 1 & 1000 & 0.004652\\
4 & 0.01 & 1000 & 0.002899\\
4 & 0.1 & 1000 & 0.002394\\
4 & 1 & 1000 & 0.006919\\
5 & 0.01 & 1000 & 0.003092\\*
5 & 0.1 & 1000 & 0.001651\\*
5 & 1 & 1000 & 0.020088\\*
\captionbottomrule
\caption{Point predictions under fixed scale assumptions; these are not confidence intervals. Every row has 1,000 observation vectors. The scale ratio .1 coincides with the designed truth and is an oracle diagnostic, not an inferred scale.}\label{tab:points}\\
\end{longtable}

\subsection{All calibration conditions}

\begin{longtable}{rrrlrrrrr}

\toprule
$\sigma$ & Pattern & Factor & Method & Cov. & W & W+ & E & A\\\midrule\endfirsthead
\toprule
$\sigma$ & Pattern & Factor & Method & Cov. & W & W+ & E & A\\\midrule\endhead
\midrule\multicolumn{9}{r}{Table~\ref{tab:allA} continues on the next page.}\\
\endfoot
\endlastfoot
0.05 & broad & 1 & exact source oracle & 0.962 & 0.083 & 0.087 & 19 & 0.122\\
0.05 & broad & 1 & no calibration & 1.000 & 0.172 & 0.172 & 0 & 0.192\\
0.05 & broad & 1 & noisy calibration & 1.000 & 0.178 & 0.178 & 0 & 0.205\\
0.05 & broad & 1 & source split budget & 1.000 & 0.178 & 0.178 & 0 & 0.205\\
0.05 & broad & 1.001 & exact source oracle & 0.962 & 0.083 & 0.086 & 17 & 0.118\\
0.05 & broad & 1.001 & no calibration & 1.000 & 0.172 & 0.172 & 0 & 0.192\\
0.05 & broad & 1.001 & noisy calibration & 1.000 & 0.178 & 0.178 & 0 & 0.205\\
0.05 & broad & 1.001 & source split budget & 1.000 & 0.178 & 0.178 & 0 & 0.205\\
0.05 & broad & 1.05 & exact source oracle & 0.962 & 0.078 & 0.079 & 4 & 0.088\\
0.05 & broad & 1.05 & no calibration & 1.000 & 0.172 & 0.172 & 0 & 0.192\\
0.05 & broad & 1.05 & noisy calibration & 1.000 & 0.178 & 0.178 & 0 & 0.205\\
0.05 & broad & 1.05 & source split budget & 1.000 & 0.178 & 0.178 & 0 & 0.205\\
0.05 & broad & 1.25 & exact source oracle & 0.962 & 0.037 & 0.037 & 0 & 0.042\\
0.05 & broad & 1.25 & no calibration & 1.000 & 0.172 & 0.172 & 0 & 0.192\\
0.05 & broad & 1.25 & noisy calibration & 1.000 & 0.169 & 0.169 & 0 & 0.194\\
0.05 & broad & 1.25 & source split budget & 1.000 & 0.178 & 0.178 & 0 & 0.205\\
0.05 & broad & 2 & exact source oracle & 0.962 & 0.021 & 0.021 & 0 & 0.039\\
0.05 & broad & 2 & no calibration & 1.000 & 0.172 & 0.172 & 0 & 0.192\\
0.05 & broad & 2 & noisy calibration & 1.000 & 0.148 & 0.148 & 0 & 0.160\\
0.05 & broad & 2 & source split budget & 1.000 & 0.178 & 0.178 & 0 & 0.205\\
0.05 & broad & 3 & exact source oracle & 0.962 & 0.019 & 0.019 & 0 & 0.039\\
0.05 & broad & 3 & no calibration & 1.000 & 0.172 & 0.172 & 0 & 0.192\\
0.05 & broad & 3 & noisy calibration & 1.000 & 0.146 & 0.146 & 0 & 0.155\\
0.05 & broad & 3 & source split budget & 1.000 & 0.178 & 0.178 & 0 & 0.205\\
0.05 & sparse & 1 & exact source oracle & 0.962 & 0.083 & 0.087 & 19 & 0.122\\
0.05 & sparse & 1 & no calibration & 1.000 & 0.172 & 0.172 & 0 & 0.192\\
0.05 & sparse & 1 & noisy calibration & 1.000 & 0.178 & 0.178 & 0 & 0.205\\
0.05 & sparse & 1 & source split budget & 1.000 & 0.178 & 0.178 & 0 & 0.205\\
0.05 & sparse & 1.001 & exact source oracle & 0.962 & 0.083 & 0.087 & 19 & 0.122\\
0.05 & sparse & 1.001 & no calibration & 1.000 & 0.172 & 0.172 & 0 & 0.192\\
0.05 & sparse & 1.001 & noisy calibration & 1.000 & 0.178 & 0.178 & 0 & 0.205\\
0.05 & sparse & 1.001 & source split budget & 1.000 & 0.178 & 0.178 & 0 & 0.205\\
0.05 & sparse & 1.05 & exact source oracle & 0.962 & 0.083 & 0.085 & 11 & 0.106\\
0.05 & sparse & 1.05 & no calibration & 1.000 & 0.172 & 0.172 & 0 & 0.192\\
0.05 & sparse & 1.05 & noisy calibration & 1.000 & 0.178 & 0.178 & 0 & 0.205\\
0.05 & sparse & 1.05 & source split budget & 1.000 & 0.178 & 0.178 & 0 & 0.205\\
0.05 & sparse & 1.25 & exact source oracle & 0.962 & 0.077 & 0.077 & 3 & 0.082\\
0.05 & sparse & 1.25 & no calibration & 1.000 & 0.172 & 0.172 & 0 & 0.192\\
0.05 & sparse & 1.25 & noisy calibration & 1.000 & 0.178 & 0.178 & 0 & 0.205\\
0.05 & sparse & 1.25 & source split budget & 1.000 & 0.178 & 0.178 & 0 & 0.205\\
0.05 & sparse & 2 & exact source oracle & 0.962 & 0.043 & 0.043 & 0 & 0.042\\
0.05 & sparse & 2 & no calibration & 1.000 & 0.172 & 0.172 & 0 & 0.192\\
0.05 & sparse & 2 & noisy calibration & 1.000 & 0.171 & 0.171 & 0 & 0.203\\
0.05 & sparse & 2 & source split budget & 1.000 & 0.178 & 0.178 & 0 & 0.205\\
0.05 & sparse & 3 & exact source oracle & 0.962 & 0.030 & 0.030 & 0 & 0.040\\
0.05 & sparse & 3 & no calibration & 1.000 & 0.172 & 0.172 & 0 & 0.192\\
0.05 & sparse & 3 & noisy calibration & 1.000 & 0.158 & 0.158 & 0 & 0.187\\
0.05 & sparse & 3 & source split budget & 1.000 & 0.178 & 0.178 & 0 & 0.205\\
0.2 & broad & 1 & exact source oracle & 0.962 & 0.083 & 0.087 & 19 & 0.122\\
0.2 & broad & 1 & no calibration & 1.000 & 0.413 & 0.413 & 0 & 0.575\\
0.2 & broad & 1 & noisy calibration & 1.000 & 0.437 & 0.437 & 0 & 0.611\\
0.2 & broad & 1 & source split budget & 1.000 & 0.437 & 0.437 & 0 & 0.611\\
0.2 & broad & 1.001 & exact source oracle & 0.962 & 0.083 & 0.087 & 19 & 0.122\\
0.2 & broad & 1.001 & no calibration & 1.000 & 0.413 & 0.413 & 0 & 0.575\\
0.2 & broad & 1.001 & noisy calibration & 1.000 & 0.437 & 0.437 & 0 & 0.611\\
0.2 & broad & 1.001 & source split budget & 1.000 & 0.437 & 0.437 & 0 & 0.611\\
0.2 & broad & 1.05 & exact source oracle & 0.962 & 0.083 & 0.085 & 11 & 0.106\\
0.2 & broad & 1.05 & no calibration & 1.000 & 0.413 & 0.413 & 0 & 0.575\\
0.2 & broad & 1.05 & noisy calibration & 1.000 & 0.437 & 0.437 & 0 & 0.611\\
0.2 & broad & 1.05 & source split budget & 1.000 & 0.437 & 0.437 & 0 & 0.611\\
0.2 & broad & 1.25 & exact source oracle & 0.962 & 0.077 & 0.077 & 3 & 0.085\\
0.2 & broad & 1.25 & no calibration & 1.000 & 0.413 & 0.413 & 0 & 0.575\\
0.2 & broad & 1.25 & noisy calibration & 1.000 & 0.437 & 0.437 & 0 & 0.611\\
0.2 & broad & 1.25 & source split budget & 1.000 & 0.437 & 0.437 & 0 & 0.611\\
0.2 & broad & 2 & exact source oracle & 0.962 & 0.052 & 0.052 & 2 & 0.059\\
0.2 & broad & 2 & no calibration & 1.000 & 0.413 & 0.413 & 0 & 0.575\\
0.2 & broad & 2 & noisy calibration & 1.000 & 0.437 & 0.437 & 0 & 0.610\\
0.2 & broad & 2 & source split budget & 1.000 & 0.437 & 0.437 & 0 & 0.611\\
0.2 & broad & 3 & exact source oracle & 0.962 & 0.047 & 0.047 & 2 & 0.052\\
0.2 & broad & 3 & no calibration & 1.000 & 0.413 & 0.413 & 0 & 0.575\\
0.2 & broad & 3 & noisy calibration & 1.000 & 0.436 & 0.436 & 0 & 0.609\\
0.2 & broad & 3 & source split budget & 1.000 & 0.437 & 0.437 & 0 & 0.611\\
0.2 & sparse & 1 & exact source oracle & 0.962 & 0.083 & 0.087 & 19 & 0.122\\
0.2 & sparse & 1 & no calibration & 1.000 & 0.413 & 0.413 & 0 & 0.575\\
0.2 & sparse & 1 & noisy calibration & 1.000 & 0.437 & 0.437 & 0 & 0.611\\
0.2 & sparse & 1 & source split budget & 1.000 & 0.437 & 0.437 & 0 & 0.611\\
0.2 & sparse & 1.001 & exact source oracle & 0.962 & 0.083 & 0.087 & 19 & 0.122\\
0.2 & sparse & 1.001 & no calibration & 1.000 & 0.413 & 0.413 & 0 & 0.575\\
0.2 & sparse & 1.001 & noisy calibration & 1.000 & 0.437 & 0.437 & 0 & 0.611\\
0.2 & sparse & 1.001 & source split budget & 1.000 & 0.437 & 0.437 & 0 & 0.611\\
0.2 & sparse & 1.05 & exact source oracle & 0.962 & 0.083 & 0.086 & 16 & 0.116\\
0.2 & sparse & 1.05 & no calibration & 1.000 & 0.413 & 0.413 & 0 & 0.575\\
0.2 & sparse & 1.05 & noisy calibration & 1.000 & 0.437 & 0.437 & 0 & 0.611\\
0.2 & sparse & 1.05 & source split budget & 1.000 & 0.437 & 0.437 & 0 & 0.611\\
0.2 & sparse & 1.25 & exact source oracle & 0.962 & 0.083 & 0.085 & 11 & 0.106\\
0.2 & sparse & 1.25 & no calibration & 1.000 & 0.413 & 0.413 & 0 & 0.575\\
0.2 & sparse & 1.25 & noisy calibration & 1.000 & 0.437 & 0.437 & 0 & 0.611\\
0.2 & sparse & 1.25 & source split budget & 1.000 & 0.437 & 0.437 & 0 & 0.611\\
0.2 & sparse & 2 & exact source oracle & 0.962 & 0.078 & 0.079 & 4 & 0.086\\
0.2 & sparse & 2 & no calibration & 1.000 & 0.413 & 0.413 & 0 & 0.575\\
0.2 & sparse & 2 & noisy calibration & 1.000 & 0.437 & 0.437 & 0 & 0.611\\
0.2 & sparse & 2 & source split budget & 1.000 & 0.437 & 0.437 & 0 & 0.611\\
0.2 & sparse & 3 & exact source oracle & 0.962 & 0.069 & 0.069 & 2 & 0.073\\
0.2 & sparse & 3 & no calibration & 1.000 & 0.413 & 0.413 & 0 & 0.575\\*
0.2 & sparse & 3 & noisy calibration & 1.000 & 0.437 & 0.437 & 0 & 0.611\\*
0.2 & sparse & 3 & source split budget & 1.000 & 0.437 & 0.437 & 0 & 0.611\\*
\captionbottomrule
\caption{Every noisy-source calibration condition and method. Five systems, 500 observation pairs per row. W is unconditional width (empty=0), W+ conditions on nonempty sets, E is empty count, A is abstention.}\label{tab:allA}\\
\end{longtable}

\begin{figure}[!htbp]\centering
\includegraphics[width=.95\textwidth]{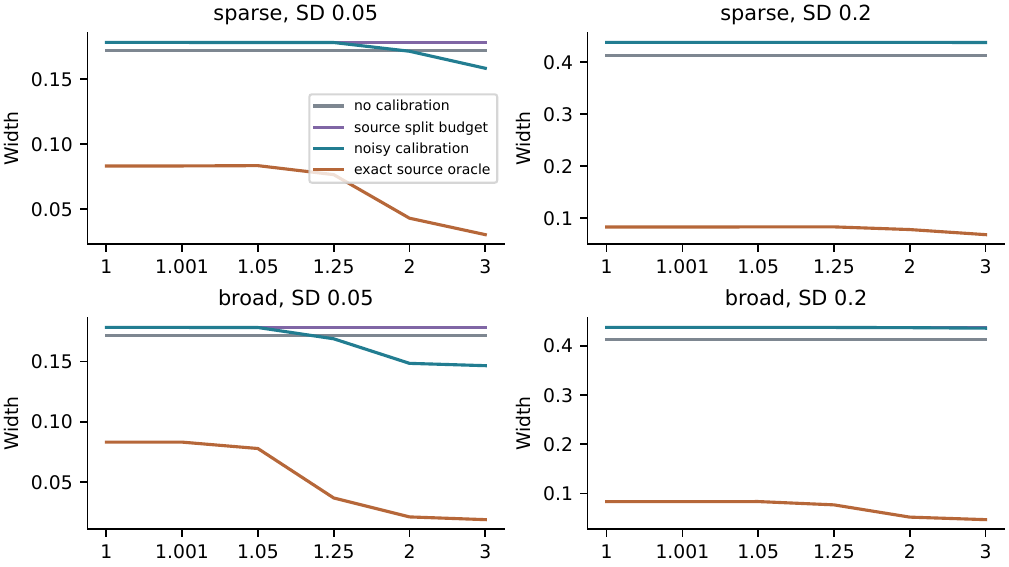}
\caption{All sparse/broad noisy-calibration designs. The split-budget source baseline uses the same source rectangle as noisy calibration, while the full-budget no-calibration baseline uses all error budget on that assay. Their difference explains why informative calibration need not beat the latter at high noise. All curves use paired observations.}\label{fig:caldetails}
\end{figure}

\begin{longtable}{lrrrrrrr}

\toprule
$\sigma$ & Pattern & Factor & Empty & L & U & Mean width & Median\\\midrule\endfirsthead
\toprule
$\sigma$ & Pattern & Factor & Empty & L & U & Mean width & Median\\\midrule\endhead
\midrule\multicolumn{8}{r}{Table~\ref{tab:Ascale} continues on the next page.}\\
\endfoot
\endlastfoot
0.05 & broad & 1 & 0 & 500 & 500 & 1200.00 & 1200.00\\
0.05 & broad & 1.001 & 0 & 500 & 500 & 1200.00 & 1200.00\\
0.05 & broad & 1.05 & 0 & 500 & 499 & 1197.60 & 1200.00\\
0.05 & broad & 1.25 & 0 & 496 & 99 & 270.61 & 25.67\\
0.05 & broad & 2 & 0 & 489 & 0 & 4.75 & 4.63\\
0.05 & broad & 3 & 0 & 483 & 0 & 4.20 & 4.13\\
0.05 & sparse & 1 & 0 & 500 & 500 & 1200.00 & 1200.00\\
0.05 & sparse & 1.001 & 0 & 500 & 500 & 1200.00 & 1200.00\\
0.05 & sparse & 1.05 & 0 & 500 & 499 & 1197.60 & 1200.00\\
0.05 & sparse & 1.25 & 0 & 500 & 498 & 1195.44 & 1200.00\\
0.05 & sparse & 2 & 0 & 497 & 265 & 652.71 & 1200.00\\
0.05 & sparse & 3 & 0 & 494 & 19 & 61.85 & 8.51\\
0.2 & broad & 1 & 0 & 500 & 500 & 1200.00 & 1200.00\\
0.2 & broad & 1.001 & 0 & 500 & 500 & 1200.00 & 1200.00\\
0.2 & broad & 1.05 & 0 & 500 & 499 & 1197.61 & 1200.00\\
0.2 & broad & 1.25 & 0 & 500 & 499 & 1197.60 & 1200.00\\
0.2 & broad & 2 & 0 & 500 & 328 & 822.24 & 1200.00\\
0.2 & broad & 3 & 0 & 500 & 36 & 135.54 & 32.80\\
0.2 & sparse & 1 & 0 & 500 & 500 & 1200.00 & 1200.00\\
0.2 & sparse & 1.001 & 0 & 500 & 500 & 1200.00 & 1200.00\\
0.2 & sparse & 1.05 & 0 & 500 & 499 & 1197.61 & 1200.00\\
0.2 & sparse & 1.25 & 0 & 500 & 499 & 1197.60 & 1200.00\\*
0.2 & sparse & 2 & 0 & 500 & 499 & 1197.60 & 1200.00\\*
0.2 & sparse & 3 & 0 & 500 & 490 & 1177.32 & 1200.00\\*
\captionbottomrule
\caption{Compatible scale projection for all addition conditions. Widths condition on nonempty sets; L/U count external-boundary contacts. All scales use the same finite external restriction, so an external contact is not intrinsic bounded identification.}\label{tab:Ascale}\\
\end{longtable}

\subsection{Sensitivity, failure reporting and computational scaling}
The following checks vary the physical assumptions, evaluate the procedure over all observations, including those with numerical failures, and measure computational cost.

\begin{longtable}{lrrrrrrr}

\toprule
Departure & Severity & Allowed drift & In model & Cov. & Width & False & Full range\\\midrule\endfirsthead
\toprule
Departure & Severity & Allowed drift & In model & Cov. & Width & False & Full range\\\midrule\endhead
\midrule\multicolumn{8}{r}{Table~\ref{tab:allC} continues on the next page.}\\
\endfoot
\endlastfoot
affinity, global & 1 & 0 & yes & 1.000 & 0.425 & 0 & 0\\
affinity, global & 1.05 & 0 & no & 1.000 & 0.425 & 0 & 0\\
affinity, global & 1.1 & 0 & no & 1.000 & 0.425 & 0 & 0\\
affinity, global & 1.25 & 0 & no & 1.000 & 0.425 & 0 & 0\\
affinity, global & 1.5 & 0 & no & 1.000 & 0.425 & 0 & 0\\
affinity, global & 2 & 0 & no & 1.000 & 0.425 & 0 & 0\\
affinity, subset & 1 & 0 & yes & 1.000 & 0.425 & 0 & 0\\
affinity, subset & 1.05 & 0 & no & 1.000 & 0.425 & 0 & 0\\
affinity, subset & 1.1 & 0 & no & 1.000 & 0.425 & 0 & 0\\
affinity, subset & 1.25 & 0 & no & 1.000 & 0.425 & 0 & 0\\
affinity, subset & 1.5 & 0 & no & 0.999 & 0.425 & 0 & 0\\
affinity, subset & 2 & 0 & no & 0.931 & 0.425 & 6 & 0\\
background & 0 & 0 & yes & 1.000 & 0.425 & 0 & 0\\
background & 0.01 & 0 & no & 1.000 & 0.425 & 0 & 0\\
background & 0.05 & 0 & no & 1.000 & 0.425 & 0 & 0\\
background & 0.1 & 0 & no & 1.000 & 0.425 & 0 & 0\\
background & 0.25 & 0 & no & 0.999 & 0.425 & 0 & 0\\
background & 0.5 & 0 & no & 0.988 & 0.425 & 0 & 0\\
loading & -0.2 & 0 & no & 0.999 & 0.425 & 0 & 0\\
loading & -0.2 & 0.01 & no & 0.999 & 0.435 & 0 & 0\\
loading & -0.1 & 0 & no & 1.000 & 0.425 & 0 & 0\\
loading & -0.1 & 0.01 & no & 1.000 & 0.435 & 0 & 0\\
loading & -0.05 & 0 & no & 1.000 & 0.425 & 0 & 0\\
loading & -0.05 & 0.01 & no & 1.000 & 0.435 & 0 & 0\\
loading & 0 & 0 & yes & 1.000 & 0.425 & 0 & 0\\
loading & 0 & 0.01 & yes & 1.000 & 0.435 & 0 & 0\\
loading & 0.05 & 0 & no & 1.000 & 0.425 & 0 & 0\\
loading & 0.05 & 0.01 & no & 1.000 & 0.435 & 0 & 0\\
loading & 0.1 & 0 & no & 1.000 & 0.425 & 0 & 0\\
loading & 0.1 & 0.01 & no & 1.000 & 0.435 & 0 & 0\\
loading & 0.2 & 0 & no & 0.994 & 0.425 & 0 & 0\\
loading & 0.2 & 0.01 & no & 0.996 & 0.435 & 0 & 0\\
omitted & 0 & 0 & yes & 1.000 & 0.425 & 0 & 0\\
omitted & 0.01 & 0 & no & 1.000 & 0.425 & 0 & 0\\
omitted & 0.05 & 0 & no & 1.000 & 0.425 & 0 & 0\\
omitted & 0.1 & 0 & no & 1.000 & 0.425 & 0 & 0\\*
omitted & 0.25 & 0 & no & 0.999 & 0.425 & 0 & 0\\*
omitted & 0.5 & 0 & no & 0.981 & 0.425 & 4 & 0\\*
\captionbottomrule
\caption{Every graded sensitivity condition, averaging five system means. All use the same 1,000 paired vectors; the allowed drift is normalized by S, actual loading severity by each true M. Other severities have the definitions in the methods. False is the total number of false determinate decisions; full-range intervals are included in coverage and width and are reported in the last column.}\label{tab:allC}\\
\end{longtable}

\begin{figure}[!htbp]\centering
\includegraphics[width=.95\textwidth]{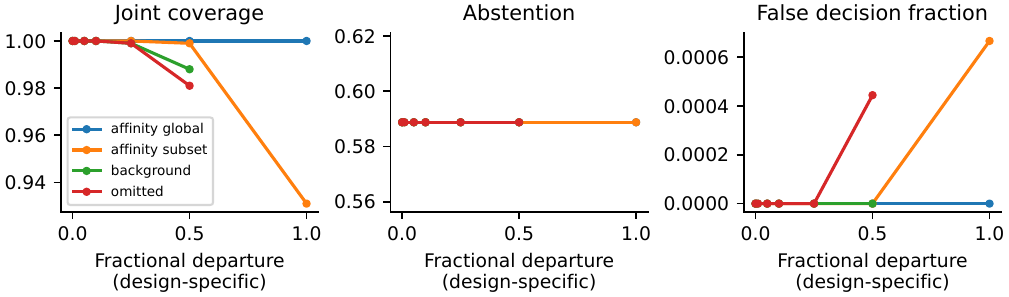}
\caption{Graded physical misspecification with paired noise. The horizontal scales are design-specific fractional affinity, background or omitted-mass departures; they are not interchangeable measures of biological severity. All target--threshold evaluations are descriptive and grouped within observation vectors.}\label{fig:sensitivity}
\end{figure}
\begin{figure}[!htbp]\centering
\includegraphics[width=.95\textwidth]{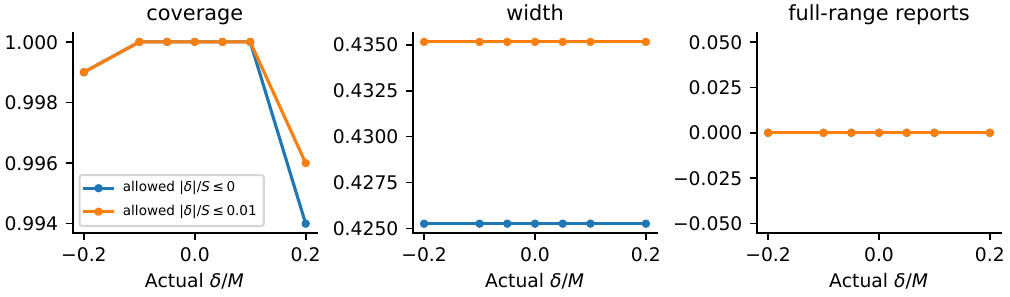}
\caption{Loading sensitivity. Actual drift is normalized by each modeled pool M, whereas the permitted interval is specified using known total abundance S. The two scales are not interchangeable. That the assumed interval contains the true drift and that the positivity condition holds on the whole rectangle are separate requirements; the full-range interval may preserve coverage while removing decision information.}\label{fig:drift}
\end{figure}

\begin{longtable}{lrrrrr}

\toprule
Case & Cov. [95\% MC] & Width & Narrow & Full range & A\\\midrule\endfirsthead
\toprule
Case & Cov. [95\% MC] & Width & Narrow & Full range & A\\\midrule\endhead
\midrule\multicolumn{6}{r}{Table~\ref{tab:failure} continues on the next page.}\\
\endfoot
\endlastfoot
extreme high & 1.000 [0.981,1.000] & 1.000 & 0 & 200 & 1.000\\
extreme low & 1.000 [0.981,1.000] & 1.000 & 0 & 200 & 1.000\\
low occupancy & 1.000 [0.981,1.000] & 1.000 & 0 & 200 & 1.000\\
near boundary & 1.000 [0.981,1.000] & 0.433 & 139 & 61 & 0.311\\*
negative drift & 1.000 [0.981,1.000] & 1.000 & 0 & 200 & 1.000\\*
ordinary & 0.995 [0.972,0.999] & 0.143 & 200 & 0 & 0.006\\*
\captionbottomrule
\caption{Failure study over all observations; 200 vectors per case. Cov. includes full-range intervals; Narrow counts the reports that are computed intervals rather than the full range. Wilson intervals quantify the 200-vector Monte Carlo uncertainty. Full-range and empty outputs abstain.}\label{tab:failure}\\
\end{longtable}

\begin{figure}[!htbp]\centering
\includegraphics[width=.95\textwidth]{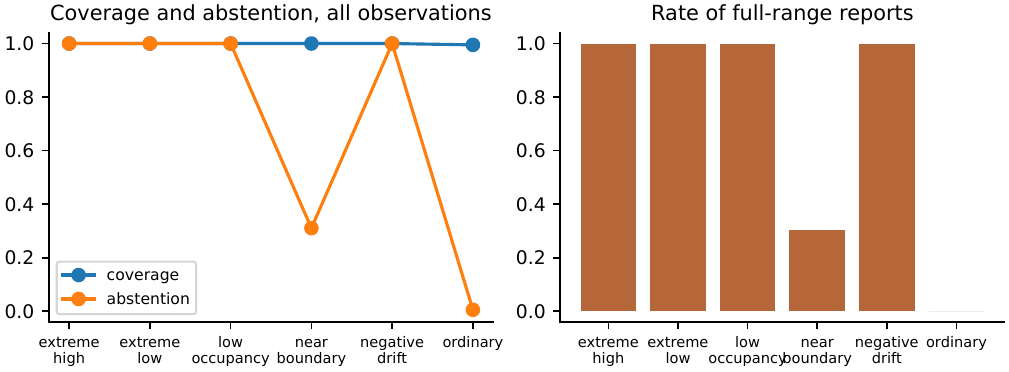}
\caption{Reporting over all observations in fixed boundary cases. Coverage is computed over all observations, including those that receive the full-range interval, which always abstains. Coverage conditional on a successful computation would not test the unconditional procedure. Extreme finite logits describe interior real fractions whose float64 interval endpoints saturate.}\label{fig:failures}
\end{figure}

\begin{longtable}{lrrrr}

\toprule
n & k & Mean ms & Median ms & SD ms\\\midrule\endfirsthead
\toprule
n & k & Mean ms & Median ms & SD ms\\\midrule\endhead
\midrule\multicolumn{5}{r}{Table~\ref{tab:runtime} continues on the next page.}\\
\endfoot
\endlastfoot
10 & 0 & 1.97 & 1.94 & 0.08\\
10 & 1 & 1.95 & 1.95 & 0.02\\
10 & 5 & 9.46 & 9.43 & 0.08\\
10 & 10 & 18.73 & 18.73 & 0.09\\
100 & 0 & 2.09 & 2.06 & 0.10\\
100 & 1 & 2.12 & 2.12 & 0.04\\
100 & 5 & 10.18 & 10.17 & 0.05\\
100 & 100 & 204.26 & 203.03 & 2.81\\
1000 & 0 & 5.80 & 5.80 & 0.02\\
1000 & 1 & 5.85 & 5.85 & 0.02\\*
1000 & 5 & 28.78 & 28.76 & 0.30\\*
1000 & 1000 & 5719.55 & 5720.12 & 65.50\\*
\captionbottomrule
\caption{CPU runtime by dimension and requested targets; k=0 denotes common shift. Ten repeated evaluations per configuration; standard deviation describes timing variability, not statistical fits.}\label{tab:runtime}\\
\end{longtable}

\begin{figure}[!htbp]\centering
\includegraphics[width=.8\textwidth]{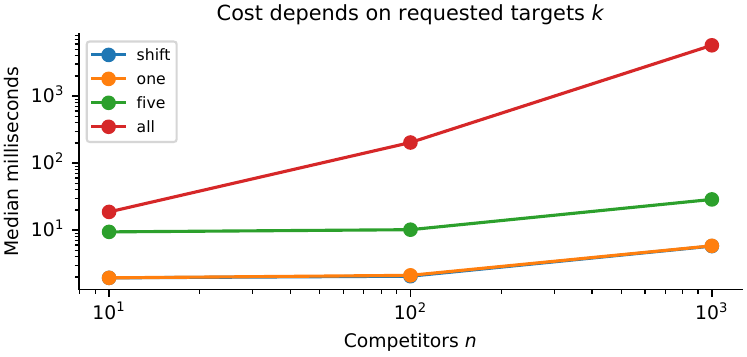}
\caption{Median CPU time over ten evaluations per configuration. Shared-shift inference, one target, five targets and all targets are distinct computational tasks. The cost per common iteration is $O(kn)$; all-target inference is $O(n^2)$.}\label{fig:runtime}
\end{figure}

\section{The 36-scenario study}\label{app:v1}
The 36-scenario study is a separate, smaller simulation study that crosses $n\in\{10,100\}$, logit SD $\{.05,.20\}$, true $a/S\in\{.01,.1,1\}$ and increase, decrease or mixed interventions. Each scenario has 200 independent measurement vectors and targets $0,\ldots,4$. Initial abundances are lognormal with log-SD $.5$; affinities are $\exp U$, $U\sim\operatorname{Unif}[-1.4,1.4]$; $f_0=1$, $\beta=.2$. Abundances are rescaled so $S=1.2/(a/S)$. The intervention is $2x$, $.5x$, or alternating factors two/one-half. The inference restriction is $[10^{-4}S,100S]$, independent of true scale. These settings generate different physical systems across factor cells, so comparisons between cells do not hold every physical input fixed.

The exact-source calibration system has $n=10$, ratio $.1$ and a mixed intervention. Calibration target zero has multipliers $3,1.001,1$ and 200 scalar logit observations per SD $.05/.20$. Exact-source interval inversion can yield empty or unbounded scale sets, and these are reported as such. The matched likelihood system has $n=10$, SD $.2$, target zero, 200 observations, reference cutoff $\chi^2_{1,.95}$ and three starts at scale ratios $10^{-4},.1,100$. Generic optimization uses $n=3$ and twenty observations. These two benchmark systems do not cover the full core design.

The severe stress system has $n=10$, ratio $.1$, SD $.2$, targets zero through four and a mixed intervention. The same 200 noise vectors are used for each stress condition; their seeds also overlap one core scenario. At baseline all 200 vectors are covered. Under each severe violation of the model assumptions no vector is covered: multiplying all post-intervention affinities by 100, adding 100 to background, increasing an omitted competitor from S to 100S, adding loading 5S outside zero drift, or excluding truth with scale bounds $[10S,100S]$. For the omitted competitor the baseline pool includes its source occupancy at affinity $.5$.

The threshold evaluations at $.25,.5,.75$ have no false determinate decisions for sharp bounds and 52.735\% abstention. In total, the conservative and sharp bounds cover 7,199 and 7,198 of the 7,200 vectors. The one-system likelihood comparison covers all 200 truths for both methods, giving Wilson interval approximately $[.981,1]$, while local profile width is 24.76\% smaller. One profile optimizer start fails, but the other starts supply all endpoints. The arbitrary-scale point assumptions $.01,.1,1$ have mean MSEs $.0203303,.00888497,.0213735$. These three values are fixed in advance and do not depend on the responses.

\begin{longtable}{lrrrrrrrr}

\toprule
Scenario & n & $\sigma$ & $a/S$ & Intervention & Cov. & Width C & Width S & Gain \%\\\midrule\endfirsthead
\toprule
Scenario & n & $\sigma$ & $a/S$ & Intervention & Cov. & Width C & Width S & Gain \%\\\midrule\endhead
\midrule\multicolumn{9}{r}{Table~\ref{tab:v1core} continues on the next page.}\\
\endfoot
\endlastfoot
0 & 10 & 0.05 & 0.01 & increase & 0.995 & 0.406 & 0.401 & 1.04\\
1 & 10 & 0.05 & 0.01 & decrease & 1.000 & 0.499 & 0.499 & 0.00\\
2 & 10 & 0.05 & 0.01 & mixed & 1.000 & 0.207 & 0.203 & 1.92\\
3 & 10 & 0.05 & 0.1 & increase & 1.000 & 0.370 & 0.365 & 1.25\\
4 & 10 & 0.05 & 0.1 & decrease & 1.000 & 0.461 & 0.461 & 0.00\\
5 & 10 & 0.05 & 0.1 & mixed & 1.000 & 0.174 & 0.171 & 1.70\\
6 & 10 & 0.05 & 1 & increase & 1.000 & 0.253 & 0.252 & 0.74\\
7 & 10 & 0.05 & 1 & decrease & 1.000 & 0.413 & 0.413 & 0.00\\
8 & 10 & 0.05 & 1 & mixed & 1.000 & 0.101 & 0.097 & 4.48\\
9 & 10 & 0.2 & 0.01 & increase & 1.000 & 0.531 & 0.526 & 0.96\\
10 & 10 & 0.2 & 0.01 & decrease & 1.000 & 0.650 & 0.650 & 0.00\\
11 & 10 & 0.2 & 0.01 & mixed & 1.000 & 0.434 & 0.426 & 1.95\\
12 & 10 & 0.2 & 0.1 & increase & 1.000 & 0.493 & 0.490 & 0.66\\
13 & 10 & 0.2 & 0.1 & decrease & 1.000 & 0.690 & 0.690 & 0.00\\
14 & 10 & 0.2 & 0.1 & mixed & 1.000 & 0.400 & 0.396 & 0.91\\
15 & 10 & 0.2 & 1 & increase & 1.000 & 0.439 & 0.436 & 0.71\\
16 & 10 & 0.2 & 1 & decrease & 0.995 & 0.697 & 0.697 & 0.00\\
17 & 10 & 0.2 & 1 & mixed & 1.000 & 0.422 & 0.415 & 1.72\\
18 & 100 & 0.05 & 0.01 & increase & 1.000 & 0.302 & 0.302 & 0.06\\
19 & 100 & 0.05 & 0.01 & decrease & 1.000 & 0.422 & 0.422 & 0.00\\
20 & 100 & 0.05 & 0.01 & mixed & 1.000 & 0.190 & 0.190 & 0.21\\
21 & 100 & 0.05 & 0.1 & increase & 1.000 & 0.362 & 0.361 & 0.07\\
22 & 100 & 0.05 & 0.1 & decrease & 1.000 & 0.547 & 0.547 & 0.00\\
23 & 100 & 0.05 & 0.1 & mixed & 1.000 & 0.195 & 0.194 & 0.24\\
24 & 100 & 0.05 & 1 & increase & 1.000 & 0.373 & 0.372 & 0.14\\
25 & 100 & 0.05 & 1 & decrease & 1.000 & 0.718 & 0.718 & 0.00\\
26 & 100 & 0.05 & 1 & mixed & 1.000 & 0.208 & 0.207 & 0.19\\
27 & 100 & 0.2 & 0.01 & increase & 1.000 & 0.513 & 0.512 & 0.14\\
28 & 100 & 0.2 & 0.01 & decrease & 1.000 & 0.563 & 0.563 & 0.00\\
29 & 100 & 0.2 & 0.01 & mixed & 1.000 & 0.410 & 0.408 & 0.51\\
30 & 100 & 0.2 & 0.1 & increase & 1.000 & 0.574 & 0.573 & 0.21\\
31 & 100 & 0.2 & 0.1 & decrease & 1.000 & 0.562 & 0.562 & 0.00\\
32 & 100 & 0.2 & 0.1 & mixed & 1.000 & 0.465 & 0.463 & 0.50\\
33 & 100 & 0.2 & 1 & increase & 1.000 & 0.468 & 0.468 & 0.03\\*
34 & 100 & 0.2 & 1 & decrease & 1.000 & 0.625 & 0.625 & 0.00\\*
35 & 100 & 0.2 & 1 & mixed & 1.000 & 0.439 & 0.437 & 0.38\\*
\captionbottomrule
\caption{The 36 scenarios, 200 five-target observations each. Physical systems differ across factor settings.}\label{tab:v1core}\\
\end{longtable}

\begin{longtable}{lrrrrr}

\toprule
Design & $\sigma$ & Coverage & Width+ & Empty & Unbounded\\\midrule\endfirsthead
\toprule
Design & $\sigma$ & Coverage & Width+ & Empty & Unbounded\\\midrule\endhead
\midrule\multicolumn{6}{r}{Table~\ref{tab:v1cal} continues on the next page.}\\
\endfoot
\endlastfoot
informative & 0.05 & 0.960 & 0.022 & 0 & 0\\
informative & 0.2 & 0.955 & 0.059 & 0 & 0\\
near null & 0.05 & 0.960 & 0.118 & 8 & 191\\
near null & 0.2 & 0.955 & 0.118 & 9 & 191\\*
null & 0.05 & 0.960 & 0.118 & 8 & 192\\*
null & 0.2 & 0.955 & 0.118 & 9 & 191\\*
\captionbottomrule
\caption{Exact-source calibration, one system and 200 scalar measurements per row. Width conditions on nonempty sets; Unbounded counts unbounded scale intervals.}\label{tab:v1cal}\\
\end{longtable}
\section{Comparison with prior work and data requirements}\label{app:prior}
This appendix relates the construction to the methods closest to it (Table~\ref{tab:method-relations}) and lists the measurements that an application to data would need.

\begin{center}\begin{minipage}{\textwidth}\centering

\begin{tabular}{@{}>{\raggedright\arraybackslash}p{.26\columnwidth}>{\raggedright\arraybackslash}p{.68\columnwidth}@{}}\toprule
Precedent & Relation to this construction\\\midrule
Set inversion & General compatible-set enclosure \citep{jaulin1993}; here scalar envelopes exploit model-specific separability.\\
Prediction profile & Prediction-constrained likelihood optimization \citep{kreutz2012}; a different input region and reference calibration.\\
Forward binding & A scalar equilibrium root for known affinities and totals (supplement of \citealp{blay2020}); here inputs vary across compatible models.\\\bottomrule
\end{tabular}
\captionof{table}{Relation to the closest methods.}\label{tab:method-relations}\end{minipage}\end{center}

\paragraph{Binding identifiability.} \citet{middendorf2017} map microscopic binding parameters to observable equilibrium curves as free ligand varies. Our source vector is one point of such a curve for each target: it fixes $K_j/f_0$ and leaves the absolute free amount $f_0$ unknown. \citet{benndorf2023} analyze receptors with two to five binding sites and concentration--activation relations, including joint fits under affinity perturbations; our model has one binding state per target and one observed condition. \citet{white2026} show that the nonlinear ligand-depletion models they study are globally identifiable from a single time course, and that a ligand-induced dimerization model becomes globally identifiable once an apparatus-dependent parameter is measured; their observations are time courses, not one equilibrium profile. \citet{raue2009} use parameter profiles to distinguish structural from practical nonidentifiability under a likelihood model. The ambiguity of Theorem~\ref{thm:exact} follows from the explicit reconstruction \eqref{eq:reconstructmain} and needs no likelihood.

\paragraph{Forward computation of competitive binding.}
The supplement of \citet{blay2020} (S3, Eq.~(S-3), p.~S8) gives $[P]_0-[P]-\sum_j[L_j]_0[P]/([P]+K_j)=0$. With $[P]=f$, $[P]_0=M$, $[L_j]_0=x_j$ and $\beta=0$ this is the forward equilibrium \eqref{eq:model}. Their computation takes known totals and affinities as inputs (S2, p.~S6) and solves the scalar equation with a bracketed solver (S3, p.~S10), so neither the equilibrium equation nor its scalar solution is a contribution of this paper. Our task is the inverse one: $q$, $a$ and $\delta$ range over a set, and the bounds require optimizing over that set and reconstructing the models that attain the endpoints. Their S8 (p.~S19) defines a two-condition ranking relative to the competing pool and does not recommend it for estimating dissociation constants quantitatively.

\paragraph{Prediction profile likelihood.} \citet{kreutz2012} constrain a model prediction and optimize a Gaussian observation likelihood over the remaining parameters. In their Eqs.~(9)--(10), identify the prediction $F(D_{\rm pred},\theta)$ with $T_{r(q,a)}(q_i)$ and the parameter $\theta$ with $(q,a)$ after eliminating the conservation root; the observed logits with known Gaussian errors define the likelihood, and the future abundance vector is the prediction design. This gives the profile criterion of Appendix~\ref{app:profile}, where the compact error ball and the finite positive scale interval justify the projection equivalence proved there. Two requirements of the method are not met automatically in our setting. Our implementation uses a local solver, which need not find the global optimum, and the chi-square cutoff is an asymptotic approximation whose regularity conditions are not known to hold for this nonidentified model. Prediction and calibration share $q$ and $a$, so a calibration measurement changes the feasible region and is not an independent observation of the scale.

\paragraph{Inference for partially identified parameters.}
\citet{imbens2004} distinguish confidence intervals that cover a partially identified parameter from intervals that cover its entire identification region, \citet{romano2010} develop inference for identified sets, and \citet{kaido2019} construct confidence intervals for scalar projections of parameters defined by moment inequalities and equalities, calibrating a critical value by bootstrap. These results are asymptotic. Our coverage argument is finite-sample and elementary: on the event that the input region contains the truth, every requested response lies in its reported interval, and a union bound over the stated Gaussian marginals bounds the probability of that event. Calibration in \citet{kaido2019} refers to a critical value; in this paper it refers to the scaling of the region (Proposition~\ref{prop:cal}) or to an additional binding measurement (Section~\ref{sec:cal}).

\paragraph{Set inversion.}
In the formulation of \citet{jaulin1993}, write $z=(q,a,\delta)$, let $h(z)$ return the observed fractions (and the calibration response when present), and let $V$ be their allowed set. Our compatible region is $h^{-1}(V)$ intersected with the prior restrictions. Their SIVIA algorithm (Section~5.1, pp.~1060--1061) encloses such a set using inclusion functions and subdivision of the longest side. Their Theorem~1 (Section~5.2.1, p.~1061) gives convergence when the inverse-set operator is continuous around the allowed observation set in the Hausdorff and complementary Hausdorff metrics; inner convergence additionally requires the feasible set to equal the closure of its interior, and Definition~6 (p.~1056) requires the width of the inclusion function to vanish with the width of the input box. We have not verified these hypotheses for the refinement of Section~\ref{sec:report}, for which we prove inclusion and nesting only. Theorems~\ref{thm:shift}--\ref{thm:target} need no subdivision: a separable scalar residual and a positive own-target derivative give the endpoints over a rectangle directly.

\paragraph{Learned models.}
\citet{norden2025} discuss structural identifiability in partially observed dynamical machine-learning models, and \citet{nasr2023} study counterfactual nonidentifiability in learned structural causal models. Both separate an observational fit from an identified prediction, for model classes and observation maps different from the equilibrium conservation model studied here.

\paragraph{RNA competition.} \citet{figliuzzi2013} model production, degradation, binding and recycling in steady-state competing-RNA systems, whereas our model holds the loaded pool fixed. \citet{bosson2014} combine miRNA and target concentration measurements with crosslinking-based binding information, and \citet{denzler2016} examine how miRNA levels, site complementarity and cooperativity affect regulated expression.

\paragraph{Measurements needed for an application.}
The bounds take as input the bound fraction $f/(K_j+f)$ of each target on an absolute scale, with a known error distribution on the logit scale, for every saturable binder of the resource. Expression fold changes, relative crosslinking counts and fitted model scores are not such fractions. Source and intervention abundances must share a physical scale, and source and response must be measured with compatible assay transformations and sampling conditions. An interval on absolute loading drift is not the same as an interval on fractional drift. Affinities that change under the intervention, cooperative binding between sites, a nonlinear background, mixtures of cells and unobserved saturable competitors all violate the model. The results of this paper are theoretical and synthetic and include no validation on biological data.

\begin{figure}[!htbp]\centering
\includegraphics[width=.92\textwidth]{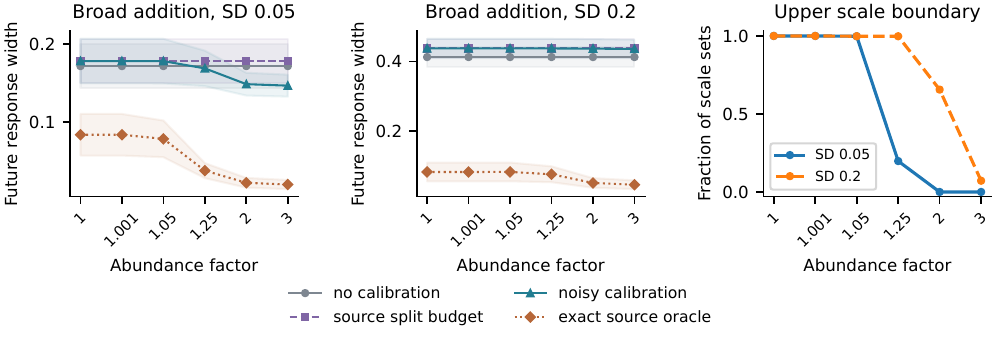}
\caption{One-target calibration panel, 500 paired observations per condition. The four methods spend the error budget differently: no calibration ($\alpha_S=.05$), source only with the split budget ($\alpha_S=.025$), noisy calibration, and an oracle with the exact source. Panels 1 and 2 show the data of the bottom row of Figure~\ref{fig:caldetails} (Table~\ref{tab:allA}), with bands of one between-system SD.}\label{fig:calibration}
\end{figure}

\begin{figure}[htbp]\centering
\includegraphics[width=.96\textwidth]{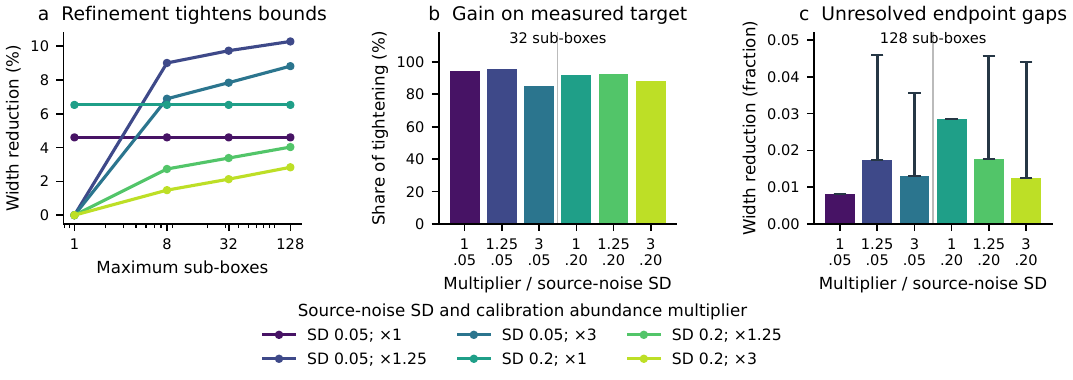}
\caption{Refinement chiefly narrows the interval of the measured target, and a gap to the feasible witnesses remains. The same 100 noise pairs are used in all six conditions. Left: refining the source region reduces width relative to the calibrated rectangle. Middle: the measured target receives most of the tightening (32 sub-boxes). Right: bars give the achieved width reduction and whiskers extend to the maximum allowed by feasible witnesses (128 sub-boxes); the whiskers are numerical brackets, not sampling error bars. A multiplier of 1 leaves abundances unchanged.}\label{fig:dependence}
\end{figure}
\section{Precision lost by rectangular calibration relaxation}
\label{app:calibration-dependence}
This appendix quantifies the precision lost when the set compatible with one noisy calibration readout is relaxed to a rectangle, which discards the dependence between source profile and scale. A refinement that keeps part of this dependence can only narrow the intervals, and it gives lower and upper bounds on the loss. The experiment uses synthetic observations. All conclusions concern fractional future occupancies under the stated model.

\begin{table}[!htbp]\centering

\begin{tabular}{@{}rrrrrr@{}}\toprule
$\sigma$ & Factor & $W_{32}$ & $W_{128}$ & $W_{\rm source}$ & Other\%\\\midrule
0.05 & 1 & 0.1702 & 0.1702 & 0.1719 & 0.37\\
0.05 & 1.25 & 0.1536 & 0.1527 & 0.1719 & 0.67\\
0.05 & 3 & 0.1356 & 0.1341 & 0.1719 & 1.72\\
0.20 & 1 & 0.4099 & 0.4099 & 0.4138 & 0.76\\
0.20 & 1.25 & 0.4237 & 0.4208 & 0.4138 & 0.38\\
0.20 & 3 & 0.4278 & 0.4248 & 0.4138 & 0.38\\
\bottomrule\end{tabular}
\caption{Matched calibration comparison, 100 evaluations per row. $W_{32}$ and $W_{128}$ are widths after at most 32 and 128 sub-boxes, the latter from Appendix~\ref{app:gpu}. Factor multiplies the calibration abundances. Other\% is the shrinkage on unmeasured targets at 32 sub-boxes, a post hoc summary.}\label{tab:calibration}

\end{table}

\subsection{Observation model and compatible set}
Let $x,x^{\rm cal},x'\in[0,\infty)^n$ be known abundances in the same units, with $x^{\rm cal}\geq x$. Affinities $K_j>0$ and the linear background $\beta\geq0$ are invariant; all saturable competitors are included. Calibration and future interventions have zero loading drift. For source free pool $f_0$, define $q_j=f_0/(K_j+f_0)$ and $a=(1+\beta)f_0>0$. The source, calibration and future conditions share the same unknown $(q,a)$.

The statistical model is $Z_j=\operatorname{logit}(q_j)+\epsilon_j$ and $Z_c=\operatorname{logit}(c_t)+\epsilon_c$, with marginal centered Gaussian errors of known positive standard deviations $\sigma_j,\sigma_c$. For $n$ source coordinates, the intervals $Z_j\pm\sigma_j\Phi^{-1}(1-\alpha_S/(2n))$ are inverted through the logistic function to obtain $Q$, and the interval $Z_c\pm\sigma_c\Phi^{-1}(1-\alpha_C/2)$ is inverted to obtain $C$, where $\Phi$ is the standard normal cumulative distribution function. The union-bound coverage argument does not require the source measurements and the calibration readout to be independent. The externally supplied restriction $a\in A$ is an assumption, not an estimated confidence event. If the logistic function saturates in floating point, the computation is treated as a numerical failure; the value is not clipped to the interior.

The observed constraints are a compact interior source rectangle $Q=[l,u]\subset(0,1)^n$, a compact positive external scale interval $A=[a_L,a_U]$, and a single calibration-target interval $C=[c_L,c_U]\subset(0,1)$. Let $t$ be the calibration target and $J$ the requested future targets. With
\begin{equation}
 T_r(q)=\frac{rq}{1-q+rq},\qquad
 H(r;q,a,x^*)=a(r-1)+\sum_jx^*_jT_r(q_j)-x^\top q,
\end{equation}
write $r_*(q,a)$ for the calibration or future root as appropriate. Its derivative is
\begin{equation}
 \partial_r H=a+\sum_jx^*_j\frac{q_j(1-q_j)}{[1+(r-1)q_j]^2}\geq a>0.
\end{equation}
Since $H(0)=-a-x^\top q<0$ and $H(r)\to\infty$, there is a unique positive root. The implicit function theorem gives a continuous root and continuous responses on the compact domain. Define
\begin{equation}
 c_t(q,a)=T_{r_{\rm cal}(q,a)}(q_t),\quad
 y_j(q,a)=T_{r_{\rm future}(q,a)}(q_j),\quad
 F=\{(q,a)\in Q\times A:c_t(q,a)\in C\}.
\end{equation}
This set is compact and may be empty. Reconstruction with $\beta=0$ gives
\begin{equation}
 f_0=a,\qquad K_j=a(1-q_j)/q_j,\qquad M=a+x^\top q.
\end{equation}
It reproduces the source fractions and both intervention equations $f+\sum_jx^*_jf/(K_j+f)=M$. An arbitrary fixed $\beta\geq0$ instead uses $f_0=a/(1+\beta)$ and gives the same reduced responses.

\subsection{Sub-box calibration projection and rectangular bounds}
For a compact source sub-box $B$ and fixed scale $a$, put
\begin{equation}
 L_B(a)=\min_{q\in B}c_t(q,a),\qquad U_B(a)=\max_{q\in B}c_t(q,a).
\end{equation}
Extrema are attained. Uniform continuity on the compact product bounds either envelope difference by $\sup_{q\in B}|c_t(q,a)-c_t(q,b)|$, proving continuity. Because $H(1;q,a,x^{\rm cal})=(x^{\rm cal}-x)^\top q\geq0$, $r_{\rm cal}\leq1$. Implicit differentiation gives
\begin{equation}
 \frac{dr_{\rm cal}}{da}=\frac{1-r_{\rm cal}}{\partial_rH}\geq0,\qquad
 \frac{dc_t}{da}=\frac{q_t(1-q_t)}{[1+(r_{\rm cal}-1)q_t]^2}\frac{dr_{\rm cal}}{da}\geq0.
\end{equation}
A nonzero addition makes both derivatives positive. For $a<b$, the positive continuous difference $c_t(q,b)-c_t(q,a)$ has a positive minimum on compact $B$; thus both envelopes are strictly increasing. For a null calibration, one that leaves the abundances unchanged, they are constant in scale.

At any fixed scale the continuous image of connected $B$ is the entire interval $[L_B(a),U_B(a)]$. Therefore the compatible scale projection using a parent restriction $A_p$ is exactly
\begin{equation}
 P_B=A_p\cap\{a:U_B(a)\geq c_L\}\cap\{a:L_B(a)\leq c_U\}.
\end{equation}
It is closed, interval-valued or empty. If $U_B(a_{p,U})<c_L$ or $L_B(a_{p,L})>c_U$, it is empty. Otherwise its lower endpoint is $a_{p,L}$ when $U_B(a_{p,L})\geq c_L$, and the unique crossing $U_B(a)=c_L$ otherwise. Its upper endpoint is $a_{p,U}$ when $L_B(a_{p,U})\leq c_U$, and the unique crossing $L_B(a)=c_U$ otherwise. Crossed endpoints mean that the projection is empty, and equal endpoints give a singleton that is included. Because the inequalities are weak, observations on the boundary are included. For a null calibration the projection is obtained by direct interval intersection rather than by strict inversion.

The rectangular response calculation can also be justified directly. At fixed $r$, each residual contribution $g_j(s)=x'_jT_r(s)-x_js$ has
\begin{equation}
 g_j'(s)=\frac{x'_jr}{[1+(r-1)s]^2}-x_j,\qquad
 g_j''(s)=-\frac{2x'_jr(r-1)}{[1+(r-1)s]^3}.
\end{equation}
For positive abundances and $r\ne0,1$, extrema can occur only at the interval endpoints or the admissible stationary point
\begin{equation}
 s_* = \frac{\sqrt{x'_jr/x_j}-1}{r-1}.
\end{equation} At $r=0$, $g_j(s)=-x_js$; at $r=1$, $g_j(s)=(x'_j-x_j)s$, so their extrema are endpoint values. If $x'_j=0$, the first linear expression applies for every $r$. If $x_j=0$ and $r>0$, $g_j(s)=x'_jT_r(s)$ is nondecreasing, with extrema at the endpoints. If both abundances vanish, every coordinate value attains zero. For $r>1$, the scale term $a(r-1)$ is minimized at the lower scale endpoint and maximized at the upper endpoint; for $r<1$ these choices reverse, and for $r=1$ it vanishes. Independent coordinate choices then yield attained residual envelopes $H_{\min},H_{\max}$. Uniform continuity proves envelope continuity. The inequality
\begin{equation}
 H(r_2;\theta)-H(r_1;\theta)\geq a_{p,L}(r_2-r_1),\qquad r_2>r_1,
\end{equation}
survives both minimization and maximization. Each envelope has one positive zero. At fixed $r$, the continuous scalar image of the connected rectangle fills $[H_{\min}(r),H_{\max}(r)]$, so feasible shifts are precisely the interval between the zero of $H_{\max}$ and the zero of $H_{\min}$.

For a future target $j$, let $d_k=1+(r-1)q_k$, $w_k=q_k(1-q_k)/d_k^2$, $v_j=r/d_j^2$, $D_r=a+\sum_kx'_kw_k$. Differentiating through the root yields
\begin{equation}
 \frac{dr}{dq_j}=\frac{x_j-x'_jv_j}{D_r},\qquad
 \frac{dy_j}{dq_j}=v_j+w_j\frac{x_j-x'_jv_j}{D_r}
 =\frac{v_j(a+\sum_{k\ne j}x'_kw_k)+x_jw_j}{D_r}>0.
\end{equation}
Strict positivity includes zero target abundances because $a,v_j>0$. Fixing $q_j$ to its lower or upper endpoint therefore gives the respective response extremum; on that restricted face, transport is increasing in $r$. The two restricted envelope roots give attained sharp marginal bounds and full rectangular physical witnesses. The bounds are sharp for each target separately and need not be attained jointly across targets.

\subsection{Refinement invariant, coverage and nesting}
The baseline encloses $F$ in $Q\times A_0$, where $A_0=\operatorname{proj}_aF$ in exact arithmetic; a valid numerical enclosure may be used with its stated arithmetic qualification. Each active leaf of the subdivision is a triple $(B,A_B,I_B)$: a source sub-box, a compatible scale enclosure within its parent's scale interval, and future marginal intervals. The invariant is that the leaf rectangles cover all of $F$, that the future intervals of each leaf cover every feasible response in that leaf, and that child intervals are contained in parent intervals.

Initially the invariant holds by calibration projection and rectangular prediction. A split divides a nondegenerate coordinate at the midpoint of its logit endpoints, giving two closed children whose union is the parent box. The calibration projection for either child uses the parent's scale interval. Every feasible parent point lies in at least one child; its calibration is in $C$, so its scale belongs to that child's exact projection and hence to its valid enclosure. Thus the children together contain every feasible point of the parent. A child may be discarded only when its exact projection is empty.

For each surviving child, the rectangular future bounds are computed and intersected with the parent's intervals. Both intervals contain every feasible response of the child, so the intersection remains valid, and replacing the parent by its children preserves the invariant. If the calculation for either child cannot be resolved, the whole split is discarded and the parent, which is valid, is kept. The split is also discarded when an already verified feasible witness contradicts a child that was found to be empty.

By induction, the invariant holds for any finite deterministic sequence of such operations, including sequences whose priorities depend on the observed constraints and on already verified feasible witnesses. If the active leaves are $\mathcal L$, the reported endpoints are
\begin{equation}
 L_{{\rm out},j}=\min_{B\in\mathcal L} I_{B,j}^{L},\qquad
 U_{{\rm out},j}=\max_{B\in\mathcal L} I_{B,j}^{U}.
\end{equation}
Every compatible response lies in this hull. A child interval lies inside its parent's interval, so replacing a parent cannot reduce the global lower endpoint or increase the global upper endpoint. Hence the reported intervals are nested as the number of sub-boxes increases, and all of them lie inside the baseline interval. When the allowed number of sub-boxes is reached, the current hull is returned. The argument proves validity for finite subdivision; it gives neither sharpness nor a convergence rate.

If the unrefined calculation fails numerically, the report is the trivial interval $[0,1]^{|J|}$; an incompatible calibration gives the empty set. Inputs with invalid dimensions, units or noise scales, and unsupported designs, are rejected. On the event that the source rectangle and the calibration interval both contain their true values, the true parameter belongs to $F$, so it is covered by every valid refinement, including one in which a parent's bound is kept. With $\alpha_S=\alpha_C=.025$, the marginal Gaussian construction gives this event probability at least $.95$ by a union bound, which does not require the source and calibration errors to be independent. The calibrated set cannot be empty on that event. The coverage statement is unconditional and holds in real arithmetic; it is not conditional on the computation succeeding or on the reported set being nonempty. The finite operations are measurable, so a stopping rule that depends on the observed data does not invalidate the inclusion argument.

\subsection{Exact reference cases}
When $x^{\rm cal}=x$, uniqueness gives $r_{\rm cal}=1$ and $c_t(q,a)=q_t$. Thus
\begin{equation}
 Q^*=\{q\in Q:q_t\in C\},\qquad F=Q^*\times A.
\end{equation}
The coordinate interval is $[\max(l_t,c_L),\min(u_t,c_U)]$, or empty when its endpoints cross. Sharp rectangular prediction on $Q^*\times A$ is consequently exact for each marginal in real arithmetic, without subdivision. The baseline uses the full rectangle $Q$, so its loss can be positive even though calibration does not restrict scale. For such a null calibration, improvements with a single sub-box are due to this analytic coordinate contraction and are identified separately.

If $Q=\{q\}$, the calibrated set is $\{q\}\times A_{\rm cal}$. For future prediction, $dr/da=-(r-1)/\partial_rH$, and the sign of $r-1$ is fixed by $H(1)$. Hence the response is monotone or constant over $A_{\rm cal}$, and its endpoint scales yield the exact marginal range. This exact-source case is a reference for checking the implementation when there is no source--scale dependence.

\subsection{Feasible witnesses and the remaining precision gap}
The candidate profiles and scales in a leaf are its six rectangular endpoint models and its logit/geometric midpoint. If a candidate's scale does not satisfy the calibration constraint, its profile is held fixed and its attainable calibration range over the leaf's scale interval is intersected with $C$. For a nonzero addition this range is monotone. The midpoint $c$ of the intersection is then inverted through
\begin{equation}
 r=\frac{c/(1-c)}{q_t/(1-q_t)},\qquad
 a=\frac{x^\top q-\sum_jx_j^{\rm cal}T_r(q_j)}{r-1}.
\end{equation}
A numerically unstable inverse is not accepted as a witness; rejecting a witness never removes any part of the outer region. Each candidate is then checked independently by solving the physical conservation equation for the calibration and future conditions, using $K_j=a(1-q_j)/q_j$, $M=a+x^\top q$ and a positive free-pool root bracket $[0,M]$ at $\beta=0$. A witness is accepted only after the source rectangle, the scale bounds, the calibration interval and both normalized residuals have been checked. This independent check does not use the rectangular root and envelope calculations. Neither the true future response nor any unobserved physical parameter enters candidate generation or repair.

For nonempty $F$, continuity and compactness give exact target extrema $m_j,M_j$. For checked feasible witnesses let $L_{w,j}$ and $U_{w,j}$ be their minimum and maximum responses. Then
\begin{equation}
 L_{{\rm out},j}\leq m_j\leq L_{w,j}\leq U_{w,j}\leq M_j\leq U_{{\rm out},j}.
\end{equation}
Thus the two endpoint gaps $L_{w,j}-L_{{\rm out},j}$ and $U_{{\rm out},j}-U_{w,j}$ bound the unresolved endpoint errors. If $W_{\rm in}=U_w-L_w$, $W_{\rm out}=U_{\rm out}-L_{\rm out}$, $W_{\rm exact}=M-m$ and $W_{\rm rect}=U_{\rm rect}-L_{\rm rect}$, the width of the sharp bounds on the unrefined calibrated rectangle $Q\times A_0$, then by nesting
\begin{equation}
 W_{\rm in}\leq W_{\rm exact}\leq W_{\rm out}\leq W_{\rm rect},\qquad
 W_{\rm rect}-W_{\rm out}\leq W_{\rm rect}-W_{\rm exact}\leq W_{\rm rect}-W_{\rm in}.
\end{equation}
The loss-bracket width is the sum of the endpoint gaps. These inequalities persist under averaging with fixed nonnegative weights. Without witnesses the gaps are unresolved, and an empty set is reported with width zero but has no extrema. The witnesses come from a finite search, so their extremes are inner bounds and not an exact reference. The refinement stops early only when all six available gaps are at most $10^{-4}$; stops that occur because the allowed number of sub-boxes is reached and stops caused by unresolved calculations are counted separately.

\subsection{Paired comparison and evaluation}
Replicates 0 and 1 of each system were used for a preliminary check of the computation and are excluded; the comparison uses replicates 2--21. It covers all five systems, the noise levels $.05,.20$ and the broad factors $1,1.25,3$. Each system has a single calibration target, respectively $0,3,7,0,3$. The future targets are $[0,3,7]$ under the mixed abundance intervention. Both methods use exactly the same $Q,C,A$, abundances and error budgets, with $A=[10^{-4}\sum x,100\sum x]$.

The design has 600 condition evaluations from 100 source/calibration noise pairs, each of which is used in all six conditions. Targets, conditions that share a noise pair, and leaves are not independent replicates.

The maximum numbers of active sub-boxes are $1,8,32,128$, and the corresponding refinements are nested. The leaf chosen for splitting is the one with the largest potential endpoint gap to the global feasible witnesses, or with the largest response width when there are no witnesses; ties are broken by order of creation. The split coordinate maximizes the ratio of its current to its initial logit span, with weight four for the calibration target and one otherwise, and ties go to the lowest coordinate. Splits are made at logit midpoints. The gaps at each number of sub-boxes are computed from the leaf enclosures and the physical witnesses of that stage. The true future responses are used only in the evaluation.

Within each observation, width is the mean of the three marginal widths, and coverage requires all three true responses to be included. The main summaries average observation values within each system and, for complete balanced conditions, equally over the five systems. Paired tightening is the baseline width minus the refined width. The percentage reduction is computed from the ratio of these mean widths and is not the mean of individual percentages. An empty set counts as not covering and has width zero; widths conditional on a nonempty set and the numbers of empty sets are also reported. Full-range intervals are included in the averages over all observations. Threshold decisions at $.25,.5,.75$ use a $10^{-9}$ guard: a report is declared above the threshold when $L-10^{-9}\geq t$, below it when $U+10^{-9}<t$, and abstains otherwise. Empty and full-range reports abstain. We report false-decision counts together with two separate denominators: the number of decisions actually made, and all nine target--threshold opportunities per observation. Coverage is checked with a numerical tolerance of $10^{-8}$.

Each system has 20 noise draws per condition. The uncertainty of its joint coverage is summarized by the nominal Wilson interval
\begin{equation}
 \frac{\widehat p+z^2/(2m)\ \pm\ z\sqrt{\widehat p(1-\widehat p)/m+z^2/(4m^2)}}{1+z^2/m},\quad z=\Phi^{-1}(.975).
\end{equation}
Means and paired differences over the five systems are reported with the minimum and maximum system values, as in Appendix~\ref{app:metrics}; five systems do not support a parametric interval. Within each condition, the plotted curves use the same observations at every number of sub-boxes, namely those processed at all of them.

\subsection{Numerical settings}
The relative tolerance for roots is $2\times10^{-11}$, the normalized residual tolerance is $10^{-10}$, the log-bracket tolerance for scales is $10^{-6}$, and the output guard on responses is $10^{-10}$. Witness constraints and independently reconstructed residuals are checked to $10^{-10}$. If a computed child bound falls outside its parent's bound by more than $10^{-8}$, the split is discarded and the parent's bound is kept. Reported gains are not clipped. Appendix~\ref{app:gpu} repeats the comparison on the same observations with up to 128 sub-boxes.

The real-arithmetic proof assumes valid projection, response and witness enclosures; the computations are diagnostics at the stated tolerances.
\section{Refinement with up to 128 sub-boxes and target attribution}\label{app:gpu}
\subsection{Computation}
This appendix repeats the refinement comparison of the preceding appendix on the same 600 observations with $1$, $8$, $32$ and $128$ sub-boxes, and attributes the tightening to individual targets. It adds no new sample. The results in Table~\ref{tab:gpuall} and the 128-sub-box results were computed with a GPU implementation of the same algorithm, which evaluates the envelope extrema, the target-restricted root solves and the calibration inversions as proved above. It finds roots by bisection to relative bracket width $(2\times10^{-11})/8$ where the CPU implementation uses Brent's algorithm, with the same $10^{-10}$ residual threshold, $10^{-6}$ scale log-bracket tolerance and outward $10^{-10}$ output guard, so the two implementations agree to these tolerances and not bit for bit; at 32 sub-boxes they give the same widths and gains to the digits shown in Tables~\ref{tab:targetattribution} and~\ref{tab:gpuall}. Near unit shift both evaluate $g_j$ in a cancellation-stable form and locate its stationary point from the sign of the log-derivative at the coordinate endpoints. As in the preceding appendix, a numerical failure returns the full range and no decision, a mathematically incompatible calibration returns the empty set, and a sub-box whose calculation fails keeps its parent's bound. Only the zero-drift, componentwise-addition calibration design is covered.

In all 400 cases whose calibration changes the abundances, the six-endpoint gap sum stays above the $10^{-4}$ stopping criterion even with 128 sub-boxes. The 200 cases whose calibration leaves the abundances unchanged close with one sub-box, because their source-coordinate contraction is exact in real arithmetic.

\subsection{Target attribution and matched baselines}
Let $w^{R}_{ij}$ and $w^{B}_{ij}$ denote the calibrated-rectangle and refined widths for observation $i$ and future target $j$, and let $t_i$ be the calibration target of observation $i$. The share of total absolute tightening on calibration targets is
\[
 S=\frac{\sum_i(w^{R}_{i,t_i}-w^{B}_{i,t_i})}
 {\sum_i\sum_{j\in J}(w^{R}_{ij}-w^{B}_{ij})}.
\]
It is a ratio of sums, not the average of per-observation shares. The reduction on the other targets is
\[
 G_{\neg t}=1-
 \frac{\sum_i\sum_{j\in J\setminus\{t_i\}}w^{B}_{ij}}
 {\sum_i\sum_{j\in J\setminus\{t_i\}}w^{R}_{ij}}.
\]
The two non-calibration targets are averaged within each observation before aggregation over systems; they are not independent experimental units. Both quantities are post hoc: they were defined after the 32-sub-box results had been seen, and they are descriptive.

The full-budget source-only baseline uses the identical source observation, target set, future intervention and external scale interval, and spends all of $\alpha=.05$ on source uncertainty. Calibration uses $.025$ for the source and $.025$ for its readout, and the split-source baseline spends $.025$ on the source without calibration. We report all three comparisons: refinement against the calibrated rectangle measures the loss from discarding dependence, and comparison with the full-budget source-only baseline measures the net value of calibration under a fixed total error budget. Ratios weight observations equally and, in these balanced cells, the five systems equally. In the comparison with the full-budget baseline below, positive percentages mean wider intervals.

\begin{table}[!htb]\centering

\begin{tabular}{@{}lrrrrrrrr@{}}\toprule
Sub-boxes & $\sigma$ & Factor & $n$ & Width & Gain\% & vs source\% & Cal. share\% & Other\%\\\midrule
32 & 0.05 & 1 & 100 & 0.170166 & 4.600 & -1.012 & 94.60 & 0.371\\
32 & 0.05 & 1.25 & 100 & 0.153611 & 9.725 & -10.642 & 95.39 & 0.670\\
32 & 0.05 & 3 & 100 & 0.135576 & 7.835 & -21.133 & 85.29 & 1.723\\
32 & 0.20 & 1 & 100 & 0.409898 & 6.521 & -0.955 & 92.19 & 0.761\\
32 & 0.20 & 1.25 & 100 & 0.423678 & 3.378 & +2.375 & 92.56 & 0.376\\
32 & 0.20 & 3 & 100 & 0.427823 & 2.129 & +3.376 & 88.04 & 0.381\\
128 & 0.05 & 1 & 100 & 0.170166 & 4.600 & -1.012 & 94.60 & 0.371\\
128 & 0.05 & 1.25 & 100 & 0.152679 & 10.273 & -11.184 & 95.09 & 0.754\\
128 & 0.05 & 3 & 100 & 0.134140 & 8.811 & -21.969 & 84.51 & 2.040\\
128 & 0.20 & 1 & 100 & 0.409898 & 6.521 & -0.955 & 92.19 & 0.761\\
128 & 0.20 & 1.25 & 100 & 0.420833 & 4.027 & +1.688 & 93.04 & 0.419\\
128 & 0.20 & 3 & 100 & 0.424752 & 2.832 & +2.634 & 89.33 & 0.452\\
\bottomrule\end{tabular}
\caption{Refinement with 32 and 128 sub-boxes on the same observations. Gain is relative to the calibrated rectangle; vs source is relative to the full-budget source-only baseline. Cal.\ share and Other are the post hoc attribution quantities $S$ and $G_{\neg t}$.}\label{tab:targetattribution}
\end{table}

With 32 sub-boxes, calibration targets account for 85.29--95.39\% of the tightening in the cases whose calibration changes the abundances; including the unchanged-abundance cases gives the same minimum and maximum. The other targets improve by 0.371--1.723\% over all six conditions. With 128 sub-boxes, 84.51--95.09\% of the tightening still falls on calibration targets. More subdivision reduces the numerical gap but leaves the tightening concentrated on the calibration target. With 128 sub-boxes the mean remaining endpoint-gap sums in the cells whose calibration changes the abundances are $.022674$--$.031727$, which exceeds the achieved absolute tightening in all four of those cells.

\subsection{All sub-box counts and coverage}
Table~\ref{tab:gpuall} gives every condition and number of sub-boxes. Joint coverage is $100/100$ in each cell at every number of sub-boxes, and abstention rates are over all nine target--threshold opportunities. There are no empty sets, no full-range intervals and no false determinate decisions. Within each of the five systems coverage is $20/20$, with a nominal 95\% Wilson interval of approximately $[.839,1]$; the pooled $100/100$ has Wilson interval approximately $[.963,1]$, conditional on the fixed synthetic design. The same observations are used at every number of sub-boxes, so the rows are not independent coverage studies. Variability over the five systems and $t_4$ contrasts use the formulas of the preceding appendix; the loss bracket in the table is a numerical bracket, not a sampling interval. Finite subdivision narrows the calibrated interval but is not shown to be sharp.
\begin{longtable}{rrrrrrrrr}

\toprule $\sigma$ & Factor & Sub-boxes & Width & Gain\% & Loss lower & Loss upper & Gap sum & Abstain\\\midrule\endfirsthead
\toprule $\sigma$ & Factor & Sub-boxes & Width & Gain\% & Loss lower & Loss upper & Gap sum & Abstain\\\midrule\endhead
\midrule\multicolumn{9}{r}{Table~\ref{tab:gpuall} continues on the next page.}\\
\endfoot
\endlastfoot
0.05 & 1 & 1 & 0.170166 & 4.600 & 0.008205 & 0.008205 & 0.000000 & 0.186\\
0.05 & 1 & 8 & 0.170166 & 4.600 & 0.008205 & 0.008205 & 0.000000 & 0.186\\
0.05 & 1 & 32 & 0.170166 & 4.600 & 0.008205 & 0.008205 & 0.000000 & 0.186\\
0.05 & 1 & 128 & 0.170166 & 4.600 & 0.008205 & 0.008205 & 0.000000 & 0.186\\
0.05 & 1.25 & 1 & 0.170160 & 0.000 & 0.000000 & 0.081236 & 0.081236 & 0.199\\
0.05 & 1.25 & 8 & 0.154846 & 8.999 & 0.015313 & 0.050748 & 0.035435 & 0.173\\
0.05 & 1.25 & 32 & 0.153611 & 9.725 & 0.016549 & 0.048538 & 0.031990 & 0.172\\
0.05 & 1.25 & 128 & 0.152679 & 10.273 & 0.017480 & 0.045881 & 0.028401 & 0.172\\
0.05 & 3 & 1 & 0.147102 & 0.000 & 0.000000 & 0.051122 & 0.051122 & 0.160\\
0.05 & 3 & 8 & 0.136977 & 6.883 & 0.010125 & 0.038494 & 0.028369 & 0.136\\
0.05 & 3 & 32 & 0.135576 & 7.835 & 0.011525 & 0.037465 & 0.025940 & 0.133\\
0.05 & 3 & 128 & 0.134140 & 8.811 & 0.012962 & 0.035636 & 0.022674 & 0.130\\
0.20 & 1 & 1 & 0.409898 & 6.521 & 0.028592 & 0.028592 & 0.000000 & 0.558\\
0.20 & 1 & 8 & 0.409898 & 6.521 & 0.028592 & 0.028592 & 0.000000 & 0.558\\
0.20 & 1 & 32 & 0.409898 & 6.521 & 0.028592 & 0.028592 & 0.000000 & 0.558\\
0.20 & 1 & 128 & 0.409898 & 6.521 & 0.028592 & 0.028592 & 0.000000 & 0.558\\
0.20 & 1.25 & 1 & 0.438490 & 0.000 & 0.000000 & 0.163713 & 0.163713 & 0.602\\
0.20 & 1.25 & 8 & 0.426515 & 2.731 & 0.011975 & 0.051467 & 0.039492 & 0.583\\
0.20 & 1.25 & 32 & 0.423678 & 3.378 & 0.014812 & 0.047833 & 0.033021 & 0.583\\
0.20 & 1.25 & 128 & 0.420833 & 4.027 & 0.017657 & 0.045785 & 0.028128 & 0.578\\
0.20 & 3 & 1 & 0.437130 & 0.000 & 0.000000 & 0.105371 & 0.105371 & 0.601\\
0.20 & 3 & 8 & 0.430662 & 1.480 & 0.006468 & 0.049196 & 0.042728 & 0.590\\*
0.20 & 3 & 32 & 0.427823 & 2.129 & 0.009308 & 0.046495 & 0.037187 & 0.588\\*
0.20 & 3 & 128 & 0.424752 & 2.832 & 0.012378 & 0.044106 & 0.031727 & 0.583\\*
\captionbottomrule
\caption{Every condition and number of sub-boxes, $n=100$ observations per row. Widths average three future targets within each observation. The loss bracket bounds the loss from the rectangular relaxation in real arithmetic; it is evaluated in float64. For calibration factors other than 1 the residual gaps do not close.}\label{tab:gpuall}\\
\end{longtable}

\section{A bound on calibration relaxation under exact projection}
\label{app:calibration-error}
The following result quantifies a specific loss of dependence by applying a coordinate Lipschitz argument to this conservation law. All statements in this section concern real arithmetic and fixed calibration and future loading.

Let $Q\subset(0,1)^n$ be a compact rectangle, $A=[a_L,a_U]\subset(0,\infty)$, and $F\subseteq Q\times A$ the set satisfying a closed calibration interval under the componentwise-addition assumptions of Proposition~\ref{thm:cal}. For a finite box cover, write
\[
 F_B=F\cap(B\times A),\qquad
 A_B=\operatorname{proj}_a F_B,\qquad R_B=B\times A_B.
\]
We retain only the boxes for which $F_B$ is nonempty. The scale projections in this statement are exact. For these calibration assumptions they are compact intervals; the same-scale argument below only needs their compactness and defining projection property.

\begin{proposition}[Exact-projection relaxation error]
\label{thm:calibration-error}
Suppose $F\ne\varnothing$. Let $C_{jk,B}$ uniformly bound $|\partial y_j/\partial q_k|$ on $R_B$, and put
\[
 \vartheta_{j,B}=\sum_k C_{jk,B}(u_{k,B}-l_{k,B}),\qquad
 \vartheta_j=\max_B\vartheta_{j,B}.
\]
Let $[L_j,U_j]$ be the hull of the response intervals over the retained $R_B$, and let $m_j=\min_F y_j$, $M_j=\max_F y_j$. Then
\begin{align*}
 0&\le m_j-L_j\le\vartheta_j,\\
 0&\le U_j-M_j\le\vartheta_j,\\
 0&\le (U_j-L_j)-(M_j-m_j)\le2\vartheta_j.
\end{align*}
These inequalities remain valid if each relaxed response interval is intersected with an inherited interval containing every response from its $F_B$.
\end{proposition}

\emph{Proof.} For $(q,a)\in R_B$, the definition of the exact projection supplies $(\widetilde q,a)\in F_B$. The segment joining $q$ and $\widetilde q$ stays in the convex source box at that same scale. Integrating the source derivatives along it gives
\[
 |y_j(q,a)-y_j(\widetilde q,a)|
 \le\sum_k C_{jk,B}|q_k-\widetilde q_k|
 \le\vartheta_{j,B}.
\]
The feasible set and its projections are compact, and the equilibrium response is continuous, so all stated extrema are attained. Since $F_B\subseteq R_B$, both local endpoint discrepancies lie in $[0,\vartheta_{j,B}]$. Taking the hull across boxes bounds each global discrepancy by their maximum. Adding the endpoint inequalities proves the width result. A valid inherited intersection contains the feasible endpoints and only tightens the relaxed ones.\hfill$\square$

\subsection{Uniform constants from the conservation law}\label{app:uniform-constants}
Write $d_k=1+(r-1)q_k$, $v_k=r/d_k^2$, $w_k=q_k(1-q_k)/d_k^2$, and $D_r=a+\sum_kx'_kw_k$. Implicit differentiation gives
\begin{align}
 \frac{\partial y_j}{\partial q_k}
 &=\mathbf 1_{\{j=k\}}v_j+
     \frac{w_j(x_k-x'_kv_k)}{D_r},\label{eq:new-derivative}\\
 \frac{\partial y_j}{\partial q_j}
 &=\frac{v_j(a+\sum_{k\ne j}x'_kw_k)+x_jw_j}{D_r}>0.
 \label{eq:new-cancellation}
\end{align}
The second identity cancels the own-target term before bounding it. Neither identity divides by $r-1$.

One finite, computable choice of constants follows. On $B=[l,u]$ and $[b_L,b_U]\subseteq A$, define $X_L=x^\top l$, $X_U=x^\top u$, and $\Xi=\sum_kx'_ku_k/(1-u_k)$. Every root lies in
\begin{align*}
 \tilde r_L&=\min\left\{\frac{b_L+X_L}{b_L+\Xi},
                        \frac{b_U+X_L}{b_U+\Xi}\right\},\\
 \tilde r_U&=1+X_U/b_L.
\end{align*}
Indeed $T_r(q_k)\le r u_k/(1-u_k)$ gives the lower bound, and nonnegativity of bound mass gives the upper bound. The relevant ratio in $a$ is monotone, so its minimum occurs at an endpoint. The signs of the minimum and maximum of $(x'-x)^\top q$ additionally permit $\tilde r_U\le1$ or $\tilde r_L\ge1$, respectively.

For $v(q,r)=r/(1-q+rq)^2$, its minimum over each coordinate rectangle occurs at a corner. Its maximum is the larger of its values at $q=l_k,u_k$ and $r$ equal to $(1-q)/q$ clipped to $[\tilde r_L,\tilde r_U]$. For $w(q,r)=q(1-q)/(1-q+rq)^2$, its minimum is the smaller endpoint value at $\tilde r_U$; its maximum is at $\tilde r_L$ and $q=1/(1+\tilde r_L)$ clipped to $[l_k,u_k]$. These rules follow by differentiation: $v$ has a unique maximum as a function of $r$ and is monotone in $q$ at fixed $r$; $w$ decreases in $r$ and has its unique maximum in $q$ at $1/(1+r)$. Denote the resulting bounds by $v_k^-,v_k^+,w_k^-,w_k^+$.

In particular, $D_r\ge b_L+\sum_kx'_kw_k^->0$. The tighter ratio bound
\[
 \frac{w_j}{D_r}\le \psi_j:=
 \frac{w_j^+}{b_L+\sum_{k\ne j}x'_kw_k^-+x'_jw_j^+}
\]
follows from monotonicity of $z/(c+x'_jz)$ for $c>0$. Valid derivative constants are
\begin{align*}
 C_{jk}&=\psi_j\max\{|x_k-x'_kv_k^-|,|x_k-x'_kv_k^+|\},
 \quad k\ne j,\\
 C_{jj}&=v_j^++\max\{0,x_j-x'_jv_j^-\}\psi_j.
\end{align*}
When $x'_j>0$, the diagonal bound can also be intersected with $\max\{v_j^+,x_j/x'_j\}$: the exact derivative in \eqref{eq:new-cancellation} is a convex combination of $v_j$ and $x_j/x'_j$, with $v_j\le v_j^+$. Zero abundances cause no division by zero under the stated rule. Singleton source coordinates contribute zero width. These bounds use fraction coordinates. A logit-coordinate version must multiply each derivative bound by an upper bound on $q_k(1-q_k)$ before multiplying by logit width.

\subsection{Special cases, numerical enlargement and convergence}
If $x'=x$, then $r=1$ identically, $y=q$, and the derivative matrix is exactly the identity. The general derivatives are continuous at unit shift. If the calibration is null, that is, leaves the abundances unchanged, its observed source coordinate is first intersected with the calibration interval; the resulting feasible set is a rectangle times $A$, or is empty. Exact-source calibration also has no source-dependence relaxation when its scale projection is exact. Empty feasible sets do not have the finite extrema in Proposition~\ref{thm:calibration-error}.

A numerical projection enlargement needs a separate error term. Suppose $\widehat A_B\supseteq A_B$ and
\[
 \sup_{a\in\widehat A_B}\operatorname{dist}(a,A_B)
 \le\zeta^a_B
\]
is proved. Since $\partial y_j/\partial a=-w_j(r-1)/D_r$, a valid scale constant is $E_{j,B}=\psi_j\max\{|\tilde r_L-1|,|\tilde r_U-1|\}$ computed on the enlarged rectangle. Moving first to a nearest feasible scale and then to a calibrated source in the same box replaces $\vartheta_{j,B}$ by $\vartheta_{j,B}+E_{j,B}\zeta^a_B$. Any proved response-enclosure error is added separately. A leaf whose feasible set may be empty lacks the required feasible comparison point.

The distinction is necessary even for an exact source. With $q=1/2$, $x=1$, and $x'=x^c=2$, an exact calibration response $1/3$ selects $a=1/3$. An enlarged projection also containing $a=10/7$ admits response $3/7$. Source width and hence $\vartheta$ are zero, but the upper discrepancy is $2/21$. Both models are the physical models verified in Appendix~\ref{app:exact}; the second is excluded by this calibration constraint.

For a nonzero componentwise calibration addition, recompute $w_k^\pm$ using $x^c$ and the calibration-root range (extended up to $1$ for the root-to-one argument). Let $h_{\min}=(x^c-x)^\top l>0$ and $D^c_{\max}=a_U+\sum_kx^c_kw_k^+$. The root-to-one conservation identity gives $1-r_{\rm cal}\ge h_{\min}/D^c_{\max}$, and consequently
\[
 \frac{\partial y^c_{j_c}}{\partial a}
 \ge\kappa:=\frac{w^-_{j_c}h_{\min}}{(D^c_{\max})^2}>0.
\]
This lower slope also holds for the exact response envelopes. If their uniform outward errors are proved at most $\zeta_c$, and inverse brackets have log-width at most $\varsigma$, a sufficient scale error is $\zeta_c/\kappa+a_U(e^{\varsigma}-1)$. Weak sensitivity can make this bound large. The floating-point bracket checks and output guard of the implementation do not prove $\zeta_c$, so their log tolerance alone cannot establish this projection error.

Finally, on a fixed compact interior source domain with scale bounded away from zero, the constants have a common finite upper bound. If an exact-projection refinement actually forces maximum retained source-box diameter to zero, Proposition~\ref{thm:calibration-error} implies endpoint convergence. One sufficient fairness condition is to bisect every retained box in every nonconstant coordinate in each refinement round. The response-priority heuristic used in the experiments does not establish that condition. Unresolved leaves, fixed numerical projection enlargement, or fixed response error prevent this convergence conclusion. Whether the refinement stops after finitely many steps on particular cases is a separate question.
\section{A bounded comparison on identical calibrated feasible sets}\label{app:new-benchmark}
\subsection{Summary of the comparison}
All three methods receive the same source rectangle, calibration interval, scale restrictions and requested targets. Sixteen cases cover dimensions 2, 3, 5 and 10, with two systems per dimension in each of an informative condition and a weak, high-noise condition. The small cases are systems generated for this comparison, and the ten-target cases reuse observations from the calibration panel. Method A is the calibrated rectangle, method B is the specialized refinement, and method C uses natural interval bounds in the same coordinates, without the specialized envelopes or the own-target cancellation.

Each method has three seconds per case on the same CPU, with at most 128 leaves for B and 256 for C. Method C uses exact rational arithmetic and certifies that its witnesses are feasible, whereas A and B rely on float64 checks; Table~\ref{tab:new-benchmark} and Figure~\ref{fig:new-benchmark} mark this difference in guarantees. B closes all requested endpoint gaps in only 3/16 cases; in 12 it reaches the time cap and in one its leaf cap. C reaches the time cap in all 16 cases. No tight independent endpoint reference is obtained for the nontrivial cases. The subsections below give the design and the results for every case.

\begin{table}[htbp]\centering
\begin{tabular}{lrrr}\toprule
Method & $10^{-3}$ & $10^{-4}$ & Mean s\\\midrule
A: rectangle & \BenchAPrimarySolved/16 & \BenchAStrictSolved/16 & \BenchAMeanWallSeconds\\
B: refinement & \BenchBPrimarySolved/16 & \BenchBStrictSolved/16 & \BenchBMeanWallSeconds\\
C: generic & \BenchCPrimarySolved/16 & \BenchCStrictSolved/16 & \BenchCMeanWallSeconds\\\bottomrule
\end{tabular}
\caption{Endpoint-gap comparison on the same feasible sets: cases solved to each tolerance and mean wall time. Counts and mean wall times are over all cases, so the times are not times to tolerance among solved cases. Counts for A and B rest on numerical diagnostics; counts for C rest on rigorous enclosures of the input set.}\label{tab:new-benchmark}
\end{table}
\widefigure{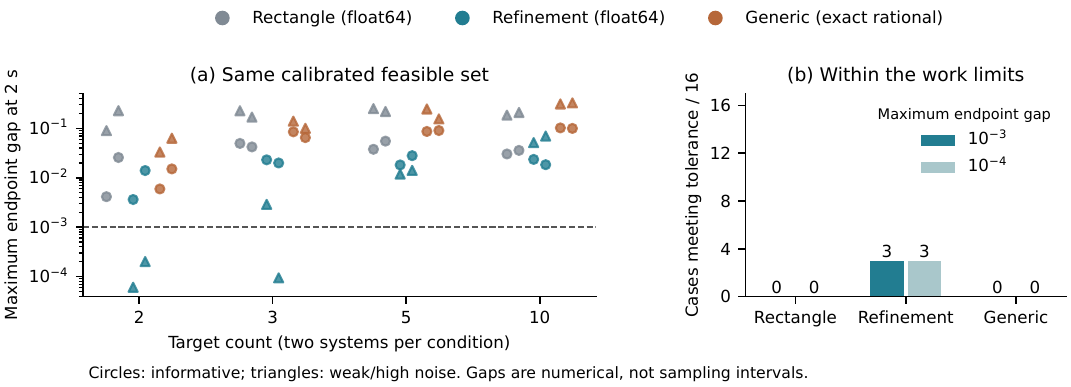}{A bounded comparison on the same calibrated feasible sets. (a) Endpoint gap of the last state completed within two wall-clock seconds on the same CPU, for every case; the dashed line is $10^{-3}$. (b) Numbers of cases solved to each tolerance, out of all 16, under the three-second and leaf caps. Gaps for the rectangle and the specialized refinement are float64 outer-to-witness diagnostics; gaps for the generic method are exact-rational enclosures for the supplied input intervals. Because the arithmetic guarantees differ, the timings do not establish a certified speedup.}{fig:new-benchmark}

\subsection{Design, arithmetic and stopping rules}
The comparison isolates the computational treatment of one compatible set; the statistical region is the same for every method. Each method receives the same compact interior source rectangle $Q$, positive external scale interval $A$, componentwise-addition calibration design, closed calibration-response interval $C$, future abundances and requested targets. Calibration and future loading are fixed. The underlying set is
\[
 F=\{(q,a)\in Q\times A:y^c_{j_c}(q,a)\in C\}.
\]
Method A applies the calibrated product relaxation. Method B is the source-box refinement, including its response-priority rule, weighted logit splitting, inherited parent intersections and checked physical witnesses. Method C partitions the same reduced $q,a$ coordinates and uses a natural interval extension; it uses none of the specialized envelope, target-face or calibration-projection calculations. Likelihood profiling is not part of this comparison.

The design contains sixteen paired cases. Dimensions 2, 3 and 5 each have two generated systems in each of two conditions. Their generating fractions are uniform on $[.25,.70]$, their source abundances are uniform on $[.5,1.5]$, the scale is 1, and the future abundance multipliers alternate between 2 and $1/2$. The informative condition has logit-noise SD .05 and calibration multiplier 3; the weak, high-noise condition has SD .20 and multiplier 1.01. The observations are generated from independent seeded random streams, and the external scale bounds are $[.2,5]$. Every target is requested for dimensions 2 and 3; the first three are requested for dimension 5.

Four larger cases reuse the ten-target calibration design: systems 0 and 1, each with the first replicate used in the refinement comparison, under the conditions $(\sigma,\text{multiplier})=(.05,3)$ and $(.20,1.25)$. They have the abundance vectors, broad external scale bounds and targets 0, 3 and 7 of that design. These cases are chosen by input index and condition, without reference to the results of any method. Source and calibration error allocations are each .025.

Each evaluation of a method on a case is limited to three seconds, with at most 128 leaves for B and 256 for C. A returns its rectangle and initial witness diagnostics without subdivision. The primary tolerance on the maximum endpoint gap over the requested targets is $10^{-3}$; $10^{-4}$ is a stricter tolerance and also the stopping tolerance. B and C stop when they reach that stricter tolerance, their leaf limit or the time cap. The conditions are interleaved across cases, and the order of the methods rotates within cases. Values at fixed runtimes of .1, .5 and 2 seconds are those of the last state completed by that time. The overhead of finishing an operation and checking the clock can carry an evaluation past its time limit by some milliseconds, and the tables give the measured times.

Methods A and B use the float64 sign checks, output guard and witness constraint tolerance described above, so their outer-to-witness gaps are numerical diagnostics. Method C uses arbitrary-precision exact rational arithmetic for signs, bounds, pruning and witness membership, and it interprets the supplied binary input endpoints exactly; its output endpoints are rounded outward. Because the two kinds of arithmetic give different guarantees, the speed of the float64 methods is not a certified speedup over the exact rational enclosure.

\subsection{Natural interval enclosures and safe pruning}
For a box $q\in[l,u]$, $a\in[b_L,b_U]$, and a nonnegative future abundance vector $p$, the conservation residual is
\[
 H(r)=a(r-1)+\sum_kp_kT_r(q_k)-\sum_kx_kq_k.
\]
Let $X_L=x^\top l$, $X_U=x^\top u$. Monotonicity of transport in each source fraction gives the natural interval extension
\begin{align*}
 h_L(r)&=\min\{b_L(r-1),b_U(r-1)\}+\sum_kp_kT_r(l_k)-X_U,\\
 h_U(r)&=\max\{b_L(r-1),b_U(r-1)\}+\sum_kp_kT_r(u_k)-X_L.
\end{align*}
Both are continuous and strictly increasing. At zero they are negative, and at $R=1+X_U/b_L$ both are nonnegative. Since $h_L\le H\le h_U$, an exact rational bisection lower bracket for the zero of $h_U$ lies below every physical root, while an upper bracket for the zero of $h_L$ lies above every root. Any finite bisection count preserves these inclusions. Transporting the lower source/root endpoints and upper source/root endpoints encloses every requested response. This construction accepts the dependency overestimation that comes from repeated appearances of $q$; it uses no separable residual optimization or own-target cancellation. Box roots use 36 bisections and point roots 46, and a small residual is never taken as evidence that an endpoint is optimal.

A box is discarded only if its entire calibration-response enclosure is strictly disjoint from the closed measurement interval. An overlapping enclosure does not establish nonemptiness. A proposed rational center $(q,a)$ becomes a feasible witness only if its entire calibration-response enclosure is contained in the measurement interval. Its future response remains an interval, say $[v_{j,w}^L,v_{j,w}^U]$. Consequently
\[
 L_j\le m_j\le\min_w v_{j,w}^U,
 \qquad
 \max_w v_{j,w}^L\le M_j\le U_j.
\]
The differences are rigorous endpoint-gap bounds for the stated rational input set, including root-enclosure error. Without a witness the gap is unresolved, and an empty feasible set has neither extrema nor gaps.

Closed splits cover the parent, and child response intervals are intersected with valid parent intervals. A parent is replaced only after the calculations for both children have finished. If either calculation is interrupted, the parent is kept; an interruption during the later search for witnesses does not invalidate the enclosures already computed. If initialization is interrupted, the report is the full response range. Malformed inputs, proved incompatibility and numerical failure are distinct outcomes. When a rational endpoint is converted to floating point, the rounded value is compared with its exact fraction and, when necessary, moved outward by one adjacent float. Floating-point arithmetic is used only for priorities, proposed witness centers and a proposed geometric scale split, and the resulting rational split is checked to be strictly interior. These choices affect the amount of work but not the validity of the enclosures.

Method C chooses a leaf with the largest unresolved witness gap, or with the largest width when there are no witnesses. It splits the coordinate with the largest normalized source-fraction span or normalized log-scale span, with ties broken by fixed index rules. No convergence theorem under indefinite refinement is established for this method. The uniform derivative bounds are a hypothesis of Proposition~\ref{thm:calibration-error}, and Appendix~\ref{app:uniform-constants} derives explicit constants that satisfy it in real arithmetic. Whether the floating-point evaluation of those constants is itself a valid bound is a separate question, which we do not settle: the constants are not evaluated with outward rounding, and the sampled derivative checks can only reveal implementation mistakes.

\subsection{Results and limitations}
The comparison comprises 48 evaluations, one for each case and method. At either tolerance, A resolves 0/16 cases, B 3/16, and C 0/16. B reaches the time cap in twelve cases and its leaf limit in one; C reaches the time cap in all sixteen. There are no incompatible sets, numerical failures or missing witness gaps in this panel. Table~\ref{tab:new-benchmark-all} lists every case. Counts are out of all sixteen cases, and an unsolved case is censored at its measured time, so the mean times are not mean times to tolerance.

The median maximum gaps at termination are \BenchAMedianMaximumGap, \BenchBMedianMaximumGap{} and \BenchCMedianMaximumGap{} for A, B and C, respectively; these values carry different arithmetic guarantees. The interval of B lies inside that of A in every case, and in these comparisons neither floating-point method excludes a witness that C certifies in rational arithmetic. Method C supplies independent enclosures, but within the time cap it gives no tight independent reference for the optima of these nontrivial calibrated cases. The exact-source and null-calibration reference cases are verified separately. Dimensions, conditions, methods applied to the same case, and targets are not independent statistical trials.

The derivative-based stopping rule is not used. On two two-target systems outside the sixteen cases, the relaxation bounds $\vartheta$ are approximately $(.064,.095)$ and $(.270,.454)$, far above $10^{-3}$, and the floating-point projection has no proved allowance for projection and response-enclosure error. Proposition~\ref{thm:calibration-error} therefore remains a statement about exact projection and is not used as a refinement method.

\begin{longtable}{lllrrrrl}
\toprule
Case & Method & Condition & $n$ & Mean width & Max gap & Seconds & Stop \\
\midrule
\endhead
1 & A & informative & 2 & 0.06913 & 0.00413 & 0.090 & rectangle \\
1 & B & informative & 2 & 0.06734 & 0.00363 & 3.032 & time cap \\
1 & C & informative & 2 & 0.06941 & 0.00450 & 3.001 & time cap \\
2 & A & informative & 3 & 0.14553 & 0.04952 & 0.062 & rectangle \\
2 & B & informative & 3 & 0.12781 & 0.02231 & 3.002 & time cap \\
2 & C & informative & 3 & 0.17608 & 0.05995 & 3.000 & time cap \\
3 & A & informative & 5 & 0.13358 & 0.03770 & 0.061 & rectangle \\
3 & B & informative & 5 & 0.12313 & 0.01730 & 3.043 & time cap \\
3 & C & informative & 5 & 0.19296 & 0.08484 & 3.000 & time cap \\
4 & A & informative & 10 & 0.14038 & 0.03027 & 0.066 & rectangle \\
4 & B & informative & 10 & 0.13575 & 0.02270 & 3.037 & time cap \\
4 & C & informative & 10 & 0.19080 & 0.09949 & 3.000 & time cap \\
5 & A & weak/noisy & 2 & 0.26871 & 0.08980 & 0.007 & rectangle \\
5 & B & weak/noisy & 2 & 0.25696 & 0.00006 & 1.101 & tolerance \\
5 & C & weak/noisy & 2 & 0.27977 & 0.02975 & 3.019 & time cap \\
6 & A & weak/noisy & 3 & 0.40898 & 0.22670 & 0.010 & rectangle \\
6 & B & weak/noisy & 3 & 0.35331 & 0.00220 & 3.033 & time cap \\
6 & C & weak/noisy & 3 & 0.41911 & 0.11981 & 3.000 & time cap \\
7 & A & weak/noisy & 5 & 0.40814 & 0.25046 & 0.010 & rectangle \\
7 & B & weak/noisy & 5 & 0.34635 & 0.01048 & 3.003 & time cap \\
7 & C & weak/noisy & 5 & 0.46891 & 0.19377 & 3.002 & time cap \\
8 & A & weak/noisy & 10 & 0.44482 & 0.18499 & 0.011 & rectangle \\
8 & B & weak/noisy & 10 & 0.44313 & 0.04977 & 3.014 & time cap \\
8 & C & weak/noisy & 10 & 0.63462 & 0.30155 & 3.000 & time cap \\
9 & A & informative & 2 & 0.10650 & 0.02570 & 0.108 & rectangle \\
9 & B & informative & 2 & 0.09433 & 0.01333 & 3.066 & time cap \\
9 & C & informative & 2 & 0.10221 & 0.01065 & 3.000 & time cap \\
10 & A & informative & 3 & 0.12915 & 0.04208 & 0.109 & rectangle \\
10 & B & informative & 3 & 0.11424 & 0.01779 & 3.071 & time cap \\
10 & C & informative & 3 & 0.16612 & 0.05402 & 3.000 & time cap \\
11 & A & informative & 5 & 0.13775 & 0.05510 & 0.060 & rectangle \\
11 & B & informative & 5 & 0.11963 & 0.02729 & 3.000 & time cap \\
11 & C & informative & 5 & 0.19405 & 0.08947 & 3.000 & time cap \\
12 & A & informative & 10 & 0.13230 & 0.03579 & 0.067 & rectangle \\
12 & B & informative & 10 & 0.12381 & 0.01768 & 3.046 & time cap \\
12 & C & informative & 10 & 0.18060 & 0.09599 & 3.000 & time cap \\
13 & A & weak/noisy & 2 & 0.34987 & 0.22793 & 0.007 & rectangle \\
13 & B & weak/noisy & 2 & 0.27399 & 0.00007 & 2.780 & tolerance \\
13 & C & weak/noisy & 2 & 0.30207 & 0.05447 & 3.008 & time cap \\
14 & A & weak/noisy & 3 & 0.37539 & 0.16906 & 0.009 & rectangle \\
14 & B & weak/noisy & 3 & 0.35737 & 0.00009 & 1.358 & tolerance \\
14 & C & weak/noisy & 3 & 0.40599 & 0.08704 & 3.011 & time cap \\
15 & A & weak/noisy & 5 & 0.37339 & 0.21944 & 0.010 & rectangle \\
15 & B & weak/noisy & 5 & 0.34746 & 0.01353 & 2.797 & leaf cap \\
15 & C & weak/noisy & 5 & 0.43205 & 0.15173 & 3.000 & time cap \\
16 & A & weak/noisy & 10 & 0.40034 & 0.20947 & 0.010 & rectangle \\
16 & B & weak/noisy & 10 & 0.39365 & 0.06811 & 3.013 & time cap \\
16 & C & weak/noisy & 10 & 0.59555 & 0.31641 & 3.000 & time cap \\
\bottomrule
\caption{Results for every case and method under the three-second and leaf caps. Each case is used by all three methods. A: calibrated rectangle; B: specialized refinement; C: natural interval branch-and-bound. Gaps for A and B are float64 diagnostics; gaps for C are outward enclosures for the exact binary-rational input set. Mean width averages only the requested targets within that case.}\label{tab:new-benchmark-all}\\
\end{longtable}
\subsection{Decision value of the interval reports}\label{app:new-decisions}
This subsection gives a descriptive analysis of the threshold decisions supported by the interval reports of the simulations above; the intervals are not recomputed and the thresholds are not tuned. A report is above a threshold $t$ when $L-10^{-9}\ge t$, below when $U+10^{-9}<t$, and otherwise abstains; empty and full-range reports always abstain. The thresholds are $0.25$, $0.5$ and $0.75$. Correctness is judged against the simulated response.

Across the matched panel's 6,000 observations and 36,000 target--threshold opportunities, the sharp bounds turn 544 abstentions under conservative propagation into determinate decisions: 544 correct and 0 incorrect. There are 0 transitions in the reverse direction and 0 opposite determinations. The net increase is 1.511 percentage points, with a mean additional measured wall time of 2.117 ms per observation. In the 36-scenario study, 256 of 108,000 opportunities become correctly determinate, with 0 newly incorrect decisions. These repeated target--threshold opportunities are not independent trials, so we attach no pooled binomial interval.

The calibration comparisons separate the source-budget penalty (full-budget versus split-budget source-only reports) from the loss due to ignoring calibrated dependence (rectangle versus refinement). Results are also given separately for the measured calibration target and for the unmeasured targets.

\begin{table}[htbp]
\centering
\begin{tabular}{rrrrrrr}
\toprule
$\sigma$ & Factor & Rect., all & Rect., other & Full, all & Full, other & Split, all \\
\midrule
0.05 & 1 & 21 & 2 & 9 & -7 & 21\\
0.05 & 1.25 & 24 & 2 & 21 & 2 & 33\\
0.05 & 3 & 24 & 5 & 56 & 40 & 68\\
0.20 & 1 & 40 & 3 & 10 & -15 & 40\\
0.20 & 1.25 & 17 & 1 & -13 & -17 & 17\\
0.20 & 3 & 12 & 0 & -17 & -18 & 13\\
\bottomrule
\end{tabular}
\caption{Net additional determinations from refinement with at most 32 sub-boxes, relative to the calibrated rectangle (Rect.), the full-budget source-only report (Full) and the split-budget source-only report (Split). Each row uses 100 observations: 900 target--threshold opportunities over all three targets, and 600 over the two unmeasured targets (other). Negative values mean fewer determinations. Relative to the rectangle, all additional determinations are correct with respect to the simulated response and none are lost; relative to the full-budget source-only report, decisions can be both gained and lost. Rows share noise pairs, so they are descriptive and are not independent trials.}
\label{tab:decision-calibration}
\end{table}

For high noise ($\sigma=0.20$), the nontrivial calibration interventions have 13 and 17 fewer determinations than the full-budget source-only report, despite gaining 17 and 12 relative to their rectangles. Unmeasured targets account for net losses of 17 and 18. Thus reducing the dependence relaxation does not eliminate the source-budget cost.

\section{Calibration comparison, Gaussian ball and relaxation analysis}\label{app:additional}
This appendix gives the details of three analyses of Section~\ref{sec:experiments}: the comparison of the conservative and the plug-in calibration of the region, the Gaussian ball at the matched level, and the width added by each relaxation of the region. All three use the matched panel of Appendix~\ref{app:design}: the same systems, the same 6,000 observation vectors, and the same two requested targets and thresholds. Guarantees in real arithmetic, float64 numerical results and Monte Carlo estimates are labelled as such.

\subsection{Conservative calibration of the region}\label{app:add-cal}
\begin{proof}[Proof of Proposition~\ref{prop:conservative}]
The gauge $\nu$ is the maximum of three functions of $e$, each with a continuous distribution, so $F$ is continuous and there is $t^*$ with $F(t^*)=p$. Since $F$ is nondecreasing, $F(\widehat\kappa_c)<p$ forces $\widehat\kappa_c<t^*$, that is, at least $\ell$ of the $\nu_i$ lie below $t^*$. The number of $\nu_i$ below $t^*$ is $\mathrm{Bin}(m,p)$, so $\Pr[F(\widehat\kappa_c)<p]\le\Pr[\mathrm{Bin}(m,p)\ge\ell]\le\gamma$. For the expectation, the $F(\nu_i)$ are independent uniform variables and $F(\widehat\kappa_c)$ is their $\ell$-th order statistic, which has a $\mathrm{Beta}(\ell,m-\ell+1)$ distribution with mean $\ell/(m+1)$.
\end{proof}
Conditional on the event $F(\widehat\kappa_c)\ge p$, a fresh error vector, independent of the calibration draws, lies in the region with probability at least $p$, and the coverage statements of Proposition~\ref{thm:report} hold with $1-\alpha_S$ replaced by $p$. The calibrations for $n=3$, $12$ and $30$ each fail with probability at most $\gamma$, so by the union bound all three hold together with probability at least $1-3\gamma$; no independence between them is needed. One region shape is used throughout, so no correction across shapes arises. These are statements in real arithmetic.

We take $m=200{,}000$, the same draws as the plug-in calibration, $p=0.9501$ and $\gamma=10^{-4}$. The smallest $\ell$ with $\Pr[\mathrm{Bin}(m,p)\ge\ell]\le\gamma$ is $\ell=190{,}381$ (the tail at this $\ell$ is $9.88\times10^{-5}$), so $\ell/m=0.951905$ and $\ell/(m+1)=0.951900$. Table~\ref{tab:add-cal} gives the resulting scalings. Source coverage is estimated on 4{,}000{,}000 fresh draws per $n$ from a stream disjoint from the calibration draws and from the panel; the standard error is $1.1\times10^{-4}$.

\begin{table}[!htbp]\centering
\begin{tabular}{@{}rrrrrrrr@{}}\toprule
 & \multicolumn{2}{c}{Scaling $\kappa$} & & \multicolumn{2}{c}{Target half-width $z_T$} & \multicolumn{2}{c}{Estimated source coverage}\\
$n$ & plug-in & conservative & increase (\%) & plug-in & conservative & plug-in & conservative\\\midrule
3 & 1.9043 & 1.9166 & 0.646 & 2.2394 & 2.2539 & 0.949686 & 0.951550\\
12 & 1.9130 & 1.9250 & 0.630 & 2.2496 & 2.2638 & 0.949951 & 0.951872\\
30 & 1.9304 & 1.9415 & 0.572 & 2.2701 & 2.2831 & 0.950030 & 0.951884\\
\bottomrule\end{tabular}
\caption{Plug-in calibration and conservative calibration ($\ell=190{,}381$ of $m=200{,}000$). Scalings and half-widths are float64 results; coverage is a Monte Carlo estimate on 4{,}000{,}000 fresh draws per $n$.}\label{tab:add-cal}
\end{table}

\begin{table}[!htbp]\centering
\begin{tabular}{@{}lrrrrrrrr@{}}\toprule
 & & & \multicolumn{2}{c}{Region width} & \multicolumn{2}{c}{Gain over sharp (\%)} & \multicolumn{2}{c}{Gain over cons.\ (\%)}\\
Cell & Cons. & Sharp & plug-in & conservative & plug-in & conservative & plug-in & conservative\\\midrule
0 & 0.1036 & 0.1030 & 0.1017 & 0.1018 & 1.32 & 1.17 & 1.91 & 1.76\\
1 & 0.1834 & 0.1818 & 0.1763 & 0.1769 & 3.03 & 2.67 & 3.91 & 3.55\\
2 & 0.1569 & 0.1569 & 0.1539 & 0.1543 & 1.91 & 1.65 & 1.91 & 1.65\\
3 & 0.2095 & 0.2067 & 0.1908 & 0.1912 & 7.71 & 7.50 & 8.93 & 8.72\\
4 & 0.4467 & 0.4386 & 0.3839 & 0.3854 & 12.48 & 12.13 & 14.06 & 13.71\\
5 & 0.5204 & 0.4541 & 0.3972 & 0.3984 & 12.54 & 12.28 & 23.67 & 23.44\\
Pooled & 0.2701 & 0.2569 & 0.2339 & 0.2347 & 8.92 & 8.64 & 13.38 & 13.11\\
\bottomrule\end{tabular}
\caption{Mean interval width on the matched panel with the plug-in and the conservative calibration, 1,000 observation vectors per cell. Cons.: conservative propagation. Gains are ratios of mean widths from unrounded values.}\label{tab:add-widths}
\end{table}

With the conservative calibration, joint response coverage is 1.000 in every cell and no false decision occurs in 36{,}000 opportunities. Determinate decisions are 76.06\% against 76.17\% for the plug-in calibration: 39 are lost, 0 gained and 0 reversed. The scaling is computed once per $n$ from simulated draws alone. Both calibrations use the same inference algorithm, with different values of $\kappa$.

\subsection{The Gaussian ball at the matched level}\label{app:add-ball}
The ball is $\{e:\|e\|_2^2\le\chi^2_n(0.95)\}$, with radius 2.7955, 4.5854 and 6.6161 at $n=3$, $12$ and $30$. Its source coverage is exactly 0.95. For a fixed source the response is monotone in the scale, so only the two scale endpoints are searched.

\paragraph{Bracketing the projection at $n=3$.}
An inner bound comes from feasible points: a grid of 20,000 points in the ball plus the six axis points, each evaluated at both scale endpoints, followed by local refinement from the best grid point and ten random starts; every refined point is re-evaluated before it is accepted. An outer bound comes from branch and bound over boxes in the error space. A box in $e$ is a rectangle in $q$, so Theorem~\ref{thm:target} gives the exact response range over the box, which bounds the range over the part of the box inside the ball. Boxes that cannot meet the ball are discarded, each box is first shrunk to the smallest box containing its intersection with the ball, and the search is best-first with bisection of the widest coordinate. A search stops when outer and inner bounds are within $1\times10^{-6}$ or after 1,200 box evaluations. Of the 12{,}000 endpoint searches, 7{,}868 reached the tolerance and the rest stopped at the limit on box evaluations; the largest remaining gap is $1.94\times10^{-5}$ and the median $9.92\times10^{-7}$. No feasible value fell outside an outer bound. The outer bound is a float64 evaluation of a bound that is valid in real arithmetic; it is not a rigorous interval-arithmetic enclosure.

\begin{table}[!htbp]\centering
\begin{tabular}{@{}lrrrrrrrr@{}}\toprule
 & & Indep. & \multicolumn{2}{c}{Region} & & \multicolumn{2}{c}{Ball projection} & Ball wider\\
Cell & Sharp & rect. & plug-in & conservative & Profile & inner & outer & than sharp (\%)\\\midrule
0 & 0.1030 & 0.1029 & 0.1017 & 0.1018 & 0.1010 & 0.106724 & 0.106726 & 3.60\\
1 & 0.1818 & 0.1815 & 0.1763 & 0.1769 & 0.1732 & 0.197921 & 0.197925 & 8.88\\
2 & 0.1569 & 0.1567 & 0.1539 & 0.1543 & 0.1509 & 0.166322 & 0.166327 & 6.00\\
Pooled & 0.1472 & 0.1471 & 0.1439 & 0.1444 & 0.1417 & 0.156989 & 0.156993 & 6.63\\
\bottomrule\end{tabular}
\caption{Mean interval width at $n=3$, 1,000 observation vectors per cell. Indep.\ rect.: exact independent rectangle. The inner and outer columns bracket the exact projection of the 0.95 ball. Every method covers every response vector jointly.}\label{tab:add-ball3}
\end{table}

Table~\ref{tab:add-ball3} gives the widths. The paired difference between the ball's outer bracket and the sharp rectangle is $+0.009758$, with a 95\% interval of $[+0.009728,+0.009789]$ from 10,000 resamples of whole observation vectors within systems. Cells 0 and 1 share systems and standardized noise, so their vectors are resampled jointly, with the same replicate indices; cell 2 is resampled separately. The interval is conditional on the five systems of each cell. Of 18{,}000 threshold decisions, the ball loses 271 that the sharp rectangle makes and gains 0.

\paragraph{Bounds at $n=12$ and $30$.}
At $n=12$ and $30$ we do not run branch and bound; the ball is bounded from both sides without a tight bracket. A lower bound on its width uses feasible points only: the two points at distance $R_n$ along the requested target's axis, and ten local starts per endpoint. An outer bound applies the region's product superset and dual bound with the three region parameters all set to the ball radius, so that the coordinate slabs are inactive. Table~\ref{tab:add-ballN} reports both. The lower bound exceeds the sharp width on every vector--target pair.

\begin{table}[!htbp]\centering
\begin{tabular}{@{}lrrrrrrrr@{}}\toprule
 & & \multicolumn{2}{c}{Region} & \multicolumn{2}{c}{Ball} & \multicolumn{2}{c}{Ball wider than sharp (\%)} & Pairs with lower\\
Cell & Sharp & plug-in & conservative & lower & outer & lower & outer & bound above sharp\\\midrule
3 & 0.2067 & 0.1908 & 0.1912 & 0.2292 & 0.2415 & 10.88 & 16.81 & 2{,}000/2{,}000\\
4 & 0.4386 & 0.3839 & 0.3854 & 0.5117 & 0.5484 & 16.65 & 25.02 & 2{,}000/2{,}000\\
5 & 0.4541 & 0.3972 & 0.3984 & 0.6222 & 0.6657 & 37.02 & 46.58 & 2{,}000/2{,}000\\
Pooled & 0.3665 & 0.3240 & 0.3250 & 0.4544 & 0.4852 & 23.98 & 32.38 & 6{,}000/6{,}000\\
\bottomrule\end{tabular}
\caption{Mean interval width at $n=12$ (cells 3 and 4) and $n=30$ (cell 5), 1,000 observation vectors per cell. Ball lower: a lower bound on the width of the 0.95 ball's projection from feasible points. Ball outer: an outer bound. The exact projection lies between the two.}\label{tab:add-ballN}
\end{table}

\paragraph{Fixed scale.}
With the scale of cell 4 fixed at its true value $a/S=0.1$, the setting of Table~\ref{tab:scale}, the ball covers all 1,000 response vectors and its mean width lies between $0.4096$ and $0.4787$ against $0.3717$ for the sharp rectangle, that is, 10.20\% to 28.80\% wider.

\paragraph{Exact independent rectangle.}
Under independent errors the rectangle with half-width $\Phi^{-1}((1+0.95^{1/n})/2)$ has source coverage exactly 0.95; the half-widths are 2.3877, 2.8578 and 3.1368 against 2.3940, 2.8653 and 3.1440 for Bonferroni. With sharp propagation it is 0.13\% narrower than the Bonferroni rectangle pooled over the panel and gains 21 of 36{,}000 threshold decisions. The union bound is therefore not what makes the rectangle wide.

\subsection{Width added by each relaxation of the region at $n=3$}\label{app:add-relax}
The analysis uses the first observation vector of the first four systems of each of cells 0, 1 and 2, 12 vectors in all, with both requested targets and both endpoints, under the plug-in and the conservative calibration. For each endpoint four quantities are computed: the extremum over $\mathcal Q$ with no pinning, by the branch and bound of Appendix~\ref{app:add-ball} with boxes discarded when they cannot meet $\mathcal Q$; the extremum over the product superset $\mathcal Q_i$ of Proposition~\ref{prop:pin}, with the target pinned, by branch and bound over the competitor block; the dual of Remark~\ref{rem:dual} with every inner maximum solved to $10^{-10}$ and no padding; and the implemented padded dual. All 192 branch-and-bound searches reached a tolerance of $1\times10^{-9}$ within 40{,}000 box evaluations. At every endpoint the four quantities are nested up to the solver tolerances: $10^{-9}$ for each bracketed extremum and $10^{-10}$ for the inner maxima of the dual.

\begin{table}[!htbp]\centering
\begin{tabular}{@{}llrrrr@{}}\toprule
Calibration & Step & Minimum & Median & Maximum & Median, \% of width\\\midrule
Plug-in & $\mathcal Q\to\mathcal Q_i$ & $7.13\times10^{-5}$ & $4.41\times10^{-4}$ & $2.76\times10^{-3}$ & 0.323\\
Plug-in & $\mathcal Q_i\to$ dual & $-1.50\times10^{-9}$ & $-3.46\times10^{-10}$ & $6.70\times10^{-7}$ & -0.000\\
Plug-in & dual $\to$ padded & $8.39\times10^{-6}$ & $6.74\times10^{-5}$ & $3.68\times10^{-4}$ & 0.061\\
Conservative & $\mathcal Q\to\mathcal Q_i$ & $7.20\times10^{-5}$ & $4.45\times10^{-4}$ & $2.79\times10^{-3}$ & 0.326\\
Conservative & $\mathcal Q_i\to$ dual & $-1.43\times10^{-9}$ & $-3.45\times10^{-10}$ & $7.21\times10^{-7}$ & -0.000\\
Conservative & dual $\to$ padded & $8.46\times10^{-6}$ & $6.80\times10^{-5}$ & $3.72\times10^{-4}$ & 0.061\\
\bottomrule\end{tabular}
\caption{Width added by each relaxation of the region on the 12 observation vectors (24 vector--target pairs per calibration). A width combines two bracketed endpoints, each known to $10^{-9}$, so width differences down to $-2\times10^{-9}$ are within the solver tolerance.}\label{tab:add-relax}
\end{table}

Table~\ref{tab:add-relax} gives the width added at each step. Endpoint by endpoint, the dual differs from the bracketed $\mathcal Q_i$ extrema by at most $7.2\times10^{-7}$: at 82 of the 96 endpoints the difference is at most $10^{-8}$, and at the other 14, all lower endpoints in cell 1, the dual lies outside the bracket by $1.7\times10^{-7}$ to $7.2\times10^{-7}$. Proposition~\ref{prop:gap} gives a zero step under concavity; these 14 differences may be a duality gap or the tolerance of the dual solve, and the analysis does not distinguish the two. With the plug-in calibration the mean widths are 0.146867 for the exact extrema over $\mathcal Q$, 0.148001 for the reported interval and 0.151328 for the sharp rectangle; with the conservative calibration they are 0.147283, 0.148427 and 0.151328. Under the plug-in calibration $\mathcal Q$ is narrower than sharp on 24 of 24 pairs and the reported interval on 24; under the conservative calibration the counts are 24 and 24 of 24. The three relaxations give up 19.5\% of the attainable advantage over sharp at the median (range 2.3--67.0\%) with the plug-in calibration and 21.6\% (2.5--74.6\%) with the conservative one. The multistart comparison of Table~\ref{tab:gap} measured only the dual and the padding on $\mathcal Q_i$; the present analysis adds the superset step, which is the largest.

\end{document}